\documentclass[sigconf]{acmart}
\AtBeginDocument{%
  }

\setcopyright{acmlicensed}
\copyrightyear{2026}
\acmYear{2026}
\acmDOI{XXXXXXX.XXXXXXX}
\acmConference[Conference acronym 'XX]{Make sure to enter the correct
  conference title from your rights confirmation email}{June 03--05,
  2018}{Woodstock, NY}
\acmISBN{978-1-4503-XXXX-X/2018/06}

\setcopyright{none}

\acmSubmissionID{7799}

\usepackage{tabularx}
\usepackage{xltabular}
\usepackage{array}
\usepackage{booktabs}
\usepackage[table]{xcolor}
\usepackage[normalem]{ulem} 
\definecolor{genuiBG}{HTML}{D0F0DB} 
\definecolor{genuiText}{HTML}{1786AD} 
\definecolor{textGreen}{HTML}{4E9462}
\definecolor{textLila}{HTML}{7C35AD}
\definecolor{textYellow}{HTML}{AD8963}

\definecolor{User}{HTML}{CC66AC}
\definecolor{Task}{HTML}{179297}
\definecolor{Technology}{HTML}{6D66CC}
\definecolor{Interaction}{HTML}{E08146}

\newcommand{\UserUL}[1]{{\color{User}\uline{\color{black}#1}}}
\newcommand{\InteractionUL}[1]{{\color{Interaction}\uline{\color{black}#1}}}
\newcommand{\TaskUL}[1]{{\color{Task}\uline{\color{black}#1}}}
\newcommand{\TechnologyUL}[1]{{\color{Technology}\uline{\color{black}#1}}}

\definecolor{cbLine}{HTML}{A1C0AC}
\usepackage{tikz}
\usepackage{tcolorbox}

\usepackage{booktabs}
\usepackage{tabularx}
\usepackage{multirow}
\usepackage{graphicx}     

\newcommand{\dimname}[1]{%
  \rotatebox[origin=c]{90}{\textbf{\textit{#1}}}}

\usepackage{listings}
\usepackage{booktabs}

\usepackage{color}
\definecolor{Silver}{rgb}{0.752,0.752,0.752}
\usepackage{float} 

\newif\ifhighlight\highlightfalse  

\definecolor{revised}{HTML}{030362} 

\definecolor{Issue1}{HTML}{148f6a} 
\definecolor{Issue2}{HTML}{4860cc}
\definecolor{Issue3}{HTML}{247e1d}
\definecolor{Issue4}{HTML}{d52b2c}
\definecolor{Issue5}{HTML}{9367bc}
\definecolor{Issue6}{HTML}{4b3c88}
\definecolor{Issue7}{HTML}{ad4d33}
\definecolor{Issue8}{HTML}{a4008b}
\definecolor{Issue9}{HTML}{bf741f}
\definecolor{Issue10}{HTML}{0a8970}
\definecolor{MISC}{HTML}{868686}

\newcommand{\pointmark}[3]{%
  \ifhighlight
    \colorbox{#1}{\textcolor{white}{\footnotesize\bfseries \##2}}\textcolor{#1}{#3}%
  \else
    #3%
  \fi
}

\newcommand{\pointone}[1]{\pointmark{Issue1}{1}{#1}}
\newcommand{\pointtwo}[1]{\pointmark{Issue2}{2}{#1}}
\newcommand{\pointthree}[1]{\pointmark{Issue3}{3}{#1}}
\newcommand{\pointfour}[1]{\pointmark{Issue4}{4}{#1}}
\newcommand{\pointfive}[1]{\pointmark{Issue5}{5}{#1}}

\newcommand{\pointseven}[1]{\pointmark{Issue7}{7}{#1}}
\newcommand{\pointeight}[1]{\pointmark{Issue8}{8}{#1}}

\newcommand{\misc}[1]{\pointmark{MISC}{minor}{#1}}

\begin{document}

\title{Generative User Interfaces: A Definition and Design Space}

\author{%
  Katja Pott\textsuperscript{1},
  Eunhye Kim\textsuperscript{1},
  Chenyang Wang\textsuperscript{2},
  Thiemo Wambsganss\textsuperscript{2},
  Juho Kim\textsuperscript{2},
  Michaela Benk\textsuperscript{3},
  Tommaso Calò\textsuperscript{3},
  Vincent Cavez\textsuperscript{3},
  Felix Kretzer\textsuperscript{3},
  Mohammad Raihanul Bashar\textsuperscript{4},
  DaEun Choi\textsuperscript{4},
  Besjon Cifliku\textsuperscript{4},
  Christine Dierk\textsuperscript{4},
  Camille Dupré\textsuperscript{4},
  Arthur Fages\textsuperscript{4},
  Kashif Imteyaz\textsuperscript{4},
  Daeheon Jeong\textsuperscript{4},
  Alexandre Kabil\textsuperscript{4},
  Ritesh Kanchi\textsuperscript{4},
  David Chuan-En Lin\textsuperscript{4},
  Seyed Parsa Neshaei\textsuperscript{4},
  Pavel Okopnyi\textsuperscript{4},
  Audrey Ostrom\textsuperscript{4},
  Xiaohan Peng\textsuperscript{4},
  Kewen Peng\textsuperscript{4},
  Maria Rothvoss Buchheimer\textsuperscript{4},
  Lea Schollerer\textsuperscript{4},
  Abhinand Shibu\textsuperscript{4},
  Momin N. Siddiqui\textsuperscript{4},
  Sruti S Srinidhi\textsuperscript{4},
  Bella Tadson\textsuperscript{4},
  Priyan Vaithilingam\textsuperscript{4},
  Adrian Wegener\textsuperscript{4},
  Léane Wettstein\textsuperscript{4},
  Beichen Xue\textsuperscript{4},
  Jiayu Yuki Yin\textsuperscript{4},
  Xinqi Zhang\textsuperscript{4},
  Luciana Terceiro\textsuperscript{4},
  Yeeun Lee\textsuperscript{4},
  Frode Guribye\textsuperscript{5},
  Savindu Herath\textsuperscript{5},
  Yue Jiang\textsuperscript{5},
  Tiffany Knearem\textsuperscript{5},
  Janin Koch\textsuperscript{5},
  Kyungho Lee\textsuperscript{5},
  Siân Lindley\textsuperscript{5},
  Alexander Maedche\textsuperscript{5},
  Hanna Moser\textsuperscript{5},
  Jeffrey Nichols\textsuperscript{5},
  Roman Rietsche\textsuperscript{5},
  Matthias Söllner\textsuperscript{5}%
}
\authornote{Corresponding author: Katja Pott at the Bern University of Applied Sciences, Switzerland (katja.pott@bfh.ch). We denote each author’s self-assigned role with the following superscripts: 1 for project leads and first authors, 2 for project leads, 3 for team leads (alphabetical), 4 for team members (alphabetical), and 5 for advisors (alphabetical). Please see Appendix \ref{sec:authors} for the full author list with their roles, affiliations, and contributions.}

\renewcommand{\shortauthors}{Pott and Kim et al.}
\begin{abstract}
Generative user interfaces (GenUI) move beyond predefined interfaces by generating interface elements and interaction flows at runtime in response to user input. Yet as GenUI research has emerged across disciplines, there is little agreement about what constitutes GenUI, making it difficult to compare systems and build a cumulative body of research. To address this, an interdisciplinary team of researchers and practitioners conducted a systematic literature review to develop a definition for GenUI and define how systems can be characterized. Across the dimensions of User, Task, Interaction, and Technology we characterize GenUI with 30 categories and 151 codes. We find current systems explore only a narrow portion of what GenUI makes possible: most optimize for efficiency, study tasks performed by individuals, and generate interfaces that change little after initial generation. Our definition and design space offers a practical tool to design and compare GenUI, and provides concrete directions for future research.

\end{abstract}
%



\begin{teaserfigure}
 \includegraphics[width=\textwidth]{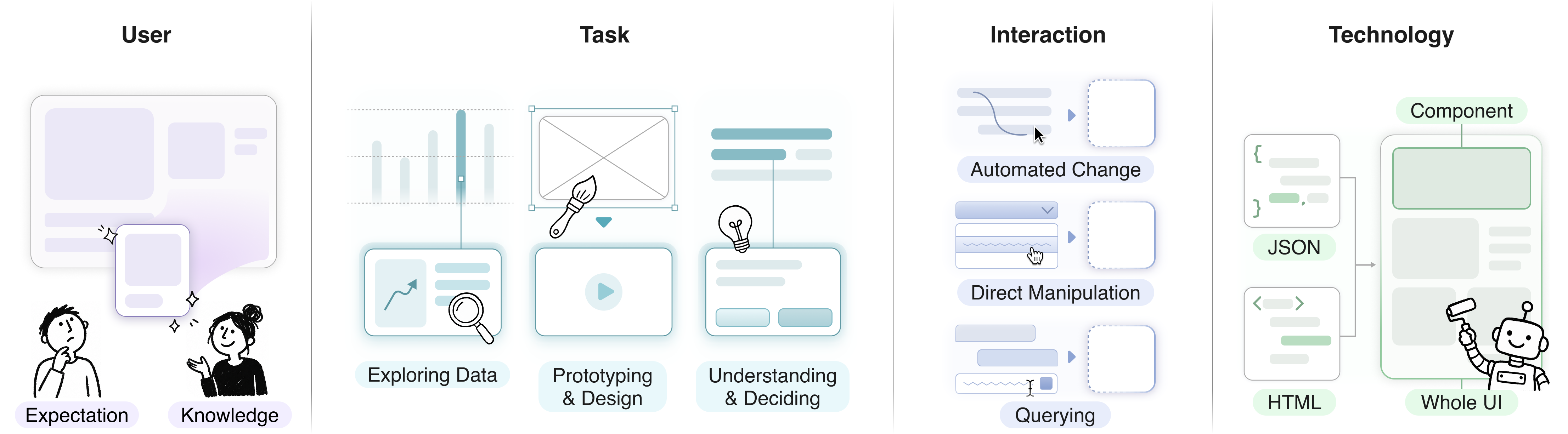}
  \caption{GenUI generates structurally diverse interfaces from an open-ended space of possible outcomes. We organize this diversity into a design space of four dimensions — \pointeight{User, Task, Interaction and Technology} — providing a shared vocabulary for describing, comparing and developing GenUI systems.}
  \Description{The figure shows four illustrated columns, one per design space dimension. "User" shows two simple figures, one with a question mark and one with a pen-like icon, labeled "Expectation" and "Knowledge.". "Task" shows three wireframe-style icons: a bar chart labeled "Exploring Data," a browser window with a play button labeled "Prototyping & Design," and a layout with a checklist labeled "Understanding & Deciding.". "Interaction" shows three interface sketches with small cursor or gesture icons: a bar with an automatic-arrow icon labeled "Automated Change," a bar with a pointing-hand icon labeled "Direct Manipulation," and a bar with a search/query icon labeled "Querying." Each is paired with an arrow pointing to a small blank rectangle, suggesting an interface state being produced."Technology" shows a code snippet icon labeled "JSON" and another labeled "HTML," both pointing to a UI mockup on the right, where one region is highlighted purple and labeled "Component" and the full mockup is labeled "Whole UI" -- illustrating that generation can target either an individual component or the entire interface.}
  \label{fig:teaser}
\end{teaserfigure}


\maketitle

\section{Introduction}

Human-Computer Interaction (HCI) has built adaptive interfaces for decades~\cite{jameson2007adaptive,horvitz1999principles}, with systems that select layouts, reorder menus, and adjust navigation by choosing among options designers specify in advance. More recently, systems have used generative artificial intelligence (GenAI) to generate aspects of interface form, behavior, or interaction flow. These systems are increasingly being described as \textit{generative user interfaces} (GenUI)~\cite{lee_towards_2025,lindley2026does}. 

The possibilities offered by GenUI are rapidly emerging (e.g., ~\cite{leviathan2026generative}), driven by its potential to enable interactions that adapt dynamically to users and their context \cite{lindley2026does,pott2026personalization}. For example, a learning system with GenUI \cite{team2025towards,Tang2025-uw} can generate interactive mind maps that expand around learned concepts, which continuously update their layout and interaction flow to create individual learning journey representations. However, the form, behavior, or flow of these interactions may vary in ways that designers cannot fully anticipate, creating risks of inconsistency, instability, and unexpected change~\cite{okopnyi2024against}. GenUI therefore represents an important shift for HCI research and design practice~\cite{lindley2026does,wu_improving}. It also extends opportunities for the user by allowing them to express their goals and have the interface adapt accordingly~\cite{nielsen2023ai}. 


Work on GenUI is distributed across fields including Machine Learning, Natural Language Processing (NLP), HCI, and Psychology. But, as yet, lacks a unifying definition and terminology on which to ground research and design. Prior definitions are provided by Lee~\cite{lee_towards_2025}, who defines GenUI as systems generating interfaces during the design process itself, and by 
Lindley et al.~\cite{lindley2026does}, who extend this to any interface an AI model creates as part of human-AI interaction, including at run-time. Neither provides a set of clear characteristics for GenUI. This leads to three issues: Firstly, vastly different systems can be described as GenUI, blurring the boundaries between GenUI and adjacent paradigms. Secondly, relevant studies do not always refer to the term GenUI, making it difficult to find them. Thirdly, it is challenging to identify the distinctions between systems that are categorized as GenUI, hindering comparison of systems. This limits opportunities to synthesize existing research, analyze conditions under which specific approaches work~\cite{suddaby2010editor}, or frame further research. In this paper, we bring together interdisciplinary perspectives from computer science, HCI and social sciences, to derive characteristics and dimensions that define GenUI systems.

An initial definition for GenUI was established by 8 researchers based on four criteria. This was used to guide a systematic literature review~\cite{moher_preferred_2009} of 94 empirical studies. 
The coding of publications was then conducted by a multidisciplinary group of 51 researchers and practitioners, who each contributed perspectives from their own disciplinary background (e.g., psychology, NLP, design, etc.). This resulted in a design space with 30 categories and 151 codes to characterize GenUI, organized along the four dimensions of socio-technical systems theory~\cite{bostrom1977mis}\footnote{The socio-technical systems perspective is an interdisciplinary approach~\citep{leavitt1965applied,bostrom1977mis,sawyer2014sociotechnical}, widely used in various research fields like HCI~\citep{knittel2019most,lewicki2023out} and information systems (IS)~\citep{weber2021pedagogical,chen2008socio} to analyze complex interactions involving technology, workflow design, and organizational changes.}.

The resulting design space provides a structured approach to compare, design and develop systems~\cite{lee_design_2024}. It provides a shared terminology to enable empirical comparisons of systems and to analyze design choices and their effects~\cite{suddaby2010editor}. Two scenarios in Section \ref{UseCases} present the application of the design space in practice. The annotated corpus is publicly available through a website to encourage further research on our dataset (https://genui-design-space.figma.site).

Our contribution is fourfold:
\begin{itemize}
    \item[1.] We provide an operational definition of GenUI based on four criteria, resolving ambiguities in existing concept-level definitions and enabling consistent identification and comparison of such systems across the fragmented research landscape.
    \item[2.] We develop a design space by systematically reviewing existing work, identifying important components within each dimension, and connecting these elements within a single framework.
    \item[3.] We outline the current state of research on GenUI and identify gaps and limitations in the state of the art across 94 publications. With this, we lay out a guided future research agenda for this emerging paradigm.
    \item [4.] We provide a corpus of GenUI publications based on our definition and a curated list of annotations for further research (https://genui-design-space.figma.site).
\end{itemize}


\section{Background}
HCI research has explored how interfaces might be produced, adapted, or reshaped without being fully predefined in advance for decades. However, recurring challenges are how systems infer or receive user intent, how much of the interface can be dynamic, and how users retain control over resulting changes. GenUI enables new possibilities for how interfaces can be produced at runtime, but many of these challenges remain, while GenUI also introduces new ones.

\subsection{Interfaces Before Learned Generation}

In the earliest attempts to move beyond hand-authored interface design, designers described the task, domain, and presentation through explicit models, from which the system produced a concrete UI~\cite{szekely1993beyond}. This approach promised portability and consistency, but specifying the models often proved difficult~\cite{myers2000past, meixner2011past}, and later work attempted to reduce how much had to be specified explicitly~\cite{gajos2004supple, gajos2010automatically}. These works demonstrated that interfaces could be generated rather than authored individually, but these systems searched within bounded, enumerable spaces defined in advance by designers. 

A related approach replaced abstract models with examples. Users demonstrated concrete instances of what they wanted, and the system generalized them into a working artifact~\cite{myers1992demonstrational, cypher1993watch, myers1990creating}. Later systems extended demonstration to richer interface behavior, including sketching and direct manipulation~\cite{landay1995interactive, hempel2019sketch}. This work showed that users could guide interface construction without writing code or authoring complete models, and established an iterative pattern in which users demonstrate an intention, inspect the result, and correct the system. Yet these systems also depended on predefined rules, limiting them to patterns their author had anticipated~\cite{lau2009why}. 

A different line of work shifted attention from generating an interface before use to changing it during use. One approach emphasized user-driven reconfiguration, arguing that users should be able to construct and modify software rather than treating it as fixed~\cite{ kay1977personal}. This vision appeared in end-user construction environments, and developed into broader work on end-user development~\cite{nardi1993small, myers2000past}. Whereas early tailorable systems added customization mechanisms to fixed applications~\cite{maclean1990user}, later systems made malleability a property of the underlying computational environment~\cite{klokmose2015webstrates, beaudouinlafon2021generative, borowski2022varv}. These systems showed the value of giving users continuing ownership over the form and behavior of their interfaces. However, making changes typically required programming expertise or sustained manual effort~\cite{fischer2006meta}. 

A second approach placed initiative with the system. Adaptive interfaces allowed the system itself to initiate changes at use time based on inferred user needs or behavior. Early work explored this idea through adaptive menus~\cite{sears1994split}, while interface agents could learn about users and act on their behalf~\cite{maes1994agents}. This work informed principles of mixed-initiative interaction, emphasizing that system-initiated actions based on uncertain inferences should be appropriately timed, understandable, and reversible, and worth the cost of interruption~\cite{horvitz1999principles, findlater2009design, findlater2004comparison, gajos2008predictability}. Together, these systems highlighted tensions between automation and user control.

\subsection{Learning-based Interface Generation}

The emergence of large-scale UI datasets enabled interface structure to be learned from data rather than fully specified through hand-authored rules~\cite{deka2017rico}. Early work modeled the spatial arrangement of interface elements for layout generation~\cite{li2019layoutgan}, reproduced interfaces from visual examples~\cite{pix2code}, and later extended these approaches toward front-end implementation. This expanded generation beyond the enumerated spaces of earlier approaches. 

Large language models (LLMs) broadened this capability by bringing code generation, natural-language instruction following, and multimodal input. Code-trained models enabled functional software and interactive frontends to be produced from natural-language specifications~\cite{chen2021evaluating}, while later work introduced improved generation quality through finetuning, feedback~\cite{wu2024uicoder}, multimodal design-to-code methods~\cite{lisketch2code}, and dedicated benchmarks~\cite{si2025design2code}. Yet evaluation remained largely artifact-centered, emphasizing properties such as compilability, visual fidelity, and functional correctness rather than whether the resulting interface suited a particular user, task, or context.

A further shift occurred when learned generation moved into interaction at use time. Some systems generate content within predefined components, templates, or layout constraints~\cite{Cheng2024-sh, vaithilingam_dynavis_2024, cao_generative_2025}, while others generate interface structure itself, dynamically composing widgets, views, and interaction mechanisms in response to user intent~\cite{Lam2026-ib}. This brings earlier questions of intent specification, correction, adaptation, and control into systems capable of producing open-ended interface structure during an ongoing task.

\subsection{Towards Defining and Understanding Generative User Interfaces}
As learned generation moved into the interaction loop, these systems increasingly came to be described as \textit{Generative User Interfaces}. Recent work has begun to characterize this emerging area by proposing definitions ~\cite{lee_towards_2025,lindley2026does}, developing vocabularies around it~\cite{pott2026personalization}, and studying its implications for users and interaction~\cite{Imteyaz2026-sy,Cavez_structural}. GenUI has been framed in several related ways, including interfaces assembled or restructured by AI for individual users~\cite{moran2024generative} and broader shifts toward intent-based interaction, where users specify desired outcomes rather than the procedures for achieving them~\cite{nielsen2023ai}. Research has also introduced working definitions for empirical studies of GenUI tools~\cite{lee_towards_2025} and workshop initiatives that bring together researchers around the topic~\cite{lindley2026does, humanaiui}. Together, these efforts establish GenUI as a growing area of research, while its scope and relationship to earlier interface paradigms are still being clarified.

Earlier interface paradigms provide important context for this shift. They surface recurring challenges around expressing and correcting intent, balancing automation with modification effort, and preserving user control. GenUI inherits these concerns within systems capable of generating open-ended interface outcomes at use time~\cite{okopnyi2024against}.

Recent work has begun to examine these implications directly. Critical accounts identify risks arising from model limitations, implementation choices, and contexts of use~\cite{okopnyi2024against}, while empirical studies report both strong preferences for generated interfaces~\cite{chen2025generative} and more situated concerns about how generation fits particular users and practices~\cite{chen_genui_2025}. Despite this growing body of work, we still lack a systematic analysis of what GenUI systems exist, how they are constructed and used, and the contexts in which they operate. 
\section{Methods}

\begin{figure*}[t]
    \centering
    \includegraphics[width=1.00\textwidth]{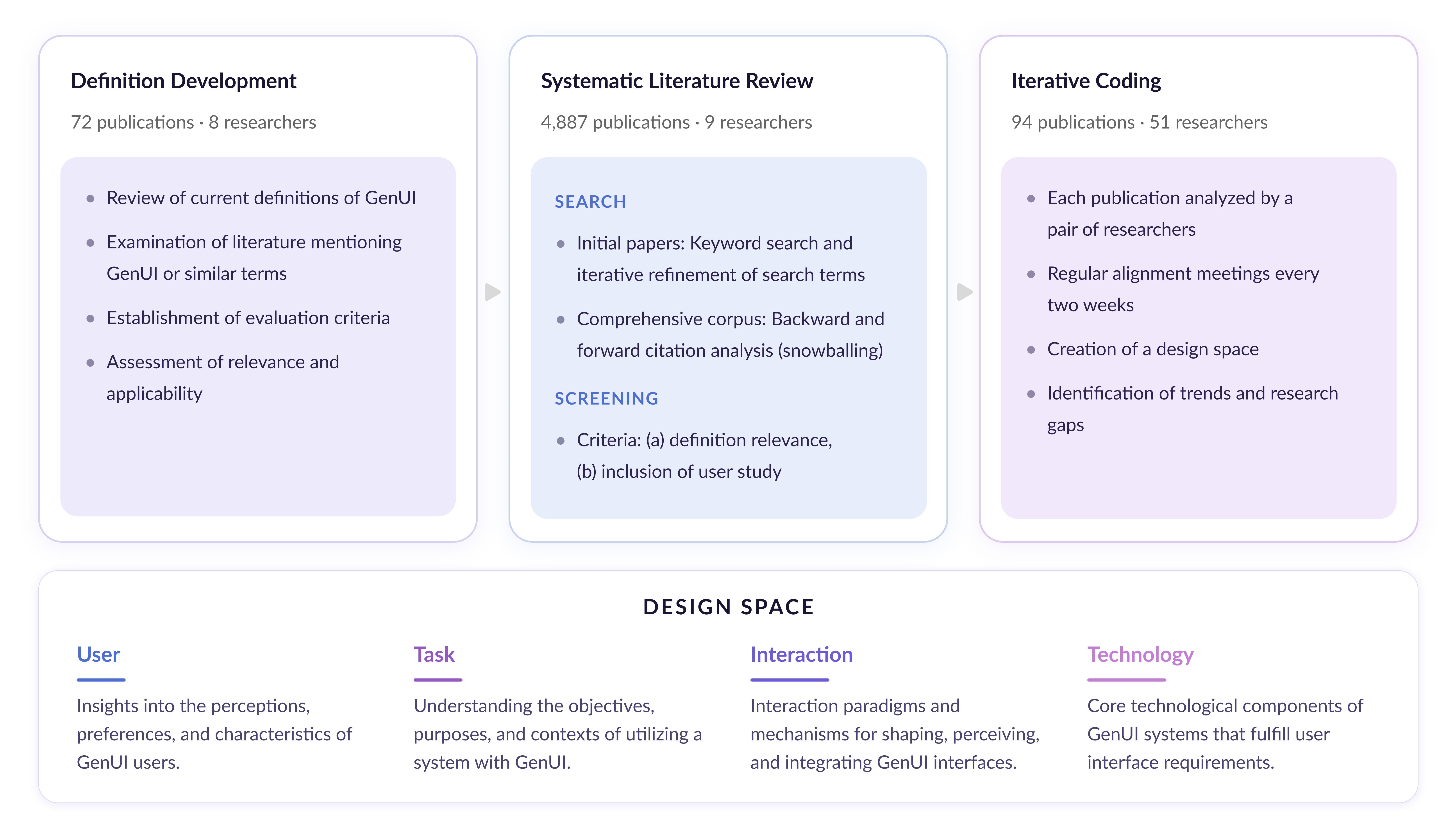}
    \caption{Overview of the research methodology which combines three stages: definition development, systematic literature review, and iterative coding to establish and analyze the design space of GenUI systems across four dimensions (\pointeight{User, Task, Interaction and Technology}).}
    \Description{The figure shows a three-stage research process, connected left to right by arrows, followed by a four-dimension design space below. Stage one, "Definition Development" (72 publications, 8 researchers), lists four activities: review of current definitions of GenUI, examination of literature mentioning GenUI or similar terms, establishment of evaluation criteria, and assessment of relevance and applicability. Stage two, "Systematic Literature Review" (4,887 publications, 9 researchers), is split into two sub-steps. Search: initial papers found through keyword search and iterative refinement of search terms, then a comprehensive corpus built through backward and forward citation analysis (snowballing). Screening: papers filtered by two criteria -- definition relevance and inclusion of a user study. Stage three, "Iterative Coding" (94 publications, 51 researchers), lists four activities: each publication analyzed by a pair of researchers, regular alignment meetings every two weeks, creation of a design framework, and identification of trends and research gaps. Below the three stages, a box labeled "Design Space" presents four dimensions side by side: Interaction ("Interaction paradigms and mechanisms for shaping, perceiving, and integrating GenUI interfaces"), User ("Insights into the perceptions, preferences, and characteristics of GenUI users"), Task ("Understanding the objectives, purposes, and contexts of utilizing a system with GenUI"), and Technology ("Core technological components of GenUI systems that fulfill user interface requirements").}
    \label{fig:method}
\end{figure*}

To develop the design space for GenUI, we (1) proposed a definition (Section \ref{method_definition}), (2) performed a systematic literature review (Section \ref{SLR}), and (3) employed an iterative coding process to create the design space (Section \ref{Coding}), similar to~\cite{lee_design_2024}, as illustrated in Figure~\ref{fig:method}. All figures in this publication were iteratively generated using AI, as described in the methods section below.

\subsection{Definition Development} \label{method_definition}

To identify the aspects which constitute a GenUI, two authors analyzed 72 publications containing the term \textit{GenUI} or related terms, and comparing them to adaptive systems and rule-based UIs. Then, 6 authors with an interdisciplinary background refined the analysis to propose adapted definitions for \textit{Generative}, \textit{User} and \textit{Interface} concepts.

As a result, \textit{Generative} stands for produced, learned and open-ended. \textit{User} describes whether the system can be used by \misc{a} human, and \textit{Interface} describes the form, behavior, or interaction flow.


To validate the criteria, six researchers independently classified five publications using the four-criteria definition. One publication produced disagreement among coders, which we resolved by clarifying the \textit{Interface} criterion by refining it with form, behavior, or interaction flow. We then reviewed the refined definition with two senior HCI researchers working on GenUI. We checked that no publication screened under an earlier version would have changed status under the final explanation.


\subsection{Systematic Literature Review} \label{SLR}

To determine the use of the term GenUI in the academic domain, we performed a systematic literature review~\cite{moher_preferred_2009}, illustrated in Step 2 of Figure~\ref{fig:method}. \pointone{The detailed PRISMA diagram \cite{moher_preferred_2009} is illustrated in the appendix \ref{sec:PRISMA}.}
First, we refined a research query with four senior HCI \misc{researchers}, explicitly on the use of GenUI. We then extended the corpus via forward and backward snowballing to capture publications reported under unrelated terms. Then we applied inclusion and exclusion criteria and screened selected articles.


\subsubsection{Screening Method and Inclusion-Exclusion Criteria} \label{screening}

We applied two exclusion criteria, each through two different procedures: if the publication (1) does not qualify as GenUI under the Definition (Section ~\ref{Definition}); and if it (2) reports no users interacting with the system. 
To meet the GenUI inclusion criteria, a publication must report at least one interface or component that satisfies all four definition criteria (User Interface, Produced, Learned computational process, and Open-ended space).

We screened the publications against the definition for GenUI with a multi-agent classification script (\texttt{Claude Opus 5}) (Appendix \ref{agent_script}), in which three agents independently analyzed each paper's full text and classified it against the criteria of Definition in Section~\ref{Definition}. To calibrate the agents, six authors classified the same five publications using the definition's filtering criteria. These five annotated papers served as few-shot examples for the agents. 
\pointthree{Each agent reported its decision for every definition criterion in a separate table. The three agents assigned the same label to 92–93\% of full texts per snowballing phase (Krippendorff's $\alpha = .93\text{--}.96$
; Appendix A.5, Tables 7 and 8). We did not resolve agent disagreements by majority vote. Instead, we sent a publication to human verification if at least one agent labeled it IN or at least two labeled it BORDERLINE. The two first authors independently read the full text and discussed every disagreement or uncertain case.}
We screened the second exclusion criteria, whether the system has users interacting with the system, manually with two authors reading the full text of each publication after passing the classification criteria. 

\subsubsection{Literature Search and Snowballing}


We conducted a keyword search to identify relevant GenUI publications in HCI reported under the term GenUI or related terms, identified through the analysis of 72 publications for developing the definition.
The keywords were iteratively refined and reviewed with four senior HCI researchers (2 male professors in HCI, 1 female professor in HCI, and 1 senior researcher from industry), leading to the final string:\\
\par\smallskip
\begingroup
\setlength{\fboxsep}{6pt}
\noindent\fbox{%
  \parbox{\dimexpr\linewidth-2\fboxsep-2\fboxrule\relax}{%
    \small\raggedright
    \ttfamily
    ("generative user interface" OR "generative UI" OR "GenUI" OR
    "generative interface" OR "generated interface" OR
    "interface generation" OR "UI generation" OR "GUI generation" OR
    "ephemeral UI")\par\smallskip
    \textbf{OR} (("user interface" OR "GUI" OR "widget" OR "widgets")
    AND ("generation" OR "generative" OR "generated" OR "generate" OR
    "synthesis" OR "synthesized"))%
  }%
}\par
\endgroup
\smallskip
This led to 108 publications among the following HCI conferences and journals: CHI, IUI, UIST, DIS, EICS, PACM HCI, TOCHI. We limited the keyword search to HCI venues, as a keyword search of NLP or software engineering venues predominantly returns publications on algorithms and technical implementation that do not describe a system or its interaction with users, which falls outside our socio-technical scope. \pointtwo{This fragmented use of the term underlines the need for a shared definition that anchors GenUI in the interface and user interaction.} From the 108 publications identified through the keyword search, 12 are included based on the screening and exclusion criteria in Section~\ref{screening}.


Second, we performed a forward and backward search (Snowballing) through the Semantic Scholar API from the included publications of our keyword search~\cite{wohlin2014guidelines}. We did not limit snowballing to specific venues, as the identified publications are directly cited by or citing our included papers, and are therefore likely closely related to our inclusion criteria. Further, we include publications posted on arXiv to capture the newest research on GenUI. Appendix \ref{venues} illustrates the different venues the snowballing process has expanded to.
The final corpus includes 19 arXiv publications (20\% of the 94 included publications). GenUI is a fast-moving area, and we accept the risk that some included preprints may not withstand peer review in exchange for capturing systems not yet published through slower review cycles. 
We continued snowballing until the corpus began to saturate, following Wohlin~\cite{wohlin2014guidelines}, and set the ending condition at a round adding less than 20\% to the existing corpus.

Snowballing 1 yielded 326 publications, of which 39 are included.
Snowballing 2 search yielded \misc{2,738} publications, of which 32 are included.
Snowballing 3 yielded \misc{1,715} publications, of which 9 are included. All snowballing publications are included based on the screening and exclusion criteria in Section~\ref{screening}. As Snowballing 3 has added less than 20\% to our corpus of publications as defined in the ending criteria, we conclude the snowballing process. Since new publications on GenUI were published at IUI and UIST during our process, we manually added two publications by going through all publications of IUI26' and preprints for UIST26'. This process led to our final corpus of publications of 94 publications.

\subsection{Iterative Coding of Publications} \label{Coding}

GenUI are socio-technical systems~\cite{bostrom1977mis}, where people and technology jointly shape interaction and the tasks users can perform. Based on this, the authors divided into four teams based on four dimensions---\pointeight{User, Task, Interaction and Technology}~\cite{bostrom1977mis}, each guided by a coding question (Figure \ref{fig:method}). Codes and questions were refined iteratively through an inductive/deductive approach, and all coding was done manually. Each paper was independently coded by at least two team members per dimension, with disagreements resolved through discussion sessions. When the coding structure was insufficient, teams merged, split, added, or removed codes and revisited previously coded papers. 

\pointfive{}For each dimension, we assessed inter-coder reliability on the independent annotations, before coder-level disagreements were resolved. Because a publication could receive several codes within a category, we decomposed the annotations into binary presence/absence decisions and treated each publication-code combination as one unit. On these units, we computed Krippendorff's $\alpha$ with a nominal metric. We use these coefficients descriptively, as a diagnostic of the independent coding during iterative codebook development rather than as a measure of the final scheme: category definitions were subsequently refined where needed, relevant earlier annotations were revisited, and remaining disagreements were resolved before constructing the final design space.

For the \textcolor{User}{User} dimension, reliability was assessed once midway through coding and again upon completion. Only publications that included a user study were retained for the final coding stage and for the calculation, which included 2,059 units across 86 publications and 28 codes, with two independent coders per publication ($\alpha = 0.57$). \pointfour{Eight of the publications show this only through vignettes or personas and report no study with actual users and therefore excluded from coding.}

For the \textcolor{Task}{Task} dimension, the calculation included 3,666 units across 94 publications and 39 codes, with two independent coders per publication ($\alpha = 0.42$).

For the \textcolor{Interaction}{Interaction} dimension, the calculation included 4,606 units across 94 publications and 49 codes, with two or three independent coders per publication ($\alpha = 0.58$).


\pointfour{For the \textcolor{Technology}{Technology} dimension, the calculation included 3,249 units across 94 publications and 35 codes, with two to eight available coder assignments per unit ($\alpha = 0.66$); unavailable and unclassified assignments were treated as missing.}


After each team developed their codes, we combined them into final design space by combining the dimensions and codes from all teams. We iteratively renamed, aligned, merged, and removed categories to improve clarity and reduce redundancy.
For example, we removed \textcolor{Technology}{Granularity} because it substantially overlapped with \textcolor{Interaction}{System Scope}.
This resulted in \textbf{30 categories} and \textbf{151 codes} across all four dimensions. The final categories and codes are reported in Appendix \ref{sec:tables_dimensions} (Tables \ref{tab:user-dimensions}, \ref{tab:task-dimensions}, \ref{tab:technology-dimensions}, and \ref{tab:interaction-dimensions}) and in Section \ref{sec:design_space}.

\section{Definition of Generative User Interfaces}

\subsection{Proposed Definition and Applicability} \label{Definition}

We define Generative User Interfaces as follows:

\begin{tcolorbox}[colback=white,colframe=white]
\textit{``A Generative User Interface (GenUI) is a \textcolor{genuiText}{\textbf{user interface}} \textcolor{textLila}{\textbf{produced}} by a \textcolor{textGreen}{\textbf{learned computational process}} over an \textcolor{textYellow}{\textbf{open-ended space}} of possible interface outcomes.''}
\end{tcolorbox}

Our definition builds on earlier formulations of GenUI by Lee ~\cite{lee_towards_2025} and Lindley et al~\cite{lindley2026does}.
Lee examines GenUI in the context of collaborative interface design and proposes the following definition: \textit{``it is a user interface that is created, refined, or evolved through computational generative processes, where AI systems contribute to the design, implementation, or adaptation of the interface.''}~\cite[p.~492]{lee_towards_2025}.
Lindley et al. explicitly include both design and use, defining GenUI as \textit{``any interface that is created by an AI model, whether this occurs as part of the design process, or at point of use as part of human-AI interaction.''}~\cite[p.~2]{lindley2026does}

Both formulations, however, leave implicit what must be generated for a system to qualify as GenUI.
For example, an AI model may select from a fixed set of complete interface configurations, populate a fixed panel with generated text, or produce a UI specification that separate software renders.
In the first two cases, the interface structure and behavior remain predefined; in the third, the model may determine these properties through the generated specification, even though rendering is performed by other software.
The distinction therefore concerns which interface properties the learned process generates and which remain specified in advance.
To support consistent classification in our review, we specify four criteria that must be satisfied jointly.

\textcolor{genuiText}{\textit{\textbf{User Interface}}} refers to an artifact that mediates the interaction between a user and a system.
An interface has a form (its graphical components and their composition), behavior (how those components respond to user actions), and an interaction flow (which actions are available to users and where they lead)~\cite{pfaff2012user,bergstrom2025dira}.
These properties may be expressed in a rendered interface or in a representation of that interface, such as source code or a UI specification.

\textcolor{textLila}{\textit{\textbf{Produced}}} requires the generation process to determine at least part of the interface's form, behavior, or interaction flow.
Generating content within an otherwise fixed interface, or operating existing controls and navigating between predetermined states, as GUI agents do, does not by itself satisfy this criterion.
The generated interface may remain stable after generation or change during use.

A \textcolor{textGreen}{\textit{\textbf{Learned computational process}}} learns patterns from data and uses them to determine at least one of these interface properties, either directly or through an intermediate representation.
Current instantiations include large language models, sequence-to-sequence architectures, and diffusion models~\cite{goodfellow2016deep}.

An \textcolor{textYellow}{\textit{\textbf{Open-ended space}}} means that generation is not restricted to selecting among a fixed inventory of complete interface configurations specified at design time.
The system may still use predefined components, schemas, design systems, templates, or validation rules.
These resources constrain generation without necessarily specifying every resulting interface configuration in advance.

We derived the four criteria by analyzing 72 publications, which use the term GenUI or related terms (e.g., ~\cite{cao_generative_2025,amin2025composable,leviathan2026generative,cao2023dataparticles}, through several rounds of comparison and group discussion with 8 researchers, as outlined in Section \ref{method_definition}.
The definition criterion applies to the generated interface or component.
A system may therefore contain a GenUI component even when the remainder of its interface is fixed.
Table~\ref{tab:criteria_examples} compares selected examples against the four criteria.

\begin{table*}[t]
    \centering
    \caption{Application of the four definition criteria to selected interfaces and generation methods. Assessments refer to the interface or component listed in each row.}
    \label{tab:criteria_examples}
    \small
    \setlength{\tabcolsep}{3.5pt}
    \renewcommand{\arraystretch}{1.15}
    \begin{tabularx}{\linewidth}{@{}
        >{\raggedright\arraybackslash}p{0.14\linewidth}
        >{\raggedright\arraybackslash}p{0.14\linewidth}
        >{\raggedright\arraybackslash}X
        >{\raggedright\arraybackslash}p{0.13\linewidth}
        >{\raggedright\arraybackslash}X
        c@{}}
        \toprule
        \textbf{System or method} &
        \textcolor{genuiText}{\textbf{User Interface}} &
        \textcolor{textLila}{\textbf{Produced}} &
        \textcolor{textGreen}{\textbf{Learned process}} &
        \textcolor{textYellow}{\textbf{Open-ended space}} &
        \textbf{GenUI?} \\
        \midrule
        DynaVis~\cite{vaithilingam_dynavis_2024} &
        Visualization-editing widgets &
        HTML controls and JavaScript callbacks &
        LLM &
        Request-specific code within fixed widget and callback templates &
        \textbf{Yes} \\
        \addlinespace[5pt]
        Jelly~\cite{cao_generative_2025} &
        Task and entity panels &
        Components, navigation links, and dependency rules &
        LLMs &
        Generated entities, relations, and dependencies; predefined rendering rules &
        \textbf{Yes} \\
        \addlinespace[5pt]
        Athena~\cite{Beason2026-hh} &
        App prototype screens &
        Screen composition, navigation, and action handlers &
        LLM &
        Generated screen graph and SwiftUI source &
        \textbf{Yes} \\
        \addlinespace[5pt]
        UI Generator~\cite{Huang2021-gk} &
        Low-fidelity UI mock-ups &
        Element types, positions, and sizes &
        Transformer &
        Generated element sequences; fixed vocabulary and layout constraints &
        \textbf{Yes} \\
        \midrule
        Multi-modal Retriever~\cite{Huang2021-gk} &
        Retrieved UI mock-ups &
        Retrieval of complete existing UIs &
        Learned embeddings for similarity search &
        Candidates restricted to UIs in the training set &
        \textbf{No} \\
        \addlinespace[5pt]
        PUC~\cite{nichols2002generating} &
        Appliance-control GUI &
        Widget selection and layout from appliance specifications &
        None; programmed rules &
        --- &
        \textbf{No} \\
        \bottomrule
    \end{tabularx}
    \par\vspace{4pt}
    \begin{minipage}{\linewidth}
        \footnotesize
        PUC: Personal Universal Controller.
        A dash indicates that open-endedness was not assessed because the graphical generator does not satisfy the \textit{Learned computational process} criterion.
        UI Generator and Multi-modal Retriever are distinct methods evaluated in the same publication.
        UI Generator satisfies all four definition criteria, whereas Multi-modal Retriever provides a contrasting case based on the retrieval of existing interfaces.
    \end{minipage}
\end{table*}

\subsection{Positioning GenUI Among Existing Paradigms}

Adaptive interfaces adjust their form or behavior to users and their context~\cite{jameson2007adaptive}, while intelligent interfaces use computational inference to anticipate user needs, infer intent, or select actions~\cite{horvitz1999principles}.
These capabilities can coexist with GenUI.
Adaptation may involve selecting predefined configurations or constructing an interface through optimization, as in SUPPLE~\cite{gajos2004supple}.
Intelligent assistance may operate through existing controls without generating an interface.
An adaptive or intelligent system qualifies as GenUI when the interface or component it produces satisfies all four criteria.

Conversational and multimodal systems can likewise contain GenUI components.
For example, a conversational system may generate graphical controls alongside its dialogue, while retaining a fixed chat interface.
The criteria apply to those generated controls, independently of the surrounding application's interaction modality.

Across these systems, generated changes raise questions about consistency, how changes are communicated and controlled, and their effects on trust, cognitive load, and user agency~\cite{okopnyi2024against}.
The design space that follows describes how GenUI systems differ across tasks, users, technology, and interaction.

\section{Design Space} \label{sec:design_space}

\begin{figure*}[t]
    \centering
    \includegraphics[width=1\linewidth]{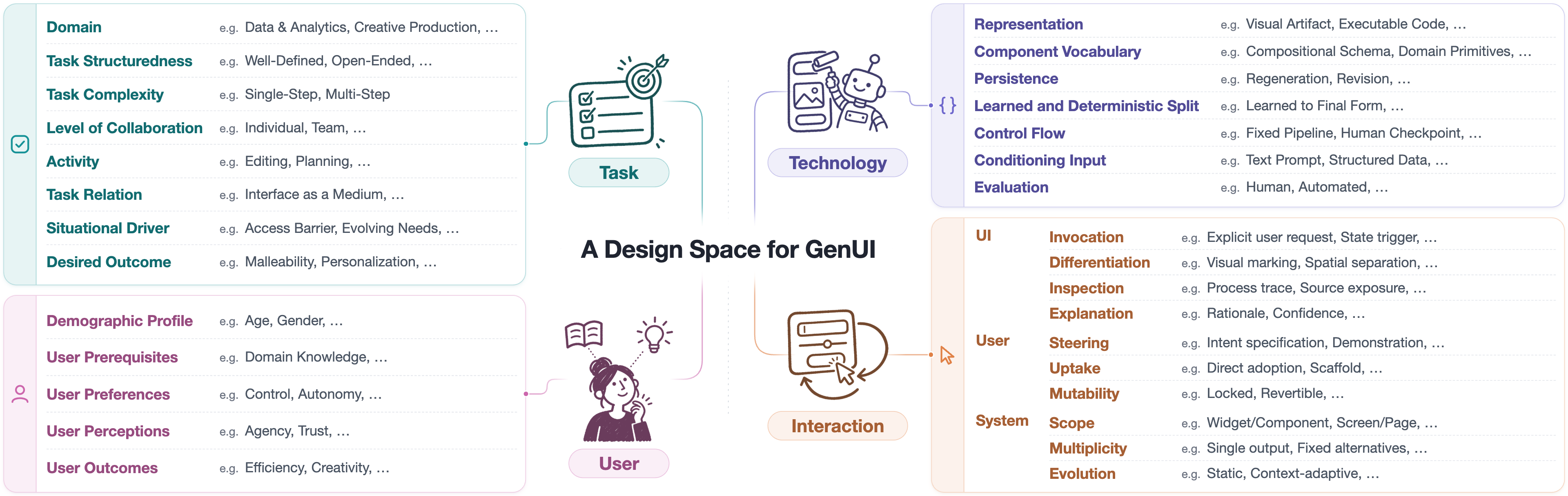}
    \caption{\misc{} The design space for GenUI consists of four dimensions, which are interconnected. Within each dimension, we define categories that represent important aspects and codes that define the possible options for each category.}
    \Description{The figure shows a GenUI in the middle and the four dimensions around it. For each dimension, the categories with two examples for codes are illustrated.}
    \label{fig:design_space}
\end{figure*}

In this section we present the design space for GenUI as illustrated in Figure \ref{fig:design_space}. Each dimension outlines the categories that represent fundamental concepts of GenUI and codes which describe options for each category. Because the coding was done by different teams, and naturally because of different dimensions definitions and the characteristics of it, the best way to describe the codes can differ.

\providecommand{\UserUL}[1]{\textcolor{User}{\underline{\textcolor{black}{#1}}}}
\providecommand{\usercode}[1]{{\color{User}\uline{\textcolor{black}{#1}}}}
\providecommand{\userdimname}[1]{\rotatebox[origin=c]{90}{\textcolor{User}{\textbf{\textit{#1}}}}}
\providecommand{\userlead}[2]{\textcolor{User}{\textbf{\textit{#1.}}}\ \textbf{#2}\ }

\subsection{User}

In this section, we describe the intended user of GenUI. As with any system, the users will differ according to the context, domain, target group, and purpose of the system. The studies in our review vary in how explicitly they describe their target users, and in whether they recruit participants who reflect these intended user groups. Together, these descriptions provide insight into the user characteristics, perceptions, and preferences, and into how they may benefit from using GenUI systems. Table \ref{tab:user-dimensions} ("User") presents all categories, codes, and definitions.

\subsubsection{Categories and Codes.}
\userlead{Demographic Profile}{What demographic details of the users are considered?} This dimension captures the demographic information and characteristics of intended and studied users to specify their profile. \usercode{Age} and \usercode{Gender} specify if users are from a general sample of the population \cite{Calo2026-zq,Xie2026-ap} or from minority and marginalized communities, which was never mentioned in the reviewed papers. \usercode{Education} specifies users' educational level and background, if any. A higher educational level, such as a PhD degree compared to undergraduates, implies higher expertise in specific domains \cite{Gu2025-lz} which might impact users' experience with the system. \usercode{Profession} describes users' occupation and field of work and allows for better distinction of specific samples for specialized systems such as educators for educational simulations in SimStep \cite{Kaputa2026-oy} or developers for application development \cite{Beason2026-hh,Ren2026-sz} from systems for general user groups, such as in AmbigChat, which supports information search \cite{Ma2025-dg}. \usercode{Language \& Culture} specified the cultural background and primary language(s) of users, which often includes English speakers \cite{Hojo2025-nw,Bhattacharjee2026-pw}. The cultural background of the studied users is often implied by the recruitment of participants through the authors' own institution. \usercode{Special Needs} specifies if users have any disabilities, accessibility requirements, or any other specific requirements that shape their interaction and experience of the system. In educational settings, addressing the needs of students with ADHD may enable more inclusive educational systems \cite{Tang2025-uw}. In the health care domain, GUIDE provides personalized intervention for users seeking stress-management support \cite{Bhattacharjee2026-pw}.

\userlead{User Prerequisites}{What prior user knowledge and skills are considered?} User prerequisites cover a distinct category from the demographic profile: while the demographic profile asks \emph{who} the user is, user prerequisites specify the knowledge and skills a user is expected to bring to the interaction. 
\usercode{Domain Knowledge} describes the user's subject matter expertise. While GenUI tools are largely designed to accommodate a broad range of users, some require more specific expertise, such as creative writing knowledge \cite{amin2025composable} or literature expertise \cite{Yeh2026-kw}.
\usercode{Visualization and UI Design Knowledge} describes the user's prior knowledge of UI design and visualization methods, libraries, and tools, such as ggplot (R), Tableau, or Vega \cite{vaithilingam_dynavis_2024}. Lastly, \usercode{GenAI Familiarity} describes users' GenAI familiarity and usage frequency, including general-purpose chatbots such as ChatGPT \cite{cao_generative_2025} or Claude \cite{amin2025composable}, which may influence users' preferences, perceptions, and interactions. 

\userlead{User Preferences}{What does the user prefer in their interaction with GenUI?} User preferences describe the various ways users want or prefer GenUI to support them. 
\usercode{Control} captures the user's preferred level of control over system outputs and their ability to override system behavior \cite{Cheng2024-sh, Chen2025-ix}. \usercode{Flexibility} captures the user's preferred degree of freedom in expressing their intentions \cite{Monteiro2026-gc, Ram2026-zb}. Although closely related to \usercode{Control} and sometimes used interchangeably in the reviewed literature, \usercode{Flexibility} emphasizes the procedural aspect of the user journey with GenUI, rather than the user's control over the outcome. Users with different levels of expertise may prefer flexibility at different levels of granularity: for instance, \cite{Monteiro2026-gc} found that expert users prefer greater flexibility in expressiveness through finer-grained controls. 
\usercode{Autonomy} records the conceptual inverse of control: how much the user wants to hand off or delegate to the tool, which can co-occur with \usercode{Control}. For instance, users may not prefer excessive autonomy, as they may find interactions and choices to become overwhelming, but may still \misc{want} to review, modify, or override system behavior \cite{vaithilingam_dynavis_2024, amin2025composable}. 
\usercode{Specification} captures the user's preferred prompting approach and precision when specifying their intent. Users may not be able to express their intent at the granularity they prefer, and GenUI can support them in resolving ambiguities \cite{Tian2023-lh}.
A related but distinct dimension is \usercode{Modality}, which captures the user's preferred input or output modality, such as text, voice, or visual approaches \cite{Gao2026-sm}. 
\usercode{Traceability} records the user's preference for inspecting and tracking the system's reasoning or actions \cite{Cheng2024-sh}.\\
\userlead{User Perceptions}{What characterizes the user's perceptions of GenUI?} 
User perceptions describe how users experience, interpret, and evaluate GenUI before, during, or after interaction. Unlike preferences, which capture the user's desired conditions, perceptions capture their subjective evaluation, or mental model, of how the system behaves. Perceptions may therefore emerge from the interaction between the user's expectations, the system's behavior, and the resulting experience.
\usercode{Agency} refers to the user's sense of agency or influence over the system's behavior \cite{Lam2026-ib}.  
\usercode{Output Quality} refers to the user's perception of the output's quality and judgement of its accuracy and  relevance \cite{Lam2026-ib, Gu2025-lz}. 
\usercode{Adaptability} captures the user's perception of the extent to which the system adapts to their changing needs or preferences \cite{Gu2025-lz}.  
\usercode{Transparency} refers to the extent to which users perceive the system's behavior, reasoning, or outputs as transparent \cite{park_bridging_2026, Beason2026-hh}. 
\usercode{Technology Acceptance} captures the associated cognitive evaluations, including perceived usefulness, ease of use, and behavioral intentions to use \cite{Gu2025-lz}. An important dimension is the \usercode{Gulf of Execution}, which captures the extent to which users experience difficulty aligning or translating their intentions into actions executed by the system. A larger gulf indicates greater difficulty in determining or carrying out the actions needed to achieve the intended outcome \cite{park_bridging_2026}. Conversely, \usercode{Gulf of Evaluation} captures the extent to which users experience difficulty interpreting and evaluating the system's state, actions, or outputs in relation to their intended goals \cite{park_bridging_2026}. A larger gulf indicates greater difficulty determining whether the system has acted appropriately or whether the resulting output satisfies the user's intentions.
\usercode{Trust} captures the user's level of trust in GenUI or perceived confidence that GenUI will behave reliably, appropriately, and in accordance with their expectations and interests \cite{Lam2026-ib, Wu2026-kd}.\\
\userlead{User Outcomes}{What changes for the user as a consequence of using GenUI?} User outcomes describe the changes or consequences that users experience as a result of interacting with GenUI. Outcomes therefore capture the effects of the interaction on the user.
\usercode{Efficiency} is the most frequently coded user outcome, which encompasses diverse operationalizations, such as the user's prompting efficiency \cite{amin2025composable}, completion time \cite{Gunklach2025-tp}, or interaction steps \cite{Chen2025-pc, Guo2021-py}.
\usercode{Workload Reduction}: Another important dimension aimed at fostering a positive change for the user is easing their work- or cognitive load \cite{Zhang2023-cf}. Here, the use of GenUI can be a double-edged sword: while it affords users extensive flexibility, it can also expose them to an overwhelming number of possibilities. Consequently, several works seek to strike an appropriate balance between guidance and flexibility, with the aim of reducing the cognitive burden associated with navigating this complexity and alleviating the user's workload \cite{Monteiro2026-gc, Gao2025-hy, Zhang2023-cf}. 
\usercode{Creativity} captures the user's ability to explore or generate new ideas. This can be achieved by helping users overcome creative blocks or encouraging users to explore novel or divergent ideas \cite{Suh2023-pb, amin2025composable}.
Finally, \usercode{Hedonic Experience} captures the affective and sensorial experiences of the user, such as enjoyment, frustration, or engagement with their task \cite{amin2025composable}.

\providecommand{\TaskUL}[1]{\textcolor{Task}{\underline{\textcolor{black}{#1}}}}
\providecommand{\taskcode}[1]{{\color{Task}\uline{\textcolor{black}{#1}}}}
\providecommand{\taskdimname}[1]{\rotatebox[origin=c]{90}{\textcolor{Task}{\textbf{\textit{#1}}}}}
\providecommand{\tasklead}[2]{\textcolor{Task}{\textbf{\textit{#1.}}}\ \textbf{#2}\ }

\subsection{Task}
The Task dimension characterizes \emph{what} people seek to accomplish when a generative interface is involved, such as the domain in which the task is situated, how well the task is specified, how far it extends across steps and people, which activities it comprises, what role the generated interface plays, what motivates its use, and which properties of the outcome are targeted (categories, codes, and definitions in Table~\ref{tab:task-dimensions}).
Because papers may describe more than one task, and tasks may comprise several activities, several Task dimensions allow multiple codes per paper.
The corpus is concentrated in particular kinds of tasks: 94\% of publications concern \taskcode{Individual} tasks, 94\% concern \taskcode{Multi-Step} tasks, and \taskcode{Data and Analytics} is the most commonly noted domain. We return to these concentrations in the discussion.

\subsubsection{Categories and Codes.}

\tasklead{Domain}{In which field of practice is the task situated?}
Domain records the field of practice in which the task is situated, not the activity performed within it. 
\taskcode{Data and Analytics} is the most frequently coded field of practice and covers tasks involving datasets, including charting, exploration, and dashboards. For example, \textit{Talk2Data} supports exploratory visual analysis by decomposing complex analytical questions into a sequence of simpler ones~\cite{Guo2021-py}, while the biomedical data discovery system of \citet{Lange2025-hj} supports exploration of biomedical datasets through generated visualizations. \taskcode{Software and Interface} \taskcode{Development} covers work whose field of practice is the making of software and interfaces themselves, such as deriving GUI prototypes from user stories in a cross-functional development process~\cite{Kretzer2025-mk} or generating structured GUI layouts that can be exported as code~\cite{Ren2026-sz}. \taskcode{Creative Production} covers work on expressive artifacts, such as semantic editing of particle-based visual effects~\cite{Monteiro2026-gc} and exploratory creative coding for generative art~\cite{Angert2023-sz}. \taskcode{Personal and Everyday Life} covers private organization and consumption, including choosing products through a malleable overview-detail interface~\cite{Min2025-yj} and taking notes from instructional videos on topics such as repair, fitness, and cooking~\cite{Zhao2025-rf}. \taskcode{Education and} \taskcode{Learning} covers instructional and learning settings, including interactive courseware~\cite{Tu2026-ee} and personalized learning plans in online education~\cite{Wang2025-ns}. 

\tasklead{Task Structuredness}{How well-structured is the task with respect to goal, path, and success criteria?}
Task Structuredness distinguishes tasks by how clearly their goal, solution path, and success criteria are specified and whether they change during execution. \taskcode{Open-Ended} is the most frequently coded level. It applies when the task specification is partial but remains stable during execution, as in exploratory visualization editing where users try several alternatives and choose among them~\cite{vaithilingam_dynavis_2024}, or prototyping in which participants explore concepts and possible solutions to a self-chosen problem~\cite{Ma2025-jh}. \taskcode{Well-Defined} applies when the goal, solution path, and success criteria are specified in advance, as in replication tasks based on a reference visualization~\cite{Xie2026-ap}. \taskcode{Evolving} applies when the task goal or requirements change during execution, as in visual analysis where analysts iteratively propose analysis tasks based on observations~\cite{zhao_lightva_2025}, or data-report authoring where users adjust analysis objectives and revise content during iterative refinement~\cite{Tian2025-js}. Iterating on an output alone does not make a task \taskcode{Evolving}; the goal or requirements themselves must change. Because a paper may describe several tasks or task conditions, different structuredness codes may occur within the same paper.

\tasklead{Task Complexity}{Over how many interdependent steps does the task extend?}
Task Complexity 
concerns the task itself rather than the number of stages in the generation process. \taskcode{Multi-Step} applies when accomplishing the task requires several interdependent steps and is coded in 94\% of the corpus, as in step-by-step querying over unfamiliar, multi-table relational data~\cite{Wang2026-ah} or iteratively prototyping a multi-screen iOS application~\cite{Beason2026-hh}. \taskcode{Single-Step} applies when the task can be accomplished in one self-contained step, such as generating a UI wireframe from a single description~\cite{Feng2023-ka, Huang2021-gk} or study tasks addressing simple intents~\cite{Chen2025-pc}. 

\tasklead{Level of Collaboration}{To what extent does the task require collaboration between people?}
Multiple participants using or evaluating a system independently still constitute \taskcode{Individual} work. \taskcode{Individual} is coded in 94\% of the corpus and includes tasks such as visual data analysis carried out by a single analyst~\cite{Hong2023-mh} and individual app prototyping by a developer~\cite{Beason2026-hh}. \taskcode{Team} applies when carrying out the task involves collaboration among a few identifiable people, as in collaborative meetings involving facilitator and participant roles~\cite{Gunasekaran2026-gy} or meeting recaps used to support discussion and consensus-building in organizational work~\cite{Asthana2023-wm}. \taskcode{Community} applies when the task is carried out by, or serves, a broader collective, as in collective resource allocation and coordination during an urban crisis~\cite{Deng2026-mv}. 

\tasklead{Activity}{Which activities does the task comprise?}
\taskcode{Content} \taskcode{Generation} is the most frequently coded activity, appearing in 74 of the 94 papers, and covers the production of a new artifact, such as producing a minimum viable product~\cite{Ma2025-jh}, generating mobile UIs from textual descriptions~\cite{Wei2023-mz}, or creating a visualization from data~\cite{Xie2026-ap}. \taskcode{Editing} covers the transformation of an existing artifact, such as providing new data to obtain an updated chart~\cite{Xie2026-ap} or reviewing and refining visualizations~\cite{Hong2023-mh}. \taskcode{Information Seeking} covers the retrieval, exploration, or condensation of information, including posing new relevant questions during structured exploration~\cite{Yan2024-th} and learning by doing while working through a machine-learning tutorial in a computational notebook~\cite{Cheng2024-sh}. \taskcode{Decision Making} covers selecting among alternatives or deciding whether to accept a recommendation, such as accepting or rejecting suggested references~\cite{Latif2022-rq}. \taskcode{Planning} covers arranging steps, resources, or schedules into a course of action, such as planning the core message and outline of a data report~\cite{Tian2025-js}.

\tasklead{Task Relation}{Is the generated interface the object of the task, or the medium through which another task is carried out?}
Under \taskcode{Interface as Artifact}, users work on the generated interface itself, as in creating and refining structured GUI layouts that can be exported as functional code~\cite{Ren2026-sz} or interactively blending design examples into a work-in-progress UI~\cite{lu_misty_2025}. Under \taskcode{Interface as Medium}, the generated interface supports work directed at another object, such as editing visualizations through synthesized widgets~\cite{vaithilingam_dynavis_2024}, refining visualizations through a conversational interface~\cite{Hong2023-mh}, or coordinating collective resources through a dynamically generated dashboard~\cite{Deng2026-mv}.

\tasklead{Situational Driver}{Which condition in the current situation drives the use of a generated interface?}
\taskcode{Workflow} \taskcode{Fragmentation} and \taskcode{Access Barrier} are the two most frequently coded drivers, appearing in 64 and 58 of the 94 papers, respectively. \taskcode{Workflow Fragmentation} applies when the prior workflow is dispersed across disconnected tools or manual steps, as in switching between separate tools for design and implementation~\cite{Gu2025-lz} or moving findings across databases, webpages, visualization tools, and a text editor~\cite{Chen2025-ua}. \taskcode{Access Barrier} applies when carrying out the task previously required expertise that the target user does not hold, such as design expertise and familiarity with visualization tools~\cite{Xie2026-ap} or professional visualization knowledge and programming ability~\cite{zhao_lightva_2025}. \taskcode{Evolving Needs} captures situations in which requirements change over time so that a fixed interface ceases to fit, as when GUI prototypes must be redesigned as formalized requirements change~\cite{Kolthoff2024-yn} or crisis requirements outpace pre-designed interface categories~\cite{Deng2026-mv}. \taskcode{Creativity Limitation} applies when existing tools or practices constrain the user's creative range, such as by limiting the space of design possibilities~\cite{Gao2026-sm} or offering limited expressivity and customization~\cite{Dibia2019-hk}. \taskcode{Possibility-Seeking} applies when no fixed target is specified and interaction is oriented towards exploring what the system affords, as when users lack well-defined analytical goals for a dataset~\cite{Li2025-st} or seek to discover what can be done with AI and what outcome they want~\cite{Riche2025-tc}. \taskcode{Coordination Breakdown} applies when existing channels fail to support coordination under fragile or time-critical conditions, as in crisis coordination where critical needs remain buried in fragmented messaging~\cite{Deng2026-mv} or asynchronous coordination when participants cannot attend meetings~\cite{Asthana2023-wm}.

\tasklead{Desired Outcome}{Which property should the outcome have?}
\taskcode{Effort Reduction} is the most frequently coded outcome, appearing in 82 of the 94 papers, and applies when the outcome can be obtained with less time or manual effort, as in reducing the time and effort required for UI prototyping~\cite{Wei2023-mz}. \taskcode{Iteration Support} covers refinement or recombination across successive rounds, such as revisiting previous queries and results~\cite{Wang2026-ah} or supporting iterative follow-up conversations during complex information exploration~\cite{Yan2024-th}. \taskcode{Output Reliability} applies when the outcome is intended to be correct, consistent, or dependable, as in grounding responses in reliable evidence that users can verify~\cite{Yan2024-th} or avoiding generated edits that manipulate a visualization in unexpected ways~\cite{vaithilingam_dynavis_2024}. \taskcode{User Control} captures outcomes that preserve users' authority over, or insight into, how they are produced, as in steering AI responses through generated refinement options~\cite{Drosos2025-sp} or using configuration interfaces to inspect and tune generated program behavior~\cite{Aveni2025-po}. \taskcode{Creativity Support} covers outcomes that extend expressive or exploratory range, such as design matrices that inspire new solutions~\cite{Ma2025-jh} or serendipitous UI blends~\cite{lu_misty_2025}. \taskcode{Malleability} applies when the generated outcome remains structurally adjustable, as when users can incrementally add, remove, or regenerate elements of a generated layout~\cite{Ren2026-sz}. \taskcode{Personalization} applies when the outcome is fitted to an individual's context or preferences, such as intervention experiences adapted to the person and situation~\cite{Bhattacharjee2026-pw} or notes whose format can be selected for individual preferences and usage scenarios~\cite{Zhao2025-rf}.

\providecommand{\InteractionUL}[1]{\textcolor{interaction}{\underline{\textcolor{black}{#1}}}}
\providecommand{\intcode}[1]{{\color{Interaction}\uline{\textcolor{black}{#1}}}}
\providecommand{\intdimname}[1]{\rotatebox[origin=c]{90}{\textcolor{Interaction}{\textbf{\textit{#1}}}}}
\providecommand{\intlead}[2]{\textcolor{Interaction}{\textbf{\textit{#1.}}}\ \textbf{#2}\ }

\subsection{Interaction}

The Interaction aspect characterizes the exchange between the user and the generated interface as it can be observed on screen: how generation enters the interface, how users act on its output, and what the system returns through it. Following Lee et al.~\cite{lee_design_2024}, we locate categories along this interaction loop using three prefixes. \textit{UI} dimensions describe how generation is initiated and presented (Invocation, Differentiation, Inspection, Explanation), \textit{User} dimensions describe what the users direct and act on generation (Steering, Uptake, Mutability), and \textit{System} dimensions describe what is delivered through the interface (Scope, Multiplicity, Evolution). Here, \textit{System} denotes the backend side of the interaction loop as it appears to the user, not the mechanism that produces the interface, which belongs to the Technology aspect. We coded only what a figure, demonstration, or study description showed that users could see or do; Evolution is ordinal and mutually exclusive, while all other dimensions allow several codes per paper. Table~\ref{tab:interaction-dimensions} summarizes all dimensions, codes, and definitions.

\subsubsection{Categories and Codes}

\intlead{UI - Invocation}{What initiates a generation event?} Invocation records who or what starts a generation, independently of what it produces, which is coded under Scope. An \intcode{Explicit user request} occurs when the user actively requests generation through a natural-language prompt, generate button, or task submission. This is the dominant path in the corpus: DynaVis users describe an edit to obtain a widget~\cite{vaithilingam_dynavis_2024}, while Jelly users request an interface for a task~\cite{cao_generative_2025}. \intcode{Action by-product} occurs when generation follows a user action that was not meant to generate, such as an upload, capture, or selection. DashBot generates a dashboard after a dataset is loaded~\cite{Deng2023-op}, and Intent Lenses derives lenses from a newly captured photo~\cite{Ram2026-zb}. A \intcode{State trigger} fires when a named condition becomes true, such as a mismatch between artifacts or a metric crossing a threshold. The user-story assistants of Kretzer et al.~\cite{Kretzer2025-mk} and Kolthoff et al.~\cite{Kolthoff2024-yn} detect prototype components missing from user stories and generate or recommend corresponding elements. \intcode{System anticipation} instead describes generation initiated without either a user request or an explicit firing condition, in anticipation of an unexpressed need. LightVA proposes and executes follow-up analyses that produce new visualizations~\cite{zhao_lightva_2025}, while C-A2Meet introduces role-aware widgets during meetings~\cite{Gunasekaran2026-gy}. State trigger and system anticipation therefore differ in whether the paper specifies a triggering condition; a system may exhibit both.

\intlead{UI - Differentiation}{How can the user tell generated from non-generated parts?} Differentiation captures how generated elements are distinguished in the steady state after adoption, considering the entire visible surface, including the fixed host interface. \intcode{Spatial separation}, the generated output occupies a dedicated panel, column, sidebar, or other region, as in DynaVis~\cite{vaithilingam_dynavis_2024} or BISCUIT~\cite{Cheng2024-sh}. \intcode{Visual marking} distinguishes generated elements in place through borders, colors, badges, or origin labels. Data Formulator 2 marks AI-derived fields distinctly from original data~\cite{Wang2025-gu}, and Kretzer et al.~\cite{Kretzer2025-mk} similarly mark generated components. \intcode{Media} \intcode{difference}, generated output appears in a different medium from the user's contribution, making its origin perceptually evident. GenerativeGUI renders GUI widgets inside a text conversation~\cite{Hojo2025-nw}, and TaskArtisan turns sketches and voice into interactive widgets~\cite{Chen2025-ua}. \intcode{On-demand revelation} makes provenance visible only when requested, for example through a toggle or link. Data Formulator 2's data threads reveal which fields and charts descend from which generation step~\cite{Wang2025-gu}, while Misty lets users trace which screen regions a blend altered~\cite{lu_misty_2025}. \intcode{Unmarked} denotes a real boundary between generated and hand-authored content that the interface does not signal, as in MorphGUI~\cite{Calo2026-zq} or DuetUI~\cite{Xu2026-zl}. \intcode{None (all generated)} applies when everything on screen is generated, and nothing is to tell apart, as in AlignUI~\cite{Liu2026-sw} and the mock-up generator of Huang et al.~\cite{Huang2021-gk}.

\intlead{UI - Inspection}{How can the user examine what was generated?} Inspection covers mechanisms for looking behind the rendered surface, whereas the reasons behind an output belong to Explanation. A \intcode{Process trace} exposes intermediate generation states, such as pipeline steps, a reasoning tree, or checkpoints. ChartGPT lets users check and modify intermediate reasoning outputs~\cite{Tian2023-lh}, while DeepVIS exposes the reasoning steps leading to a visualization~\cite{Shuai2026-cr}. \intcode{Source exposure} makes the artifact's underlying representation readable, such as generated code, specifications, or structure trees. Athena exposes intermediate app representations~\cite{Beason2026-hh}, while DynEx displays synthesized design code~\cite{Ma2025-jh}. \intcode{Source linking} connects generated elements back to the input or source material that produced them: YAC links generated text to its underlying data~\cite{Lange2026-ou}, while NoteIt links extracted notes to the corresponding video segments~\cite{Zhao2025-rf}. Under \intcode{Output history}, users \misc{inspect} generation by comparing current and earlier outputs, as in Data Formulator 2's iteration history~\cite{Wang2025-gu} and Spellburst's branching generation graph~\cite{Angert2023-sz}. \intcode{None} denotes systems with no mechanism for looking behind the rendered surface, such as GenerativeGUI~\cite{Hojo2025-nw} or the mind-map creator of Tang et al.~\cite{Tang2025-uw}. \intcode{Information absent} is used when the paper does not provide enough evidence to code the dimension.

\intlead{UI - Explanation}{How does the system explain its output?} Explanation records whether the system accounts for what it produced, whatever the moment at which it does so. \intcode{Rationale} covers natural-language justifications, chain of thought, or answers to why-questions. StepMIND provides stepwise explanations for stages in a generated analysis pipeline~\cite{Wu2026-kd}, while Intelligent Drill-Down explains the findings behind recommended drill-down paths~\cite{Zheng2026-hn}. \intcode{Interpretation readback} exposes the system's understanding of the input, including inferred intent, goals, or defaults. YAC presents structured text reflecting the intent inferred from a query~\cite{Lange2026-ou}, while Intent Lenses reifies inferred capture-time intent into a readable object~\cite{Ram2026-zb}. \intcode{Confidence} communicates uncertainty through scores, probabilities, or self-evaluation, as in VIDEE's evaluations of executed steps~\cite{Lee2025-eu} and DataScout's scores for retrieved data facts~\cite{Chen2025-ix}. \intcode{None} denotes systems such as DynaVis~\cite{vaithilingam_dynavis_2024} and MAIC-UI~\cite{Tu2026-ee}. \intcode{Information absent} is used when the paper does not permit coding. A marker indicating only that an element was generated belongs to Differentiation; a link connecting an element to its source belongs to Inspection.

\intlead{User - Steering}{How does the user steer what gets generated?} Steering captures the user's observable action; the signal ultimately passed to the model is coded under Conditioning Input in the Technology aspect. \intcode{Intent specification}, the most common steering channel, occurs when users express a goal in natural language, as in NL2INTERFACE~\cite{Chen2022-ph} or Jelly~\cite{cao_generative_2025}. \intcode{Constraint specification} occurs when users set parameters or preferences that bound generation without directly editing the artifact, including through generated controls. BISCUIT users manipulate ephemeral UI to specify parameters for subsequent code generation~\cite{Cheng2024-sh}, while Story Ribbons provides toggles and filters that constrain visualizations~\cite{Yeh2026-kw}. \intcode{Source-state editing} steers generation by modifying the artifact itself or the data from which it is generated. Spellburst supports direct editing of generated code~\cite{Angert2023-sz}, while SmartUI exposes an editable semantic structure from which the interface is regenerated~\cite{Sheng2026-vd}. \intcode{Demonstration} steers by example, such as a sketch or an operation demonstrated on an instance. Misty blends screenshots and sketches into a work-in-progress UI~\cite{lu_misty_2025}, while TaskArtisan generates widgets from sketches and voice descriptions~\cite{Chen2025-ua}. \intcode{No steering} applies only when the system provides no steering channel at all, as in Data2Vis~\cite{Dibia2019-hk} or Lighthouse~\cite{Deng2026-mv}.

\intlead{User - Uptake}{How does the user take up the generated UI?} Uptake describes what happens to the output once delivered; several codes typically co-occur. \intcode{Direct adoption}, the output immediately becomes the working interface without an intervening validation step, as in DynaVis~\cite{vaithilingam_dynavis_2024} or GenerativeGUI~\cite{Hojo2025-nw}. \intcode{Reviewed adoption}, users validate a preview or intermediate step before it enters the working interface. AutoStructGUI previews candidate layouts before instantiation~\cite{Ren2026-sz}, while VIDEE asks users to approve task decomposition before execution~\cite{Lee2025-eu}. \intcode{Discard and retry} captures the affordance to reject an output and regenerate, as in MorphGUI~\cite{Calo2026-zq} or Athena~\cite{Beason2026-hh}. \intcode{Scaffold}, the output is not the endpoint: it feeds code, a document, or a decision made elsewhere. BISCUIT's ephemeral UIs scaffold notebook code generation~\cite{Cheng2024-sh}, while Luminate's generated design space supports users' subsequent writing~\cite{Suh2023-pb}. \intcode{Reference only} applies when the output remains outside the working interface and serves only as inspiration or a starting point, as with the mock-ups of Huang et al.~\cite{Huang2021-gk} and the screens of Wei et al.~\cite{Wei2023-mz}. Finally, \intcode{Accumulation} captures successive outputs that coexist rather than replace one another: Lange et al.'s biomedical assistant progressively builds a dashboard~\cite{Lange2025-hj}, while AI-Instruments keeps generated instruments as reusable objects~\cite{Riche2025-tc}.

\intlead{User - Mutability}{To what extent can the user reshape the generated UI?} Mutability codes the editing affordances the system offers, not what a skilled user could achieve outside them; the first four codes are ordered and we record the highest level offered, plus Revertible when present. \intcode{Locked (end-user)} denotes output with no or negligible reshaping affordances, as in GenerativeGUI~\cite{Hojo2025-nw} and GUIDE's generated intervention flows~\cite{Bhattacharjee2026-pw}. \intcode{Parametrically adjustable}, users adjust outputs through controls without touching its structure, as with DynaVis edit parameters~\cite{vaithilingam_dynavis_2024} and YAC's adjustment widgets~\cite{Lange2026-ou}. \intcode{Structurally malleable}, users can add, remove or rearrange elements, as in Jelly~\cite{cao_generative_2025} or the malleable overview-detail interfaces of Min et al.~\cite{Min2025-yj}. \intcode{Fully open} allows unrestricted reshaping,  including direct editing of generated code, as in Spellburst~\cite{Angert2023-sz} or DynEx~\cite{Ma2025-jh}. \intcode{Revertible} indicates that users can return to a previous state, as in Data Formulator 2's navigable iteration history~\cite{Wang2025-gu} and Li et al.'s rollback mechanism~\cite{Li2025-st}. If an edit continuously re-derives the rest of the interface, that behavior is treated as part of the editing affordance and coded here rather \misc{than} under Evolution.

\intlead{System - Scope}{How much does a single generation produce?} Scope captures the output of one generation event, rather that the surrounding workspace or session-level accumulation. A \intcode{Widget/Component} is an isolated unit within an existing structure, as in DynaVis~\cite{vaithilingam_dynavis_2024} or Ply~\cite{Aveni2025-po}. A \intcode{Region/Panel} occupies a dedicated area within a larger interface, such as BISCUIT's ephemeral UIs~\cite{Cheng2024-sh} or the widgets GenerativeGUI embeds in a chat~\cite{Hojo2025-nw}. A \intcode{Screen/Page} is a complete screen or self-contained one-screen application, as with Jelly~\cite{cao_generative_2025} or MorphGUI~\cite{Calo2026-zq}. \intcode{Multi-screen} covers multiple screens or steps produced in one event, as in Athena~\cite{Beason2026-hh} or GUIDE~\cite{Bhattacharjee2026-pw}. \intcode{Layout Structure} covers a generated structural skeleton, as with the layout trees of AutoStructGUI~\cite{Ren2026-sz}. Thus, a chart within a hand-designed page is a \intcode{Widget/Component}, while turn-based interfaces are coded by what one turn produces.

\intlead{System - Multiplicity}{How many alternatives does a single generation offer?} Multiplicity captures the choice the user is given among generated candidates. \intcode{Single output} presents one result at a time, as in Jelly~\cite{cao_generative_2025} or MorphGUI~\cite{Calo2026-zq}. \intcode{Fixed alternatives} presents a bounded candidate set, as with the screens of Wei et al.~\cite{Wei2023-mz} or the candidate layouts of AutoStructGUI~\cite{Ren2026-sz}. \intcode{Open gallery}, allows users to request additional candidates before committing to one, as in Luminate~\cite{Suh2023-pb} and DynEx~\cite{Ma2025-jh}. Internally generated candidates do not count unless exposed to the user; without visible choice, the system is coded as \intcode{Single output}.

\intlead{System - Evolution}{Between explicit user actions, does the generated UI change on its own?} Evolution captures autonomous change to the generated UI; changes attributable to a user action are excluded. \intcode{Static} denotes no autonomous change, as in most systems, including DynaVis~\cite{vaithilingam_dynavis_2024} and Misty~\cite{lu_misty_2025}. \intcode{Context-} \intcode{adaptive} changes within a session in response to state or context, as in C-A2Meet's role-aware widgets~\cite{Gunasekaran2026-gy} or CoExplorer's adaptation of window layouts and tools~\cite{Park2024-th}. \intcode{Personalized over time} carries adaptation across sessions through stored schema, memory, or learned preferences; Lighthouse is the only such case in the corpus~\cite{Deng2026-mv}. Internal refinement inside the generation event, such as verify-and-repair, belongs to Control Flow rather than Evolution.

\providecommand{\TechnologyUL}[1]{\textcolor{technology}{\underline{\textcolor{black}{#1}}}}
\providecommand{\techcode}[1]{{\color{Technology}\uline{\textcolor{black}{#1}}}}
\providecommand{\techdimname}[1]{\rotatebox[origin=c]{90}{\textcolor{Technology}{\textbf{\textit{#1}}}}}
\providecommand{\techlead}[2]{\textcolor{Technology}{\textbf{\textit{#1.}}}\ \textbf{#2}\ }

\subsection{Technology}

GenUI systems differ in the interface structures they generate, the constraints imposed on generation, and the mechanisms for subsequent modification. The Technology dimension examines these differences through seven categories describing the generated artifact and its production process. Analysis focuses on the generated interface, including when embedded within a larger application. Table~\ref{tab:technology-dimensions} presents the dimensions, codes, and definitions.

\subsubsection{Categories and Codes}

\techlead{Representation}{In what representational form does the generation process produce the interface?}
Representation records the form of the generated interface artifact.
A \techcode{Declarative Specification} is a structured description of interface elements, control parameters, composition, relations, or interaction flow that UI-specific software translates into an interface.
Data2Vis generates Vega-Lite specifications that are subsequently rendered as charts~\cite{Dibia2019-hk}.
\techcode{Executable Code} identifies runnable UI source code as the principal generated artifact.
DynaVis generates HTML and JavaScript for widgets in a visualization editor~\cite{vaithilingam_dynavis_2024}.
Athena exports generated SwiftUI source code to Xcode for compilation and further development~\cite{Beason2026-hh}.
A \techcode{Visual Artifact} is a chart, image, wireframe, diagram, or report produced directly by learned generation.
UI-Diffuser generates images of mobile interfaces from textual descriptions and component layouts~\cite{Wei2023-mz}.
A \techcode{Multi-Form Bundle} comprises distinct interface artifacts produced by learned generation in two or more representational forms.

\techlead{Component Vocabulary}{What element vocabulary does the generation draw from?}
Component Vocabulary describes the elements available for interface generation and constraints on their composition.
A \techcode{Compositional Schema} specifies relations among elements through a grammar, hierarchy, slot structure, or mapping rule.
In Jelly, annotations for data type, functional role, rendering type, and editability guide mappings from schema attributes to widgets and view compositions~\cite{cao_generative_2025}.
A \techcode{Component Library} supplies a finite catalog of reusable widgets, controls, views, or chart types.
BISCUIT builds ephemeral interfaces from Gradio's component library~\cite{Cheng2024-sh}.
A system may use both a library to specify available elements and a schema to constrain composition.
\techcode{Domain Primitives} define elements through application-specific objects, actions, parameters, or relations.
Ply generates configuration interfaces for sensor and linkage parameters, such as brightness increments and repeat intervals~\cite{Aveni2025-po}.
\techcode{Platform Vocabulary} applies when no application-specific vocabulary is reported and the implementation language or framework supplies available elements and structures.
MorphGUI generates React components and compiles them with Babel~\cite{Calo2026-zq}.
\techcode{Open Set} requires explicit evidence that generation can introduce element types beyond any predefined inventory.
Predefined vocabularies can still support an open-ended space of interface outcomes through the composition of existing elements.

\techlead{Persistence}{What is the lifecycle of the generated interface?}
Under \techcode{Fixity}, the generated interface remains available for use without mechanisms for regeneration, revision, or versioning.
With \techcode{Regeneration}, subsequent generation replaces the previous result, whereas \techcode{Revision} makes successive edits or extensions to the same durable artifact across the session.
Park et al. support revision by providing the model with the previous React code and a semantic description of the requested change.
The revised source is then rendered as the interface and used as input to the next operation~\cite{park_bridging_2026}.
\techcode{Versioning} preserves access to prior states through explicit checkpoints, alternatives, branches, provenance, or rollback.
Misty stores each blend as a new source node and retains earlier nodes, so users can compare states and resume from any point~\cite{lu_misty_2025}.
Regeneration, Revision, and Versioning may coexist, and all supported mechanisms are recorded.

\techlead{Learned and Deterministic Split}{Which interface choices are made by the model versus system software?}
Learned and Deterministic Split describes how learned generation and deterministic software specify the interface's elements, composition, and behavior.
Under \techcode{Learned to Final Form}, the model produces runnable UI code or a visual artifact, and deterministic software executes or renders the specified interface choices.
Under \techcode{Learned to} \techcode{Specification}, the model expresses interface choices through a UI-specific intermediate representation, which deterministic mappings translate into concrete components, composition, or behavior.
Jelly translates a generated task model and UI specification into predefined widgets and view compositions~\cite{cao_generative_2025}.
In \techcode{Template-Constrained} \techcode{Assembly}, predefined software structures establish the composition of the generated unit, while learned generation selects, configures, or fills its parts.

Deterministic parsing, validation, repair, or rendering preserves the assigned code when it retains the interface choices expressed by the model.
In DynaVis, the model generates widget structure and callback logic, after which post-processing rewrites conflicting HTML identifiers and corresponding callback references~\cite{vaithilingam_dynavis_2024}.
This transformation preserves the widget's structure and behavior, so the system is coded as \techcode{Learned to Final Form}, with post-processing recorded in the coding comments.
Representation records the form of the generated artifact; Split records how learned generation and deterministic software jointly produce the interface.

\techlead{Control Flow}{How is the generation process organized?}
Operations that create, transform, inspect, and select generated outputs form a \techcode{Fixed Pipeline} when their stages and branches are established before generation begins.
After planning, Athena updates the affected storyboard, data model, and GUI skeletons in a predefined order before generating SwiftUI code~\cite{Beason2026-hh}.
A \techcode{Human Checkpoint} makes continuation or repeated generation conditional on human selection, editing, approval, or rejection.
In DynEx, users test and approve the code at each step before generation proceeds~\cite{Ma2025-jh}.
\techcode{Agent Orchestration} delegates operations dynamically among specialized learned roles or tools.
LightVA dynamically coordinates a planner and executor based on task state.
Its learned assessment of task completion determines further decomposition~\cite{zhao_lightva_2025}.
Using execution results, validation outcomes, scores, or machine critique as input to a further generation step by the model constitutes \techcode{Machine Refinement}.
\techcode{Single Pass} involves one substantive learned operation that produces the interface.
Data2Vis translates a dataset into a Vega-Lite specification through a single sequence-to-sequence generation step~\cite{Dibia2019-hk}.
All applicable codes are recorded, so a pipeline with a repair loop receives both \techcode{Fixed Pipeline} and \techcode{Machine Refinement}.
Deterministic post-processing is described under Learned and Deterministic Split.

\techlead{Conditioning Input}{What conditions the generation?}
Generation can combine a \techcode{Text Prompt}, which provides natural-language instructions, with \techcode{Interaction State}, including conversation history, prior prompts, selections, and other information accumulated through use.
\techcode{Structured Data} comprises datasets, tables, schemas, JSON objects, knowledge graphs, and other machine-readable records.
Jelly uses previous requests and its persistent data model to condition subsequent generation~\cite{cao_generative_2025}.
A \techcode{Source Artifact} is an existing document, codebase, presentation, or interface that the system transforms, including a previously generated interface.
\techcode{Perceptual} \techcode{Media} includes images, screenshots, sketches, audio, and video interpreted directly by the model.
Misty uses the current React and Tailwind source together with a screenshot or hand-drawn sketch to generate a blend, combining \techcode{Source Artifact} and \techcode{Perceptual Media}~\cite{lu_misty_2025}.
Several input types may condition the same generation, and all applicable codes are recorded.
Invocation in the Interaction aspect describes the action or event that initiates generation.

\techlead{Evaluation}{Who or what assesses the generated interface, and what properties?}
Evaluation records the source of assessment and the properties examined.
\techcode{Human} covers assessments by participants, experts, authors, or annotators.
\techcode{Automated} covers assessment through metrics, tests, validators, or model-based judges.
Both codes are recorded when a paper reports both sources of evidence.

\techcode{Usability and Experience} covers ease of use, workload, satisfaction, preference, and learnability.
\techcode{Task Performance} covers observable success, completion time, efficiency, errors, and attempts.
In the DynaVis study, participants described easier repeated edits and immediate visual feedback from the generated widgets, providing \techcode{Human} evidence for \techcode{Usability and Experience}.
Recorded completion times and subtask failures provided evidence for \techcode{Task} \techcode{Performance}~\cite{vaithilingam_dynavis_2024}.
\techcode{Agency and Workflow} concerns user control over the interface and its generation, editability, predictability, exploration, iteration, reuse, and fit with existing practice.
Park et al. assessed output interpretability, controllability, ease of modification, and refinement predictability~\cite{park_bridging_2026}.

\techcode{Technical Correctness} covers functional, syntactic, semantic, reliability, and fidelity requirements.
Athena combines Swift compiler diagnostics with author inspection of navigation errors, providing both \techcode{Automated} and \techcode{Human} assessments of technical correctness~\cite{Beason2026-hh}.
\techcode{Design Quality} concerns layout, aesthetics, communicative clarity, relevance, and diversity.
\techcode{Downstream Outcome} covers learning, creativity, insight, trust, motivation, and domain utility beyond immediate interface operation.
Story Ribbons evaluates the insight and trust supported by its generated storyline visualizations~\cite{Yeh2026-kw}.
All evaluation codes refer to evidence about the generated interface.
A study receives \techcode{None} when it reports no assessment of the generated interface, including when evaluation is restricted to the surrounding host system or another artifact.

\section{Discussion}

\subsection{Trends and Gaps in the Literature}

By coding our corpus of publications, we identified three key trends and gaps: a mismatch between GenUI's potential and its actual application, a narrow focus on efficiency that overlooks GenUI's broader possibilities, and a lack of attention for whom GenUI systems are designed for.

First, the literature attributes considerable potential to GenUI: 94\% of the publications describe \textcolor{Task}{Task Complexity} as \TaskUL{Multi-Step}, where fixed, pre-built interfaces no longer suffice~\cite{Wang2026-ah}. However, 51\% of the systems generate only individual \InteractionUL{Widgets} or \InteractionUL{Components} \cite{Deng2026-mv,Kolthoff2024-yn} for the \textcolor{Interaction}{System - Scope} and 26\% a full \InteractionUL{Screen}~\cite{park_bridging_2026,Yeh2026-kw}. 
73\% of the systems deliver a \InteractionUL{Single }\InteractionUL{output}~\cite{Beason2026-hh}, some (34\%) offer \InteractionUL{Fixed }\InteractionUL{alternatives}~\cite{Suh2023-pb, Ma2025-jh} for the \textcolor{Interaction}{System - Multiplicity}, which indicates that the open-ended space of GenUI is rarely presented to the user (4\%). This mismatch between GenUI's claimed potential and its actual application in research represents a central gap that remains largely unaddressed.

Second, 87\% focus primarily on \TaskUL{Effort }\TaskUL{Reduction}~\cite{Wei2023-mz} as the \textcolor{Task}{Desired Outcome}. However, 36\% of the publications state \TaskUL{Evolving }\TaskUL{Needs} as the \textcolor{Task}{Situational Driver} to justify the use of GenUI, so a fixed interface no longer fits~\cite{Kretzer2025-mk}.
However, in 90\% the \textcolor{Interaction}{UI - Invocation}
is by \InteractionUL{Explicit }\InteractionUL{user }\InteractionUL{request}~\cite{Hojo2025-nw}, and 83\% of the systems do not change on their own after the initial generation (\textcolor{Interaction}{System - Evolution}: \InteractionUL{Static})~\cite{Bhattacharjee2026-pw,Wei2023-mz}; only 15\% adapt to context within a session and 2\% carry any adaptation across sessions. Aside from one system that anticipates a need~\cite{Xu2026-zl}, none of the others take proactive initiative. New possibilities with GenUI, such as fostering exploration, supporting creativity and iterative workflows, and enabling alternative forms of decision-making are rarely described. Focusing on efficiency, existing research overlooks the potential of GenUI and its use cases.

Third, current research focuses on how interfaces can be generated rather than building an understanding of \textcolor{User}{User Outcomes} or \textcolor{User}{User Preferences}. User needs are rarely identified, as authors typically construct an idealized target audience and its needs through \textcolor{User}{User Prerequisites}. This lack of attention to users extends to a structural level: while 94\% of the publications examine \TaskUL{Individual} interactions with systems~\cite{Hong2023-mh,Beason2026-hh}, only a minority analyze systems for a \TaskUL{Team} (6\%) or \TaskUL{Community} \textcolor{Task}{Level of Collaboration} (2\%)~\cite{Gunasekaran2026-gy,Deng2026-mv}. Collaborative generative interfaces thus remain largely unexplored, although a few papers touch on the idea.

\subsection{Ethical Implications of GenUI}

Beyond these research gaps, GenUI raises ethical implications, particularly regarding who the technology has been evaluated for and who holds responsibility for its generation.

Another gap but rather an ethical issue is that populations represented in existing studies appear to be disproportionately WEIRD (Western, Educated, Industrialized, Rich, and Democratic) and technologically proficient, identified through the \textcolor{User}{Demographic Profile}. Interacting with GenUI requires overcoming various hurdles at different stages of use, such as prompting, the interaction itself, and evaluating the generated results~\cite{Imteyaz2026-sy,jung2026uneven}, which require \UserUL{Programming }\UserUL{Skills
} or \UserUL{Visualization }\UserUL{and }\UserUL{UI }\UserUL{Design }\UserUL{Knowledge}. 
In addition to the overrepresentation of students typical to HCI user studies, it remains unclear whether findings with such an unbalanced representation of user groups can be generalized to the average user. As a young research field, it is still unclear which factors to consider to ensure the technology can be applied to the general population.

Also, responsibility for a generated interface is rarely centralized. A model proposes a specification, a deterministic renderer realizes it, a validator rejects or repairs it, and a human may only approve selected stages. Without explicit provenance, versioning, and recoverability in the \textcolor{Technology}{Control Flow}, it becomes difficult to determine why a particular interface was created, which component introduced a consequential change, and how a user can return to an earlier state. 76\% of the publications offer neither a way to revert (\textcolor{Interaction}{User - Mutability}: \InteractionUL{Revertible}), nor an \InteractionUL{Output }\InteractionUL{history} (\textcolor{Interaction}{UI - Inspection})~\cite{Hojo2025-nw}. Generated interfaces also rarely account for themselves: 43\% offer no explanation at all (\textcolor{Interaction}{UI - Explanation}: \InteractionUL{None})~\cite{Hojo2025-nw,cao_generative_2025}, 39\% only restate what the system understood of the input (\InteractionUL{Interpretation }\InteractionUL{readback})~\cite{Lange2026-ou}, 22\% justify a design choice (\InteractionUL{Rationale})~\cite{Yeh2026-kw}, and 10\% expose any confidence (\InteractionUL{Confidence})~\cite{Yan2024-th}. Several pipelines compute self-evaluation or reasoning that never reaches the interface; 20\% of the systems lack both inspection and explanation. Accountability is further weakened upstream: 63\% of the systems put the generated interface into use without any review step (\textcolor{Interaction}{User - Uptake}: \InteractionUL{Direct }\InteractionUL{adoption} only)~\cite{Min2025-yj}, and in 30\% the user has no way to distinguish generated from non-generated content, either because generated parts are \InteractionUL{Unmarked} (\textcolor{Interaction}{UI - Differentiation})~\cite{Park2024-th} or ubiquitous.
The consequences of this gap extend beyond the individual user. If a generated interface causes harm by surfacing an inaccessible flow, exposing data through an unintended action path, or silently varying by user group, it is difficult to determine what went wrong, establish liability, and prevent recurrence. Therefore, generated interfaces should make their generation history inspectable and preserve recoverable states. 


\subsection{Limitations and Implications for GenUI}

This publication has several limitations. 
First, our literature review focuses primarily on HCI publications that also describe interactions with users, analyzed within a sociotechnical perspective, which led us to exclude certain publications from the analysis. \pointtwo{As only 12 of the 94 publications stem from the keyword search, the corpus substantially depends on the citation network of the seed papers. We deliberately limited the keyword search to HCI venues because GenUI terminology is not yet established: outside HCI, terms such as generative interface often refer to code or layout generation without an interaction context, so broader searches would mostly return irrelevant results. This restriction also reflects our conceptual stance: GenUI is, at its core, an HCI question of how interfaces are produced for and experienced by users. As the keyword search also shaped our definition, we anchored it in the HCI community. Snowballing compensates for this restriction, as the citation network also reaches relevant work beyond HCI venues, such as Visualization, NLP, and software engineering, and work that uses different terminology. Many of the computer science papers it surfaced were excluded because they did not describe the interface or user interaction, which supports our initial scoping. The resulting HCI focus is therefore intentional and captures GenUI as a matter of interaction design rather than generation technique alone. However, work outside the seeds' citation network may be underrepresented, and the design space can be extended with new categories or codes as such work emerges.}
Second, the coding process carries an inherent risk of limited comparability, which we mitigated by having two authors code each paper independently per dimension and by iteratively discussing results in team meetings to establish a consistent understanding (inter-rater reliability is reported in the Methods section). Third, there are methodological limitations:
Our corpus includes 19 arXiv preprints (20\% of included publications), which have not yet undergone the same screening and quality control as peer-reviewed work. We include them to capture the most state-of-the-art systems, despite slower review cycles.


Despite these limitations, our analysis reveals several areas for further research. Advancing GenUI as a field requires not only technical progress, but also a stronger understanding of user needs and societal implications. A significant body of work focuses on how accurately GenUI systems infer or align with user intent, yet they primarily frame the issue as a system capability, focusing on which features to improve rather than understanding what users prefer or how they benefit most from the interaction. Future research should focus more strongly on users' needs, the benefits they expect, and more importantly what is necessary that GenUI proves to add value to users. 

Also, the real-world use of GenUI remains under-explored. Many evaluations rely on short-term, controlled tasks, making it difficult to assess how GenUI fits into real-life use cases and long-term practices. Therefore, future work should move beyond short-term, controlled evaluations towards field studies and longitudinal deployments that capture how GenUI systems are adopted, appropriated, and integrated into everyday practices.

\subsection{Use Case Scenarios for the Design Space} \label{UseCases}

We present two scenarios illustrating how the design space guides future research toward the gaps identified above.

\textit{Design scenario.} Taylor, a researcher at an HCI group, wants to enhance their mathematics learning system with GenUI to support individual learning paths for students solving equations. Examining the design space, Taylor identifies categories already defined by the current system, such as \textcolor{Task}{Task }\misc{Relation} (\TaskUL{Interface }\TaskUL{as }\TaskUL{a }\TaskUL{Medium}) or \textcolor{Interaction}{User - Steering} (\InteractionUL{Constraint }\InteractionUL{specification}) to keep pedagogical control. However, Taylor realizes that many categories of their system need to be defined and extended further than initially anticipated, beyond effort reduction, toward supporting students' evolving needs. Taylor needs further information on the \textcolor{User}{User Prerequisites} (\UserUL{GenAI }\UserUL{Familiarity}) and the \textcolor{Interaction}{User - Uptake}. Regarding the technical details, Taylor needs to involve the development team to clarify questions regarding \textcolor{Technology}{Component Vocabulary} and \textcolor{Technology}{Control Flow}. To weigh the impact on \misc{\textcolor{Task}{Desired Outcome}} and \textcolor{Interaction}{User - Mutability} for students' learning, Taylor facilitates a collaborative design session with students and researchers, using the design space as a basis for discussion. This helps ensure important decisions are not overlooked -- for instance, without explicitly considering \textcolor{Interaction}{User - Uptake}, Taylor might have shipped a system that silently adapts problem difficulty, leaving students unaware of the changing equations and undermining Taylor's pedagogical control.

\textit{Analysis scenario.} Rowan works for an NGO that advocates for ethical and transparent AI. They have heard about GenUI, but raised concerns, as our identified gap about responsibility could enable novel biases and harm, such as dark patterns, not yet well understood in GenUI.
To understand where such harm could arise, Rowan uses our design space. Based on the \textcolor{Task}{Activity}, different risks could arise in GenUI: diffused \textcolor{Technology}{Control Flow} combined with \textcolor{Interaction}{UI - Inspection} (\InteractionUL{None}) obscures why an interface changed, while \textcolor{User}{User Perceptions} (\UserUL{Transparency}) paired with the same lack of inspection bears a particular risk for dark patterns. \textcolor{Interaction}{User - Mutability} and \textcolor{Technology}{Evaluation}, in turn, may support detecting them. Using the design space and annotated publications, Rowan analyzes a specific system's potential harm and impact, gaining clear guidance on what influences the generation and how it affects the outcome and end-user interaction. From this analysis, Rowan develops guidelines on ethical GenUI design, outlining the potential influences behind dark patterns in GenUI.

\section{Conclusion}

In this publication, we propose an operational definition and a design space for GenUI. Through the collaboration of 51 researchers and systematic literature review, we define 30 categories and 151 codes among four theory-based dimensions for GenUI. This provides a shared vocabulary for consistently identifying and comparing GenUI systems, highlighting areas that are under-explored and offering concrete directions for future research.

\begin{acks}
We thank Elena Glassman and Jo Vermeulen for their valuable feedback on the literature review, Hendrik Heuer and Mingyuan Zhong for their initial contribution as team members which had to withdraw their authorship due to other priorities, and lastly Martin Hänel, Momoka Furuhashi, Jeffrey Avila, Andreas Göldi and Mila Jegerlehner for their valuable feedback throughout the process in writing this publication. 
\end{acks}

\section*{Ethics and Privacy Statement}

In this work, we present a definition and design space for GenUI. This work synthesizes previously published literature and involves no user study or collection of new user data. The assessment of the ethical practices underlying the reviewed works is limited to what is reported in the respective publications. We could not independently verify the ethical practices of studies for which relevant details were absent, and inclusion in our review should not be interpreted as an endorsement.
The design space aims to support the development of GenUI but could also facilitate privacy-invasive personalization, manipulative interactions, inaccessible or discriminatory experiences, and diminished user agency. GenUI may require greater user data collection, introducing trade-offs between personalization, privacy, and user control. We encourage practitioners and researchers applying this design space to consider transparency, meaningful user control, data minimization, accessibility, fairness, and safety when designing and evaluating GenUI.

\bibliographystyle{ACM-Reference-Format}
\bibliography{dup_removed_bib}

@article{jung2026uneven,
author = {Suhwan Jung and Sujeong Han and Ga Young Yoo and Stefan Pasch and Yong Gu Ji and Hyochang Kim and Min Chul Cha},
title = {Uneven by Design: How Generative AI Interfaces Reinforce Digital Divides Across Modalities},
journal = {International Journal of Human–Computer Interaction},
volume = {0},
number = {0},
pages = {1--32},
year = {2026},
publisher = {Taylor \& Francis},
doi = {10.1080/10447318.2026.2719091},
URL = { 
        https://doi.org/10.1080/10447318.2026.2719091
},
eprint = { https://doi.org/10.1080/10447318.2026.2719091
}
}

@inproceedings{lee_design_2024,
	address = {Honolulu HI USA},
	title = {A {Design} {Space} for {Intelligent} and {Interactive} {Writing} {Assistants}},
	isbn = {979-8-4007-0330-0},
	url = {https://dl.acm.org/doi/10.1145/3613904.3642697},
	doi = {10.1145/3613904.3642697},
	language = {en},
	urldate = {2025-10-22},
	booktitle = {Proceedings of the {CHI} {Conference} on {Human} {Factors} in {Computing} {Systems}},
	publisher = {ACM},
	author = {Lee, Mina and Gero, Katy Ilonka and Chung, John Joon Young and Shum, Simon Buckingham and Raheja, Vipul and Shen, Hua and Venugopalan, Subhashini and Wambsganss, Thiemo and Zhou, David and Alghamdi, Emad A. and August, Tal and Bhat, Avinash and Choksi, Madiha Zahrah and Dutta, Senjuti and Guo, Jin L.C. and Hoque, Md Naimul and Kim, Yewon and Knight, Simon and Neshaei, Seyed Parsa and Shibani, Antonette and Shrivastava, Disha and Shroff, Lila and Sergeyuk, Agnia and Stark, Jessi and Sterman, Sarah and Wang, Sitong and Bosselut, Antoine and Buschek, Daniel and Chang, Joseph Chee and Chen, Sherol and Kreminski, Max and Park, Joonsuk and Pea, Roy and Rho, Eugenia Ha Rim and Shen, Zejiang and Siangliulue, Pao},
	month = may,
	year = {2024},
	pages = {1--35},
}

@inproceedings{lee_towards_2025,
	address = {Funchal Portugal},
	title = {Towards a {Working} {Definition} of {Designing} {Generative} {User} {Interfaces}},
	isbn = {979-8-4007-1486-3},
	url = {https://dl.acm.org/doi/10.1145/3715668.3736365},
	doi = {10.1145/3715668.3736365},
	language = {en},
	urldate = {2025-09-25},
	booktitle = {Companion {Publication} of the 2025 {ACM} {Designing} {Interactive} {Systems} {Conference}},
	publisher = {ACM},
	author = {Lee, Kyungho},
	month = jul,
	year = {2025},
	pages = {489--495},
}

@inproceedings{vaithilingam_dynavis_2024,
	address = {Honolulu HI USA},
	title = {{DynaVis}: {Dynamically} {Synthesized} {UI} {Widgets} for {Visualization} {Editing}},
	isbn = {979-8-4007-0330-0},
	shorttitle = {{DynaVis}},
	url = {https://dl.acm.org/doi/10.1145/3613904.3642639},
	doi = {10.1145/3613904.3642639},
	language = {en},
	urldate = {2026-02-18},
	booktitle = {Proceedings of the {CHI} {Conference} on {Human} {Factors} in {Computing} {Systems}},
	publisher = {ACM},
	author = {Vaithilingam, Priyan and Glassman, Elena L. and Inala, Jeevana Priya and Wang, Chenglong},
	month = may,
	year = {2024},
	pages = {1--17},
}

@inproceedings{chen_genui_2025,
	address = {Madeira Portugal},
	title = {The {GenUI} {Study}: {Exploring} the {Design} of {Generative} {UI} {Tools} to {Support} {UX} {Practitioners} and {Beyond}},
	isbn = {979-8-4007-1485-6},
	shorttitle = {The {GenUI} {Study}},
	url = {https://dl.acm.org/doi/10.1145/3715336.3735780},
	doi = {10.1145/3715336.3735780},
	language = {en},
	urldate = {2025-09-25},
	booktitle = {Proceedings of the 2025 {ACM} {Designing} {Interactive} {Systems} {Conference}},
	publisher = {ACM},
	author = {Chen, Xiang 'Anthony and Knearem, Tiffany and Li, Yang},
	month = jul,
	year = {2025},
	pages = {1179--1196},
}

@article{zhao_lightva_2025,
	title = {{LightVA}: {Lightweight} {Visual} {Analytics} {With} {LLM} {Agent}-{Based} {Task} {Planning} and {Execution}},
	volume = {31},
	copyright = {https://ieeexplore.ieee.org/Xplorehelp/downloads/license-information/IEEE.html},
	issn = {1077-2626, 1941-0506, 2160-9306},
	shorttitle = {{LightVA}},
	url = {https://ieeexplore.ieee.org/document/10753451/},
	doi = {10.1109/TVCG.2024.3496112},
	language = {en},
	number = {9},
	urldate = {2025-10-25},
	journal = {IEEE Transactions on Visualization and Computer Graphics},
	author = {Zhao, Yuheng and Wang, Junjie and Xiang, Linbing and Zhang, Xiaowen and Guo, Zifei and Turkay, Cagatay and Zhang, Yu and Chen, Siming},
	month = sep,
	year = {2025},
	pages = {6162--6177},
}

@inproceedings{cao_generative_2025,
	address = {Yokohama Japan},
	title = {Generative and {Malleable} {User} {Interfaces} with {Generative} and {Evolving} {Task}-{Driven} {Data} {Model}},
	isbn = {979-8-4007-1394-1},
	url = {https://dl.acm.org/doi/10.1145/3706598.3713285},
	doi = {10.1145/3706598.3713285},
	language = {en},
	urldate = {2025-09-22},
	booktitle = {Proceedings of the 2025 {CHI} {Conference} on {Human} {Factors} in {Computing} {Systems}},
	publisher = {ACM},
	author = {Cao, Yining and Jiang, Peiling and Xia, Haijun},
	month = apr,
	year = {2025},
	pages = {1--20},
}

@inproceedings{park_bridging_2026,
	address = {Barcelona Spain},
	title = {Bridging {Gulfs} in {UI} {Generation} through {Semantic} {Guidance}},
	isbn = {979-8-4007-2278-3},
	url = {https://doi.org/10.1145/3772318.3791966},
	doi = {10.1145/3772318.3791966},
	booktitle = {Proceedings of the 2026 {CHI} {Conference} on {Human} {Factors} in {Computing} {Systems}},
	publisher = {ACM},
	author = {Park, Seokhyeon and Lee, Soohyun and Choi, Eugene and Kim, Hyunwoo and Kweon, Minkyu and Song, Yumin and Seo, Jinwook},
	month = apr,
	year = {2026},
	pages = {1--16},
}

@inproceedings{lu_misty_2025,
	address = {Yokohama Japan},
	title = {Misty: {UI} {Prototyping} {Through} {Interactive} {Conceptual} {Blending}},
	isbn = {979-8-4007-1394-1},
	shorttitle = {Misty},
	url = {https://dl.acm.org/doi/10.1145/3706598.3713924},
	doi = {10.1145/3706598.3713924},
	language = {en},
	urldate = {2025-09-25},
	booktitle = {Proceedings of the 2025 {CHI} {Conference} on {Human} {Factors} in {Computing} {Systems}},
	publisher = {ACM},
	author = {Lu, Yuwen and Leung, Alan and Swearngin, Amanda and Nichols, Jeffrey and Barik, Titus},
	month = apr,
	year = {2025},
	pages = {1--17},
}

@article{moher_preferred_2009,
	title = {Preferred {Reporting} {Items} for {Systematic} {Reviews} and {Meta}-{Analyses}: {The} {PRISMA} {Statement}},
	volume = {6},
	issn = {1549-1676},
	shorttitle = {Preferred {Reporting} {Items} for {Systematic} {Reviews} and {Meta}-{Analyses}},
	url = {https://dx.plos.org/10.1371/journal.pmed.1000097},
	doi = {10.1371/journal.pmed.1000097},
	language = {en},
	number = {7},
	urldate = {2025-10-28},
	journal = {PLoS Medicine},
	author = {Moher, David and Liberati, Alessandro and Tetzlaff, Jennifer and Altman, Douglas G. and {The PRISMA Group}},
	month = jul,
	year = {2009},
	pages = {e1000097},
}

@inproceedings{wohlin2014guidelines,
  title={Guidelines for snowballing in systematic literature studies and a replication in software engineering},
  author={Wohlin, Claes},
  booktitle={Proceedings of the 18th international conference on evaluation and assessment in software engineering},
  pages={1--10},
  year={2014}
}

@article{bostrom1977mis,
  title={MIS problems and failures: A socio-technical perspective: Part II: The application of socio-technical theory},
  author={Bostrom, Robert P and Heinen, J Stephen},
  journal={MIS quarterly},
  volume={1},
  number={4},
  pages={11--28},
  year={1977},
  publisher={Management Information Systems Research Center, University of Minnesota}
}

@article{team2025towards,
  title={Towards an AI-Augmented Textbook},
  author={Team, LearnLM and Mart{\'\i}n, Alicia and Globerson, Amir and Wang, Amy and Shekhawat, Anirudh and Iurchenko, Anna and Choudhury, Anisha and Hassidim, Avinatan and {\c{C}}akmakli, Ay{\c{c}}a and Evron, Ayelet Shasha and others},
  journal={arXiv preprint arXiv:2509.13348},
  year={2025}
}

@inproceedings{lindley2026does,
  title={What does Generative UI mean for HCI Practice?},
  author={Lindley, Si{\^a}n and Williams, Jack and Cao, Yining and Xia, Haijun and F Churchill, Elizabeth and Sellen, Abigail and Nichols, Jeffrey and R Karger, David},
  booktitle={Proceedings of the Extended Abstracts of the 2026 CHI Conference on Human Factors in Computing Systems},
  pages={1--7},
  year={2026}
}

@article{suddaby2010editor,
 ISSN = {03637425},
 URL = {http://www.jstor.org/stable/25682418},
 author = {Roy Suddaby},
 journal = {The Academy of Management Review},
 number = {3},
 pages = {346--357},
 publisher = {Academy of Management},
 title = {Editor's Comments: Construct Clarity in Theories of Management and Organization},
 urldate = {2026-09-11},
 volume = {35},
 year = {2010}
}

@inproceedings{wu_improving,
author = {Wu, Jason and Swearngin, Amanda and Krishnavajjala, Arun and Leung, Alan and Nichols, Jeffrey and Barik, Titus},
title = {Improving User Interface Generation Models from Designer Feedback},
year = {2026},
isbn = {9798400722783},
publisher = {Association for Computing Machinery},
address = {New York, NY, USA},
url = {https://doi.org/10.1145/3772318.3791567},
doi = {10.1145/3772318.3791567},
booktitle = {Proceedings of the 2026 CHI Conference on Human Factors in Computing Systems},
articleno = {1162},
numpages = {17},
location = {
},
series = {CHI '26}
}

@inproceedings{Cavez_structural,
author = {Cavez, Vincent and Imteyaz, Kashif and Cabouat, Anne-Flore},
title = {Structural Interaction: Shifting the Focus of User Interface Design},
year = {2026},
isbn = {9798400726323},
publisher = {Association for Computing Machinery},
address = {New York, NY, USA},
url = {https://doi.org/10.1145/3802974.3809476},
doi = {10.1145/3802974.3809476},
booktitle = {Companion Publication of the 2026 ACM Designing Interactive Systems Conference},
pages = {513–517},
numpages = {5},
location = {
},
series = {DIS '26 Companion}
}

@inproceedings{pott2026personalization,
  title={Personalization Of Information Systems: A Taxonomy And Research Agenda For Generative User Interfaces},
  author={Pott, Katja and Rietsche, Roman and S{\"o}llner, Matthias and Wambsganss, Thiemo},
  year={2026},
  booktitle={ECIS Proceedings}
  
}

@article{leviathan2026generative,
  title={Generative UI: LLMs are effective UI generators},
  author={Leviathan, Yaniv and Valevski, Dani and Kalman, Matan and Lumen, Danny and Segalis, Eyal and Molad, Eyal and Pasternak, Shlomi and Natchu, Vishnu and Nygaard, Valerie and Manyika, James and others},
  journal={arXiv preprint arXiv:2604.09577},
  year={2026}
}

@incollection{jameson2007adaptive,
  title={Adaptive interfaces and agents},
  author={Jameson, Anthony},
  booktitle={The human-computer interaction handbook},
  pages={459--484},
  year={2007},
  publisher={CRC press}
}

@inproceedings{horvitz1999principles,
  title={Principles of mixed-initiative user interfaces},
  author={Horvitz, Eric},
  booktitle={Proceedings of the SIGCHI conference on Human Factors in Computing Systems},
  pages={159--166},
  year={1999}
}

@incollection{leavitt1965applied,
  title={Applied organizational change in industry: Structural, technological and humanistic approaches},
  author={Leavitt, Harold J},
  booktitle={Handbook of organizations (RLE: Organizations)},
  pages={1144--1170},
  year={1965},
  publisher={Routledge}
}

@incollection{sawyer2014sociotechnical,
  title={Sociotechnical approaches to the study of information systems},
  author={Sawyer, Steve and Jarrahi, Mohammad Hossein},
  booktitle={Computing handbook},
  pages={5--1},
  year={2014},
  publisher={Chapman and Hall/CRC}
}

@article{knittel2019most,
  title={" The Most Trustworthy Coin" How Ideological Tensions Drive Trust in Bitcoin},
  author={Knittel, Megan and Pitts, Shelby and Wash, Rick},
  journal={Proceedings of the ACM on Human-Computer Interaction},
  volume={3},
  number={CSCW},
  pages={1--23},
  year={2019},
  publisher={ACM New York, NY, USA}
}

@inproceedings{lewicki2023out,
  title={Out of context: Investigating the bias and fairness concerns of “artificial intelligence as a service”},
  author={Lewicki, Kornel and Lee, Michelle Seng Ah and Cobbe, Jennifer and Singh, Jatinder},
  booktitle={Proceedings of the 2023 CHI Conference on Human Factors in Computing Systems},
  pages={1--17},
  year={2023}
}

@inproceedings{weber2021pedagogical,
  title={Pedagogical agents for interactive learning: A taxonomy of conversational agents in education},
  author={Weber, Florian and Wambsganss, Thiemo and R{\"u}ttimann, Dominic and S{\"o}llner, Matthias},
  year={2021},
    booktitle={Forty-Second International Conference on Information Systems}
}

@article{chen2008socio,
  title={A socio-technical perspective of mobile work},
  author={Chen, Leida and Nath, Ravi},
  journal={Information Knowledge Systems Management},
  volume={7},
  number={1-2},
  pages={41--60},
  year={2008},
  publisher={SAGE Publications Sage UK: London, England}
}

@inproceedings{amin2025composable,
  title={Composable prompting workspaces for creative writing: Exploration and iteration using dynamic widgets},
  author={Amin, Rifat Mehreen and K{\"u}hle, Oliver Hans and Buschek, Daniel and Butz, Andreas},
  booktitle={Proceedings of the Extended Abstracts of the CHI Conference on Human Factors in Computing Systems},
  pages={1--11},
  year={2025}
}

@inproceedings{cao2023dataparticles,
  title={DataParticles: Block-based and language-oriented authoring of animated unit visualizations},
  author={Cao, Yining and E, Jane L and Zhu-Tian, Chen and Xia, Haijun},
  booktitle={Proceedings of the 2023 CHI Conference on Human Factors in Computing Systems},
  pages={1--15},
  year={2023}
}

@book{pfaff2012user,
editor = {G. E. Pfaff},
title = {User Interface Management Systems},
year = {1985},
isbn = {038713803X},
publisher = {Springer-Verlag},
address = {Berlin, Heidelberg}
}

@article{bergstrom2025dira,
  title={DIRA: A model of the user interface},
  author={Bergstr{\"o}m, Joanna and Hornb{\ae}k, Kasper},
  journal={International Journal of Human-Computer Studies},
  volume={193},
  pages={103381},
  year={2025},
  publisher={Elsevier}
}

@book{goodfellow2016deep,
author = {Goodfellow, Ian and Bengio, Yoshua and Courville, Aaron},
title = {Deep Learning},
year = {2016},
isbn = {0262035618},
publisher = {The MIT Press}
}

@inproceedings{okopnyi2024against,
  title={Against generative ui},
  author={Okopnyi, Pavel and Nordberg, Oda Elise and Guribye, Frode},
  booktitle={Proceedings of the Halfway to the Future Symposium},
  pages={1--4},
  year={2024}
}

@ARTICLE{Imteyaz2026-sy,
  title         = "Design Theater: Evaluating the gap between user-facing
                   design reasoning and implementation in generative {UI} tools",
  author        = "Imteyaz, Kashif and Imteyaz, Kaif and Rajpal, Nakul and
                   Shaikh, Kaif and Muller, Michael and Savage, Saiph",
  month         =  jul,
  year          =  2026,
  copyright     = "http://creativecommons.org/licenses/by/4.0/",
  archivePrefix = "arXiv",
  primaryClass  = "cs.AI",
  eprint        = "2607.22928"
}

@article{myers1990creating,
  title={Creating user interfaces using programming by example, visual programming, and constraints},
  author={Myers, Brad A},
  journal={ACM Transactions on Programming Languages and Systems (TOPLAS)},
  volume={12},
  number={2},
  pages={143--177},
  year={1990},
  publisher={ACM New York, NY, USA}
}

@inproceedings{gajos2004supple,
  title={SUPPLE: automatically generating user interfaces},
  author={Gajos, Krzysztof and Weld, Daniel S},
  booktitle={Proceedings of the 9th international conference on Intelligent user interfaces},
  pages={93--100},
  year={2004}
}

@inproceedings{nichols2002generating,
author = {Nichols, Jeffrey and Myers, Brad A. and Higgins, Michael and Hughes, Joseph and Harris, Thomas K. and Rosenfeld, Roni and Pignol, Mathilde},
title = {Generating remote control interfaces for complex appliances},
year = {2002},
isbn = {1581134886},
publisher = {Association for Computing Machinery},
address = {New York, NY, USA},
url = {https://doi.org/10.1145/571985.572008},
doi = {10.1145/571985.572008},
booktitle = {Proceedings of the 15th Annual ACM Symposium on User Interface Software and Technology},
pages = {161–170},
numpages = {10},
location = {Paris, France},
series = {UIST '02}
}

@ARTICLE{myers1992demonstrational,
  author={Myers, B.A.},
  journal={Computer}, 
  title={Demonstrational interfaces: A step beyond direct manipulation}, 
  year={1992},
  volume={25},
  number={8},
  pages={61-73},
  doi={10.1109/2.153286}}

@article{lau2009why,
author = {Lau, Tessa},
title = {Why Programming by Demonstration Systems Fail: Lessons Learned for Usable AI},
year = {2009},
issue_date = {Winter 2009},
publisher = {John Wiley \& Sons, Inc.},
address = {USA},
volume = {30},
number = {4},
issn = {0738-4602},
url = {https://doi.org/10.1609/aimag.v30i4.2262},
doi = {10.1609/aimag.v30i4.2262},
journal = {AI Mag.},
month = dec,
pages = {65–67},
numpages = {3}
}

@book{nardi1993small,
  title={A small matter of programming: perspectives on end user computing},
  author={Nardi, Bonnie A},
  year={1993},
  publisher={MIT press}
}

@article{myers2000past,
author = {Myers, Brad and Hudson, Scott E. and Pausch, Randy},
title = {Past, present, and future of user interface software tools},
year = {2000},
issue_date = {March 2000},
publisher = {Association for Computing Machinery},
address = {New York, NY, USA},
volume = {7},
number = {1},
issn = {1073-0516},
url = {https://doi.org/10.1145/344949.344959},
doi = {10.1145/344949.344959},
journal = {ACM Trans. Comput.-Hum. Interact.},
month = mar,
pages = {3–28},
numpages = {26}
}

@inproceedings{maclean1990user,
author = {MacLean, Allan and Carter, Kathleen and L{\"o}vstrand, Lennart and Moran, Thomas},
title = {User-tailorable systems: pressing the issues with buttons},
year = {1990},
isbn = {0201509326},
publisher = {Association for Computing Machinery},
address = {New York, NY, USA},
url = {https://doi.org/10.1145/97243.97271},
doi = {10.1145/97243.97271},
booktitle = {Proceedings of the SIGCHI Conference on Human Factors in Computing Systems},
pages = {175–182},
numpages = {8},
location = {Seattle, Washington, USA},
series = {CHI '90}
}

@Inbook{fischer2006meta,
author="Fischer, Gerhard
and Giaccardi, Elisa",
editor="Lieberman, Henry
and Patern{\`o}, Fabio
and Wulf, Volker",
title="Meta-design: A Framework for the Future of End-User Development",
bookTitle="End User Development",
year="2006",
publisher="Springer Netherlands",
address="Dordrecht",
pages="427--457",
isbn="978-1-4020-5386-3",
doi="10.1007/1-4020-5386-X_19",
url="https://doi.org/10.1007/1-4020-5386-X_19"
}

@inproceedings{klokmose2015webstrates,
author = {Klokmose, Clemens N. and Eagan, James R. and Baader, Siemen and Mackay, Wendy and Beaudouin-Lafon, Michel},
title = {Webstrates: Shareable Dynamic Media},
year = {2015},
isbn = {9781450337793},
publisher = {Association for Computing Machinery},
address = {New York, NY, USA},
url = {https://doi.org/10.1145/2807442.2807446},
doi = {10.1145/2807442.2807446},
booktitle = {Proceedings of the 28th Annual ACM Symposium on User Interface Software \& Technology},
pages = {280–290},
numpages = {11},
location = {Charlotte, NC, USA},
series = {UIST '15}
}

@inproceedings{borowski2022varv,
author = {Borowski, Marcel and Murray, Luke and Bagge, Rolf and Kristensen, Janus Bager and Satyanarayan, Arvind and Klokmose, Clemens Nylandsted},
title = {Varv: Reprogrammable Interactive Software as a Declarative Data Structure},
year = {2022},
isbn = {9781450391573},
publisher = {Association for Computing Machinery},
address = {New York, NY, USA},
url = {https://doi.org/10.1145/3491102.3502064},
doi = {10.1145/3491102.3502064},
booktitle = {Proceedings of the 2022 CHI Conference on Human Factors in Computing Systems},
articleno = {492},
numpages = {20},
location = {New Orleans, LA, USA},
series = {CHI '22}
}

@article{beaudouinlafon2021generative,
author = {Beaudouin-Lafon, Michel and B{\o}dker, Susanne and Mackay, Wendy E.},
title = {Generative Theories of Interaction},
year = {2021},
issue_date = {December 2021},
publisher = {Association for Computing Machinery},
address = {New York, NY, USA},
volume = {28},
number = {6},
issn = {1073-0516},
url = {https://doi.org/10.1145/3468505},
doi = {10.1145/3468505},
journal = {ACM Trans. Comput.-Hum. Interact.},
month = nov,
articleno = {45},
numpages = {54}
}

@inproceedings{lisketch2code,
    title = "{S}ketch2{C}ode: Evaluating Vision-Language Models for Interactive Web Design Prototyping",
    author = "Li, Ryan  and
      Zhang, Yanzhe  and
      Yang, Diyi",
    editor = "Chiruzzo, Luis  and
      Ritter, Alan  and
      Wang, Lu",
    booktitle = "Proceedings of the 2025 Conference of the Nations of the Americas Chapter of the Association for Computational Linguistics: Human Language Technologies (Volume 1: Long Papers)",
    month = apr,
    year = "2025",
    address = "Albuquerque, New Mexico",
    publisher = "Association for Computational Linguistics",
    url = "https://aclanthology.org/2025.naacl-long.198/",
    doi = "10.18653/v1/2025.naacl-long.198",
    pages = "3921--3955",
    ISBN = "979-8-89176-189-6"
}

@inproceedings{humanaiui,
author = {Peng, Kewen and Nichols, Jeffrey and Lutteroth, Christof and Knearem, Tiffany and Kretzer, Felix and Bigham, Jeffrey P and Maedche, Alexander and Jiang, Yue},
title = {Human-AI-UI Interactions Across Modalities},
year = {2026},
isbn = {9798400722813},
publisher = {Association for Computing Machinery},
address = {New York, NY, USA},
url = {https://doi.org/10.1145/3772363.3778737},
doi = {10.1145/3772363.3778737},
articleno = {954},
numpages = {8},
location = {
},
series = {CHI EA '26}
}

@misc{chen2025generative,
    title={Generative Interfaces for Language Models},
    author={Jiaqi Chen and Yanzhe Zhang and Yutong Zhang and Yijia Shao and Diyi Yang},
    year={2025},
    eprint={2508.19227},
    archivePrefix={arXiv},
    primaryClass={cs.CL}
}

@article{sears1994split,
author = {Sears, Andrew and Shneiderman, Ben},
title = {Split menus: effectively using selection frequency to organize menus},
year = {1994},
issue_date = {March 1994},
publisher = {Association for Computing Machinery},
address = {New York, NY, USA},
volume = {1},
number = {1},
issn = {1073-0516},
url = {https://doi.org/10.1145/174630.174632},
doi = {10.1145/174630.174632},
journal = {ACM Trans. Comput.-Hum. Interact.},
month = mar,
pages = {27–51},
numpages = {25}
}

@inproceedings{gajos2008predictability,
author = {Gajos, Krzysztof Z. and Everitt, Katherine and Tan, Desney S. and Czerwinski, Mary and Weld, Daniel S.},
title = {Predictability and accuracy in adaptive user interfaces},
year = {2008},
isbn = {9781605580111},
publisher = {Association for Computing Machinery},
address = {New York, NY, USA},
url = {https://doi.org/10.1145/1357054.1357252},
doi = {10.1145/1357054.1357252},
booktitle = {Proceedings of the SIGCHI Conference on Human Factors in Computing Systems},
pages = {1271–1274},
numpages = {4},
location = {Florence, Italy},
series = {CHI '08}
}

@article{findlater2009design,
author = {Findlater, Leah and Gajos, Krzysztof Z.},
title = {Design Space and Evaluation Challenges of Adaptive Graphical User Interfaces},
year = {2009},
issue_date = {Winter 2009},
publisher = {John Wiley \& Sons, Inc.},
address = {USA},
volume = {30},
number = {4},
issn = {0738-4602},
url = {https://doi.org/10.1609/aimag.v30i4.2268},
doi = {10.1609/aimag.v30i4.2268},
journal = {AI Mag.},
month = dec,
pages = {68–73},
numpages = {6}
}

@inproceedings{findlater2004comparison,
author = {Findlater, Leah and McGrenere, Joanna},
title = {A comparison of static, adaptive, and adaptable menus},
year = {2004},
isbn = {1581137028},
publisher = {Association for Computing Machinery},
address = {New York, NY, USA},
url = {https://doi.org/10.1145/985692.985704},
doi = {10.1145/985692.985704},
booktitle = {Proceedings of the SIGCHI Conference on Human Factors in Computing Systems},
pages = {89–96},
numpages = {8},
location = {Vienna, Austria},
series = {CHI '04}
}

@article{maes1994agents,
author = {Maes, Pattie},
title = {Agents that reduce work and information overload},
year = {1994},
issue_date = {July 1994},
publisher = {Association for Computing Machinery},
address = {New York, NY, USA},
volume = {37},
number = {7},
issn = {0001-0782},
url = {https://doi.org/10.1145/176789.176792},
doi = {10.1145/176789.176792},
journal = {Commun. ACM},
month = jul,
pages = {30–40},
numpages = {11}
}

@inproceedings{deka2017rico,
author = {Deka, Biplab and Huang, Zifeng and Franzen, Chad and Hibschman, Joshua and Afergan, Daniel and Li, Yang and Nichols, Jeffrey and Kumar, Ranjitha},
title = {Rico: A Mobile App Dataset for Building Data-Driven Design Applications},
year = {2017},
isbn = {9781450349819},
publisher = {Association for Computing Machinery},
address = {New York, NY, USA},
url = {https://doi.org/10.1145/3126594.3126651},
doi = {10.1145/3126594.3126651},
pages = {845–854},
numpages = {10},
location = {Qu{\'e}bec City, QC, Canada},
series = {UIST '17}
}

@ARTICLE{li2019layoutgan,
  author={Li, Jianan and Yang, Jimei and Hertzmann, Aaron and Zhang, Jianming and Xu, Tingfa},
  journal={IEEE Transactions on Pattern Analysis and Machine Intelligence}, 
  title={LayoutGAN: Synthesizing Graphic Layouts With Vector-Wireframe Adversarial Networks}, 
  year={2021},
  volume={43},
  number={7},
  pages={2388-2399},
  doi={10.1109/TPAMI.2019.2963663}
}

@inproceedings{pix2code,
author = {Beltramelli, Tony},
title = {pix2code: Generating Code from a Graphical User Interface Screenshot},
year = {2018},
isbn = {9781450358972},
publisher = {Association for Computing Machinery},
address = {New York, NY, USA},
url = {https://doi.org/10.1145/3220134.3220135},
doi = {10.1145/3220134.3220135},
booktitle = {Proceedings of the ACM SIGCHI Symposium on Engineering Interactive Computing Systems},
articleno = {3},
numpages = {6},
location = {Paris, France},
series = {EICS '18}
}

@inproceedings{chen2021evaluating,
author = {Du, Xueying and Liu, Mingwei and Wang, Kaixin and Wang, Hanlin and Liu, Junwei and Chen, Yixuan and Feng, Jiayi and Sha, Chaofeng and Peng, Xin and Lou, Yiling},
title = {Evaluating Large Language Models in Class-Level Code Generation},
year = {2024},
isbn = {9798400702174},
publisher = {Association for Computing Machinery},
address = {New York, NY, USA},
url = {https://doi.org/10.1145/3597503.3639219},
doi = {10.1145/3597503.3639219},
booktitle = {Proceedings of the IEEE/ACM 46th International Conference on Software Engineering},
articleno = {81},
numpages = {13},
location = {Lisbon, Portugal},
series = {ICSE '24}
}

@inproceedings{si2025design2code,
    title = "{D}esign2{C}ode: Benchmarking Multimodal Code Generation for Automated Front-End Engineering",
    author = "Si, Chenglei  and
      Zhang, Yanzhe  and
      Li, Ryan  and
      Yang, Zhengyuan  and
      Liu, Ruibo  and
      Yang, Diyi",
    editor = "Chiruzzo, Luis  and
      Ritter, Alan  and
      Wang, Lu",
    booktitle = "Proceedings of the 2025 Conference of the Nations of the Americas Chapter of the Association for Computational Linguistics: Human Language Technologies (Volume 1: Long Papers)",
    month = apr,
    year = "2025",
    address = "Albuquerque, New Mexico",
    publisher = "Association for Computational Linguistics",
    url = "https://aclanthology.org/2025.naacl-long.199/",
    doi = "10.18653/v1/2025.naacl-long.199",
    pages = "3956--3974",
    ISBN = "979-8-89176-189-6",
}

@misc{moran2024generative,
  author = {Moran, Kate and Gibbons, Sarah},
  title = {Generative UI and Outcome-Oriented Design},
  year = {2024},
  month = mar,
  day = {22},
  howpublished = {\url{https://www.nngroup.com/articles/generative-ui/}},
  publisher = {Nielsen Norman Group}
}

@online{nielsen2023ai,
  author = {Nielsen, Jakob},
  title = {AI: First New UI Paradigm in 60 Years},
  year = {2023},
  month = jun,
  url = {https://www.nngroup.com/articles/ai-paradigm/},
  publisher = {Nielsen Norman Group}
}

@INPROCEEDINGS{Hojo2025-nw,
  title      = "{GenerativeGUI}: Dynamic {GUI} generation leveraging {LLMs} for
                enhanced user interaction on chat interfaces",
  booktitle  = "Proceedings of the Extended Abstracts of the {CHI} Conference
                on Human Factors in Computing Systems",
  author     = "Hojo, Nobukatsu and Shinoda, Kazutoshi and Yamazaki, Yoshihiro
                and Suzuki, Keita and Sugiyama, Hiroaki and Nishida, Kyosuke
                and Saito, Kuniko",
  publisher  = "ACM",
  pages      = "1--9",
  month      =  apr,
  year       =  2025,
  address    = "New York, NY, USA",
  copyright  = "https://www.acm.org/publications/policies/copyright\_policy\#Background",
  conference = "CHI EA '25: Extended Abstracts of the CHI Conference on Human
                Factors in Computing Systems",
  location   = "Yokohama Japan"
}

@INPROCEEDINGS{Ren2026-sz,
  title      = "{AutoStructGUI}: Bridging design and implementation of {GUI}
                through structured layout generation",
  booktitle  = "Proceedings of the 31st International Conference on Intelligent
                User Interfaces",
  author     = "Ren, Junquan and Xu, Pengfei",
  publisher  = "ACM",
  pages      = "307--324",
  month      =  mar,
  year       =  2026,
  address    = "New York, NY, USA",
  conference = "IUI '26: 31st International Conference on Intelligent User
                Interfaces",
  location   = "Paphos Cyprus"
}

@INPROCEEDINGS{Beason2026-hh,
  title      = "Athena: Intermediate representations for iterative scaffolded
                app generation with an {LLM}",
  booktitle  = "Proceedings of the 31st International Conference on Intelligent
                User Interfaces",
  author     = "Beason, Jon-Tait and Cheng, Ruijia and Schoop, Eldon and
                Nichols, Jeffrey",
  publisher  = "ACM",
  pages      = "284--306",
  month      =  mar,
  year       =  2026,
  address    = "New York, NY, USA",
  conference = "IUI '26: 31st International Conference on Intelligent User
                Interfaces",
  location   = "Paphos Cyprus"
}

@INPROCEEDINGS{Deng2026-mv,
  title      = "Lighthouse: A self-reconfiguring sociotechnical infrastructure
                for the unforeseen long-tail of urban crisis",
  booktitle  = "Proceedings of the Extended Abstracts of the 2026 {CHI}
                Conference on Human Factors in Computing Systems",
  author     = "Deng, Ning and Zhou, Qinyi and Zhuo, Yuchao and Xue, Wei and
                Guo, Yike",
  publisher  = "ACM",
  pages      = "1--6",
  month      =  apr,
  year       =  2026,
  address    = "New York, NY, USA",
  conference = "CHI EA '26: Extended Abstracts of the 2026 CHI Conference on
                Human Factors in Computing Systems",
  location   = "Barcelona , Spain"
}

@INPROCEEDINGS{Monteiro2026-gc,
  title      = "Elemental alchemist: A generative interface for semantic
                control of particle systems across dynamic levels of
                abstraction",
  booktitle  = "Proceedings of the 2026 Designing Interactive Systems
                Conference",
  author     = "Monteiro, Kyzyl and Atherton, Evan and Fitzmaurice, George and
                Zhou, Qian",
  publisher  = "ACM",
  pages      = "4851--4873",
  month      =  jun,
  year       =  2026,
  address    = "New York, NY, USA",
  copyright  = "https://creativecommons.org/licenses/by/4.0/legalcode",
  conference = "DIS '26: Designing Interactive Systems Conference",
  location   = "Singapore , Singapore"
}

@INPROCEEDINGS{Ma2025-dg,
  title      = "{AmbigChat}: Interactive hierarchical clarification for
                ambiguous open-domain question answering",
  booktitle  = "Proceedings of the 38th Annual {ACM} Symposium on User
                Interface Software and Technology",
  author     = "Ma, Jiaju and Shi, Lei and Robertsen, Kenneth Aleksander and
                Chi, Peggy",
  publisher  = "ACM",
  pages      = "1--18",
  month      =  sep,
  year       =  2025,
  address    = "New York, NY, USA",
  conference = "UIST '25: The 38th Annual ACM Symposium on User Interface
                Software and Technology",
  location   = "Busan Republic of Korea"
}

@INPROCEEDINGS{Kretzer2025-mk,
  title      = "Closing the loop between user stories and {GUI} prototypes: An
                {LLM-based} assistant for cross-functional integration in
                software development",
  booktitle  = "Proceedings of the 2025 {CHI} Conference on Human Factors in
                Computing Systems",
  author     = "Kretzer, Felix and Kolthoff, Kristian and Bartelt, Christian
                and Ponzetto, Simone Paolo and Maedche, Alexander",
  publisher  = "ACM",
  pages      = "1--19",
  month      =  apr,
  year       =  2025,
  address    = "New York, NY, USA",
  copyright  = "https://creativecommons.org/licenses/by/4.0/",
  conference = "CHI 2025: CHI Conference on Human Factors in Computing Systems",
  location   = "Yokohama Japan"
}

@INPROCEEDINGS{Sheng2026-vd,
  title      = "{SmartUI}: Human-in-the-loop editable interface generation
                through semantic structures",
  booktitle  = "Companion Proceedings of the 31st International Conference on
                Intelligent User Interfaces",
  author     = "Sheng, Lin and Wangzha, Danba and Shen, Jinchen and Chang,
                Fangyuan and Gu, Zhenyu",
  publisher  = "ACM",
  pages      = "97--99",
  month      =  mar,
  year       =  2026,
  address    = "New York, NY, USA",
  conference = "IUI '26: 31st International Conference on Intelligent User
                Interfaces",
  location   = "Paphos Cyprus"
}

@ARTICLE{Liu2026-sw,
  title         = "{AlignUI}: A method for designing {LLM-generated} {UIs}
                   aligned with user preferences",
  author        = "Liu, Yimeng and Sra, Misha and Xiao, Chang",
  month         =  jan,
  year          =  2026,
  copyright     = "http://creativecommons.org/licenses/by/4.0/",
  archivePrefix = "arXiv",
  primaryClass  = "cs.HC",
  eprint        = "2601.17614"
}

@ARTICLE{Bhattacharjee2026-pw,
  title         = "Generative experiences for digital mental health
                   interventions: Evidence from a randomized study",
  author        = "Bhattacharjee, Ananya and Liut, Michael and J{\"o}rke,
                   Matthew and Yang, Diyi and Brunskill, Emma",
  month         =  apr,
  year          =  2026,
  copyright     = "http://creativecommons.org/licenses/by/4.0/",
  archivePrefix = "arXiv",
  primaryClass  = "cs.HC",
  eprint        = "2604.07558"
}

@ARTICLE{Chen2022-ph,
  title         = "{NL2INTERFACE}: Interactive visualization interface
                   generation from natural language queries",
  author        = "Chen, Yiru and Li, Ryan and Mac, Austin and Xie, Tianbao and
                   Yu, Tao and Wu, Eugene",
  month         =  sep,
  year          =  2022,
  copyright     = "http://arxiv.org/licenses/nonexclusive-distrib/1.0/",
  archivePrefix = "arXiv",
  primaryClass  = "cs.HC",
  eprint        = "2209.08834"
}

@ARTICLE{Lange2026-ou,
  title         = "{YAC}: Bridging natural language and interactive visual
                   exploration with generative {AI} for biomedical data
                   discovery",
  author        = "Lange, Devin and Gao, Shanghua and Sui, Pengwei and Misner,
                   Priya and van den Brandt, Astrid and Money, Austen and
                   Akhmetov, Nikolay and Choy, Lisa and Zitnik, Marinka and
                   Gehlenborg, Nils",
  month         =  may,
  year          =  2026,
  copyright     = "http://creativecommons.org/licenses/by/4.0/",
  archivePrefix = "arXiv",
  primaryClass  = "cs.HC",
  eprint        = "2509.19182"
}

@ARTICLE{Tu2026-ee,
  title         = "{MAIC-UI}: Making Interactive Courseware with Generative
                   {UI}",
  author        = "Tu, Shangqing and Li, Yanjia and Chen, Keyu and Zhang,
                   Sichen and Yu, Jifan and Zhang-Li, Daniel and Hou, Lei and
                   Li, Juanzi and Zhang, Yu and Liu, Huiqin",
  month         =  apr,
  year          =  2026,
  copyright     = "http://creativecommons.org/licenses/by-nc-nd/4.0/",
  archivePrefix = "arXiv",
  primaryClass  = "cs.CL",
  eprint        = "2604.25806"
}

@ARTICLE{Lange2025-hj,
  title         = "A generative {AI} system for biomedical data discovery with
                   grammar-based visualizations",
  author        = "Lange, Devin and Gao, Shanghua and Sui, Pengwei and Money,
                   Austen and Misner, Priya and Zitnik, Marinka and Gehlenborg,
                   Nils",
  month         =  sep,
  year          =  2025,
  copyright     = "http://creativecommons.org/licenses/by/4.0/",
  archivePrefix = "arXiv",
  primaryClass  = "cs.HC",
  eprint        = "2509.16454"
}

@ARTICLE{Ram2026-zb,
  title         = "Intent Lenses: Inferring capture-time intent to transform
                   opportunistic photo captures into structured visual notes",
  author        = "Ram, Ashwin and Sommer, Aeneas Leon and Schmitz, Martin and
                   Steimle, J{\"u}rgen",
  month         =  apr,
  year          =  2026,
  copyright     = "http://creativecommons.org/licenses/by/4.0/",
  archivePrefix = "arXiv",
  primaryClass  = "cs.HC",
  eprint        = "2604.09438"
}

@inproceedings{Srinivasan2023-lr,
  title={BOLT: A Natural Language Interface for Dashboard Authoring},
  author={Arjun Srinivasan and Vidya Setlur},
  booktitle={Eurographics Conference on Visualization},
  year={2023},
  url={https://api.semanticscholar.org/CorpusID:267751137}
}

@ARTICLE{Gu2025-lz,
  title     = "{IntelliCircos}: A data‐driven and {AI‐powered} authoring tool
               for circos plots",
  author    = "Gu, Mingyang and Zhu, Jiamin and Wang, Qipeng and Wang, Fengjie
               and Wen, Xiaolin and Wang, Yong and Zhu, Min",
  journal   = "Comput. Graph. Forum",
  publisher = "Wiley",
  volume    =  44,
  number    =  3,
  month     =  jun,
  year      =  2025,
  copyright = "http://onlinelibrary.wiley.com/termsAndConditions\#vor",
  language  = "en"
}

@ARTICLE{Calo2026-zq,
  title     = "{MorphGUI}: Real-time {GUIs} customization with large language
               models",
  author    = "Cal{\`o}, Tommaso and Sillano, Andrea and De Russis, Luigi",
  journal   = "Int. J. Hum. Comput. Stud.",
  publisher = "Elsevier BV",
  volume    =  208,
  number    =  103695,
  pages     = "103695",
  month     =  jan,
  year      =  2026,
  copyright = "http://creativecommons.org/licenses/by/4.0/",
  language  = "en"
}

@INPROCEEDINGS{Wei2023-mz,
  title           = "Boosting {GUI} prototyping with diffusion models",
  booktitle       = "2023 {IEEE} 31st International Requirements Engineering
                     Conference ({RE})",
  author          = "Wei, Jialiang and Courbis, Anne-Lise and Lambolais, Thomas
                     and Xu, Binbin and Bernard, Pierre Louis and Dray,
                     G{\'e}rard",
  publisher       = "IEEE",
  pages           = "275--280",
  month           =  sep,
  year            =  2023,
  conference      = "2023 IEEE 31st International Requirements Engineering
                     Conference (RE)",
  location        = "Hannover, Germany"
}

@ARTICLE{Dibia2019-hk,
  title     = "{Data2Vis}: Automatic generation of data visualizations using
               sequence-to-sequence recurrent neural networks",
  author    = "Dibia, Victor and Demiralp, Cagatay",
  journal   = "IEEE Comput. Graph. Appl.",
  publisher = "Institute of Electrical and Electronics Engineers (IEEE)",
  volume    =  39,
  number    =  5,
  pages     = "33--46",
  month     =  sep,
  year      =  2019,
  copyright = "https://ieeexplore.ieee.org/Xplorehelp/downloads/license-information/IEEE.html",
  language  = "en"
}

@ARTICLE{Wang2023-lh,
  title     = "Towards natural language-based visualization authoring",
  author    = "Wang, Yun and Hou, Zhitao and Shen, Leixian and Wu, Tongshuang
               and Wang, Jiaqi and Huang, He and Zhang, Haidong and Zhang,
               Dongmei",
  journal   = "IEEE Trans. Vis. Comput. Graph.",
  publisher = "Institute of Electrical and Electronics Engineers (IEEE)",
  volume    =  29,
  number    =  1,
  pages     = "1222--1232",
  month     =  jan,
  year      =  2023,
  copyright = "https://ieeexplore.ieee.org/Xplorehelp/downloads/license-information/IEEE.html",
  language  = "en"
}

@INPROCEEDINGS{Cheng2024-sh,
  title           = "{BISCUIT}: Scaffolding {LLM-generated} code with ephemeral
                     {UIs} in computational notebooks",
  booktitle       = "2024 {IEEE} Symposium on Visual Languages and
                     {Human-Centric} Computing ({VL/HCC})",
  author          = "Cheng, Ruijia and Barik, Titus and Leung, Alan and Hohman,
                     Fred and Nichols, Jeffrey",
  publisher       = "IEEE",
  pages           = "13--23",
  month           =  sep,
  year            =  2024,
  conference      = "2024 IEEE Symposium on Visual Languages and Human-Centric
                     Computing (VL/HCC)",
  location        = "Liverpool, United Kingdom"
}

@INPROCEEDINGS{Kolthoff2024-yn,
  title           = "Interlinking user stories and {GUI} prototyping: A
                     semi-automatic {LLM-based} approach",
  booktitle       = "2024 {IEEE} 32nd International Requirements Engineering
                     Conference ({RE})",
  author          = "Kolthoff, Kristian and Kretzer, Felix and Bartelt,
                     Christian and Maedche, Alexander and Ponzetto, Simone
                     Paolo",
  publisher       = "IEEE",
  volume          =  61,
  pages           = "380--388",
  month           =  jun,
  year            =  2024,
  conference      = "2024 IEEE 32nd International Requirements Engineering
                     Conference (RE)",
  location        = "Reykjavik, Iceland"
}

@ARTICLE{Xie2026-ap,
  title     = "{DataWink}: Reusing and adapting {SVG-based} visualization
               examples with large multimodal models",
  author    = "Xie, Liwenhan and Lin, Yanna and Liu, Can and Qu, Huamin and
               Shu, Xinhuan",
  journal   = "IEEE Trans. Vis. Comput. Graph.",
  publisher = "Institute of Electrical and Electronics Engineers (IEEE)",
  volume    =  32,
  number    =  1,
  pages     = "824--834",
  month     =  jan,
  year      =  2026,
  copyright = "https://ieeexplore.ieee.org/Xplorehelp/downloads/license-information/IEEE.html",
  language  = "en"
}

@ARTICLE{Yeh2026-kw,
  title     = "Story Ribbons: Reimagining storyline visualizations with large
               language models",
  author    = "Yeh, Catherine and Menon, Tara and Arya, Robin Singh and He,
               Helen and Weigel, Moira and Viegas, Fernanda and Wattenberg,
               Martin",
  journal   = "IEEE Trans. Vis. Comput. Graph.",
  publisher = "Institute of Electrical and Electronics Engineers (IEEE)",
  volume    =  32,
  number    =  1,
  pages     = "736--746",
  month     =  jan,
  year      =  2026,
  copyright = "https://ieeexplore.ieee.org/Xplorehelp/downloads/license-information/IEEE.html",
  language  = "en"
}

@INPROCEEDINGS{Liu2026-ho,
  title           = "From static to interactive: Authoring interactive
                     visualizations via natural language",
  booktitle       = "2026 {IEEE} 19th Pacific Visualization Conference
                     ({PacificVis})",
  author          = "Liu, Can and Lee, Jaeuk and Chen, Tianhe and Jiang,
                     Zhibang and Wen, Xiaolin and Wang, Yong",
  publisher       = "IEEE",
  pages           = "113--123",
  month           =  apr,
  year            =  2026,
  conference      = "2026 IEEE 19th Pacific Visualization Conference
                     (PacificVis)",
  location        = "Sydney, Australia"
}

@INPROCEEDINGS{Kasibatla2025-ck,
  title           = "The command line {GUIde}: Graphical interfaces from man
                     pages via {AI}",
  booktitle       = "2025 {IEEE} Symposium on Visual Languages and
                     {Human-Centric} Computing ({VL/HCC})",
  author          = "Kasibatla, Saketh Ram and Hiremath, Kiran Medleri and
                     Rothkopf, Raven and Lerner, Sorin and Xia, Haijun and
                     Hempel, Brian",
  publisher       = "IEEE",
  pages           = "173--178",
  month           =  oct,
  year            =  2025,
  conference      = "2025 IEEE Symposium on Visual Languages and Human-Centric
                     Computing (VL/HCC)",
  location        = "Raleigh, NC, USA"
}

@ARTICLE{Huang2021-gk,
  title         = "Creating user interface mock-ups from {High-Level} text
                   descriptions with deep-learning models",
  author        = "Huang, Forrest and Li, Gang and Zhou, Xin and Canny, John F
                   and Li, Yang",
  month         =  oct,
  year          =  2021,
  copyright     = "http://arxiv.org/licenses/nonexclusive-distrib/1.0/",
  archivePrefix = "arXiv",
  primaryClass  = "cs.HC",
  eprint        = "2110.07775"
}

@ARTICLE{Feng2023-ka,
  title         = "Designing with language: Wireframing {UI} design intent with
                   generative Large Language Models",
  author        = "Feng, Sidong and Yuan, Mingyue and Chen, Jieshan and Xing,
                   Zhenchang and Chen, Chunyang",
  month         =  dec,
  year          =  2023,
  copyright     = "http://creativecommons.org/licenses/by/4.0/",
  archivePrefix = "arXiv",
  primaryClass  = "cs.HC",
  eprint        = "2312.07755"
}

@INPROCEEDINGS{Lam2026-ib,
  title      = "Just-in-time objectives: A general approach for specialized
                {AI} interactions",
  booktitle  = "Proceedings of the 2026 {CHI} Conference on Human Factors in
                Computing Systems",
  author     = "Lam, Michelle S and Shaikh, Omar and Xu, Hallie and Guo, Alice
                and Yang, Diyi and Heer, Jeffrey and Landay, James A and
                Bernstein, Michael S",
  publisher  = "ACM",
  pages      = "1--26",
  month      =  apr,
  year       =  2026,
  address    = "New York, NY, USA",
  conference = "CHI 2026: CHI Conference on Human Factors in Computing Systems",
  location   = "Barcelona Spain"
}

@INPROCEEDINGS{Tang2025-uw,
  title      = "Exploring {LLM} agents as interactive mind map creators
                tailored for students with {ADHD}",
  booktitle  = "Adjunct Proceedings of the 38th Annual {ACM} Symposium on User
                Interface Software and Technology",
  author     = "Tang, Kaiyuan and Chen, Kerui and Jiang, Zhou and Quinlan, Mark
                and Cho, Youngjun",
  publisher  = "ACM",
  pages      = "1--6",
  month      =  sep,
  year       =  2025,
  address    = "New York, NY, USA",
  conference = "UIST '25: The 38th Annual ACM Symposium on User Interface
                Software and Technology",
  location   = "Busan Republic of Korea"
}

@INPROCEEDINGS{Aveni2025-po,
  title      = "Generative trigger-action programming with ply",
  booktitle  = "Proceedings of the 38th Annual {ACM} Symposium on User
                Interface Software and Technology",
  author     = "Aveni, Timothy J and Mor, Hila and Fox, Armando and Hartmann,
                Bj{\"o}rn",
  publisher  = "ACM",
  pages      = "1--17",
  month      =  sep,
  year       =  2025,
  address    = "New York, NY, USA",
  conference = "UIST '25: The 38th Annual ACM Symposium on User Interface
                Software and Technology",
  location   = "Busan Republic of Korea"
}

@INPROCEEDINGS{Wu2026-kd,
  title      = "{StepMIND}: A visual framework for stepwise, multimodal, and
                bidirectional explanations of {AI-generated} data analysis
                pipeline",
  booktitle  = "Proceedings of the 31st International Conference on Intelligent
                User Interfaces",
  author     = "Wu, Yang and Wan, Yao and El-Assady, Mennatallah and Wang,
                April Yi",
  publisher  = "ACM",
  pages      = "522--539",
  month      =  mar,
  year       =  2026,
  address    = "New York, NY, USA",
  conference = "IUI '26: 31st International Conference on Intelligent User
                Interfaces",
  location   = "Paphos Cyprus"
}

@INPROCEEDINGS{Liu2026-zd,
  title      = "{TaskLens}: Generating task-conditioned scaffolded interfaces
                for learning professional creative software",
  booktitle  = "Proceedings of the 2026 Designing Interactive Systems
                Conference",
  author     = "Liu, Yimeng and Sra, Misha",
  publisher  = "ACM",
  pages      = "17--38",
  month      =  jun,
  year       =  2026,
  address    = "New York, NY, USA",
  copyright  = "https://creativecommons.org/licenses/by/4.0/legalcode",
  conference = "DIS '26: Designing Interactive Systems Conference",
  location   = "Singapore , Singapore"
}

@INPROCEEDINGS{Chen2025-ua,
  title      = "{TaskArtisan}: Flexible authoring and manipulation of
                task-specific interactive widgets via sketch and voice",
  booktitle  = "Adjunct Proceedings of the 38th Annual {ACM} Symposium on User
                Interface Software and Technology",
  author     = "Chen, Meng and Pavel, Amy",
  publisher  = "ACM",
  pages      = "1--3",
  month      =  sep,
  year       =  2025,
  address    = "New York, NY, USA",
  conference = "UIST '25: The 38th Annual ACM Symposium on User Interface
                Software and Technology",
  location   = "Busan Republic of Korea"
}

@INPROCEEDINGS{Xu2026-zl,
  title      = "{DuetUI}: A bidirectional context loop for human-agent
                co-generation of task-oriented interfaces",
  booktitle  = "Proceedings of the 2026 {CHI} Conference on Human Factors in
                Computing Systems",
  author     = "Xu, Yuan and Xiang, Shaowen and Song, Yizhi and Sun, Ruoting
                and Tong, Xin",
  publisher  = "ACM",
  pages      = "1--22",
  month      =  apr,
  year       =  2026,
  address    = "New York, NY, USA",
  copyright  = "https://creativecommons.org/licenses/by-nc-nd/4.0/legalcode",
  conference = "CHI 2026: CHI Conference on Human Factors in Computing Systems",
  location   = "Barcelona Spain"
}

@INPROCEEDINGS{Gunasekaran2026-gy,
  title      = "{C-A2Meet}: Malleable, role-aware {AI} interfaces for video
                conferencing",
  booktitle  = "Proceedings of the Extended Abstracts of the 2026 {CHI}
                Conference on Human Factors in Computing Systems",
  author     = "Gunasekaran, Tamil Selvan and Feng, Yue and Bai, Huidong and
                Pai, Yun Suen and Billinghurst, Mark",
  publisher  = "ACM",
  pages      = "1--6",
  month      =  apr,
  year       =  2026,
  address    = "New York, NY, USA",
  conference = "CHI EA '26: Extended Abstracts of the 2026 CHI Conference on
                Human Factors in Computing Systems",
  location   = "Barcelona , Spain"
}

@INPROCEEDINGS{Riche2025-tc,
  title      = "{AI-instruments}: Embodying prompts as instruments to abstract
                \& reflect graphical interface commands as general-purpose
                tools",
  booktitle  = "Proceedings of the 2025 {CHI} Conference on Human Factors in
                Computing Systems",
  author     = "Riche, Nathalie and Offenwanger, Anna and Gmeiner, Frederic and
                Brown, David and Romat, Hugo and Pahud, Michel and Marquardt,
                Nicolai and Inkpen, Kori and Hinckley, Ken",
  publisher  = "ACM",
  pages      = "1--18",
  month      =  apr,
  year       =  2025,
  address    = "New York, NY, USA",
  copyright  = "https://creativecommons.org/licenses/by/4.0/",
  conference = "CHI 2025: CHI Conference on Human Factors in Computing Systems",
  location   = "Yokohama Japan"
}

@INPROCEEDINGS{Wang2025-gu,
  title      = "Data formulator 2: Iterative creation of data visualizations,
                with {AI} transforming data along the way",
  booktitle  = "Proceedings of the 2025 {CHI} Conference on Human Factors in
                Computing Systems",
  author     = "Wang, Chenglong and Lee, Bongshin and Drucker, Steven M and
                Marshall, Dan and Gao, Jianfeng",
  publisher  = "ACM",
  pages      = "1--17",
  month      =  apr,
  year       =  2025,
  address    = "New York, NY, USA",
  copyright  = "https://creativecommons.org/licenses/by/4.0/",
  conference = "CHI 2025: CHI Conference on Human Factors in Computing Systems",
  location   = "Yokohama Japan"
}

@INPROCEEDINGS{Min2025-yj,
  title      = "Malleable {Overview-Detail} Interfaces",
  booktitle  = "Proceedings of the 2025 {CHI} Conference on Human Factors in
                Computing Systems",
  author     = "Min, Bryan and Chen, Allen and Cao, Yining and Xia, Haijun",
  publisher  = "ACM",
  pages      = "1--25",
  month      =  apr,
  year       =  2025,
  address    = "New York, NY, USA",
  copyright  = "https://creativecommons.org/licenses/by-nc-sa/4.0/",
  conference = "CHI 2025: CHI Conference on Human Factors in Computing Systems",
  location   = "Yokohama Japan"
}

@INPROCEEDINGS{Ma2025-jh,
  title      = "{DynEx}: Dynamic code synthesis with structured design
                exploration for accelerated exploratory programming",
  booktitle  = "Proceedings of the 2025 {CHI} Conference on Human Factors in
                Computing Systems",
  author     = "Ma, Jenny Guangzhen and Sreedhar, Karthik and Liu, Vivian and
                Perez, Pedro A and Wang, Sitong and Sahni, Riya and Chilton,
                Lydia B",
  publisher  = "ACM",
  pages      = "1--27",
  month      =  apr,
  year       =  2025,
  address    = "New York, NY, USA",
  copyright  = "https://www.acm.org/publications/policies/copyright\_policy\#Background",
  conference = "CHI 2025: CHI Conference on Human Factors in Computing Systems",
  location   = "Yokohama Japan"
}

@INPROCEEDINGS{Drosos2025-sp,
  title      = "Dynamic prompt middleware: Contextual prompt refinement
                controls for comprehension tasks",
  booktitle  = "Proceedings of the 4th Annual Symposium on {Human-Computer}
                Interaction for Work",
  author     = "Drosos, Ian and Williams, Jack and Sarkar, Advait and Wilson,
                Nicholas and Rintel, Sean and Panda, Payod",
  publisher  = "ACM",
  pages      = "1--23",
  month      =  jun,
  year       =  2025,
  address    = "New York, NY, USA",
  conference = "CHIWORK '25: Proceedings of the 4th Annual Symposium on
                Human-Computer Interaction for Work",
  location   = "Amsterdam Netherlands"
}

@INPROCEEDINGS{Leung2025-cm,
  title      = "{SQUIRE}: Interactive {UI} authoring via slot {QUery}
                intermediate {REpresentations}",
  booktitle  = "Proceedings of the 38th Annual {ACM} Symposium on User
                Interface Software and Technology",
  author     = "Leung, Alan and Cheng, Ruijia and Wu, Jason and Nichols,
                Jeffrey and Barik, Titus",
  publisher  = "ACM",
  pages      = "1--17",
  month      =  sep,
  year       =  2025,
  address    = "New York, NY, USA",
  conference = "UIST '25: The 38th Annual ACM Symposium on User Interface
                Software and Technology",
  location   = "Busan Republic of Korea"
}

@INPROCEEDINGS{Kaputa2026-oy,
  title      = "{SimStep}: Human-in-the-loop authoring of interactive
                educational simulations through task-level abstractions",
  booktitle  = "Proceedings of the 2026 {CHI} Conference on Human Factors in
                Computing Systems",
  author     = "Kaputa, Zoe and Rajaram, Anika and Feliciano, Vryan and Lyu,
                Zhuoyue and Agrawala, Maneesh and Subramonyam, Hariharan",
  publisher  = "ACM",
  pages      = "1--34",
  month      =  apr,
  year       =  2026,
  address    = "New York, NY, USA",
  conference = "CHI 2026: CHI Conference on Human Factors in Computing Systems",
  location   = "Barcelona Spain"
}

@ARTICLE{Liu2024-je,
  title         = "{CrowdGenUI}: Aligning {LLM-Based} {UI} Generation with
                   Crowdsourced User Preferences",
  author        = "Liu, Yimeng and Sra, Misha and Xiao, Chang",
  month         =  nov,
  year          =  2024,
  copyright     = "http://creativecommons.org/licenses/by-nc-sa/4.0/",
  archivePrefix = "arXiv",
  primaryClass  = "cs.HC",
  eprint        = "2411.03477"
}

@ARTICLE{Zhang2025-we,
  title     = "{AuraGenome}: An {LLM-powered} framework for on-the-fly reusable
               and scalable circular genome visualizations",
  author    = "Zhang, Chi and Dong, Yu and Wang, Yang and Han, Yuetong and
               Shan, Guihua and Tang, Bixia",
  journal   = "IEEE Comput. Graph. Appl.",
  publisher = "Institute of Electrical and Electronics Engineers (IEEE)",
  volume    =  45,
  number    =  5,
  pages     = "78--92",
  month     =  sep,
  year      =  2025,
  copyright = "https://ieeexplore.ieee.org/Xplorehelp/downloads/license-information/IEEE.html",
  language  = "en"
}

@ARTICLE{Tian2023-lh,
  title     = "{ChartGPT}: Leveraging {LLMs} to generate charts from abstract
               natural language",
  author    = "Tian, Yuan and Cui, Weiwei and Deng, Dazhen and Yi, Xinjing and
               Yang, Yurun and Zhang, Haidong and Wu, Yingcai",
  journal   = "IEEE Trans. Vis. Comput. Graph.",
  publisher = "Institute of Electrical and Electronics Engineers (IEEE)",
  volume    =  31,
  number    =  3,
  pages     = "1731--1745",
  month     =  mar,
  year      =  2025,
  copyright = "https://ieeexplore.ieee.org/Xplorehelp/downloads/license-information/IEEE.html",
  language  = "en"
}

@ARTICLE{Li2025-st,
  title     = "Cold-start visualization recommendation driven by large language
               models for ocean data analysis",
  author    = "Li, Xin and Liao, Jixiu and Liu, Wen and Miao, Yu and Wang, Leyu
               and Sun, Shuqing",
  journal   = "Front. Mar. Sci.",
  publisher = "Frontiers Media SA",
  volume    =  12,
  number    =  1554241,
  month     =  jun,
  year      =  2025,
  copyright = "https://creativecommons.org/licenses/by/4.0/"
}

@ARTICLE{Deng2023-op,
  title     = "{DashBot}: Insight-driven dashboard generation based on deep
               reinforcement learning",
  author    = "Deng, Dazhen and Wu, Aoyu and Qu, Huamin and Wu, Yingcai",
  journal   = "IEEE Trans. Vis. Comput. Graph.",
  publisher = "Institute of Electrical and Electronics Engineers (IEEE)",
  volume    =  29,
  number    =  1,
  pages     = "690--700",
  month     =  jan,
  year      =  2023,
  copyright = "https://ieeexplore.ieee.org/Xplorehelp/downloads/license-information/IEEE.html",
  language  = "en"
}

@ARTICLE{Chen2025-ix,
  title         = "{DataScout}: Automatic data fact retrieval for statement
                   augmentation with an {LLM-based} agent",
  author        = "Chen, Chuer and Liu, Yuqi and Shi, Danqing and Cao, Shixiong
                   and Cao, Nan",
  month         =  apr,
  year          =  2025,
  copyright     = "http://creativecommons.org/licenses/by/4.0/",
  archivePrefix = "arXiv",
  primaryClass  = "cs.HC",
  eprint        = "2504.17334"
}

@ARTICLE{Shuai2026-cr,
  title     = "{DeepVIS}: Bridging Natural Language and data visualization
               through step-wise reasoning",
  author    = "Shuai, Zhihao and Li, Boyan and Yan, Siyu and Luo, Yuyu and
               Yang, Weikai",
  journal   = "IEEE Trans. Vis. Comput. Graph.",
  publisher = "Institute of Electrical and Electronics Engineers (IEEE)",
  volume    =  32,
  number    =  1,
  pages     = "868--878",
  month     =  jan,
  year      =  2026,
  copyright = "https://ieeexplore.ieee.org/Xplorehelp/downloads/license-information/IEEE.html",
  language  = "en"
}

@inproceedings{Ma2023-aw,
    title = "{I}nsight{P}ilot: An {LLM}-Empowered Automated Data Exploration System",
    author = "Ma, Pingchuan  and
      Ding, Rui  and
      Wang, Shuai  and
      Han, Shi  and
      Zhang, Dongmei",
    editor = "Feng, Yansong  and
      Lefever, Els",
    booktitle = "Proceedings of the 2023 Conference on Empirical Methods in Natural Language Processing: System Demonstrations",
    month = dec,
    year = "2023",
    address = "Singapore",
    publisher = "Association for Computational Linguistics",
    url = "https://aclanthology.org/2023.emnlp-demo.31/",
    doi = "10.18653/v1/2023.emnlp-demo.31",
    pages = "346--352"
}

@ARTICLE{Vu2025-xz,
  title         = "{FactFlow}: Automatic fact sheet generation and
                   customization from tabular dataset via {AI} chain design \&
                   implementation",
  author        = "Vu, Minh Duc and Chen, Jieshan and Xing, Zhenchang and Lu,
                   Qinghua and Xu, Xiwei and Fu, Qian",
  month         =  feb,
  year          =  2025,
  copyright     = "http://creativecommons.org/licenses/by-nc-nd/4.0/",
  archivePrefix = "arXiv",
  primaryClass  = "cs.HC",
  eprint        = "2502.17909"
}

@ARTICLE{Gao2025-hy,
  title     = "Fine-tuned large language model for visualization system: A
               study on self-regulated learning in education",
  author    = "Gao, Lin and Lu, Jing and Shao, Zekai and Lin, Ziyue and Yue,
               Shengbin and Leong, Chiokit and Sun, Yi and Zauner, Rory James
               and Wei, Zhongyu and Chen, Siming",
  journal   = "IEEE Trans. Vis. Comput. Graph.",
  publisher = "Institute of Electrical and Electronics Engineers (IEEE)",
  volume    =  31,
  number    =  1,
  pages     = "514--524",
  month     =  jan,
  year      =  2025,
  copyright = "https://ieeexplore.ieee.org/Xplorehelp/downloads/license-information/IEEE.html",
  language  = "en"
}

@INPROCEEDINGS{Ge2025-xe,
  title      = "{GenComUI}: Exploring generative visual aids as medium to
                support task-oriented human-robot communication",
  booktitle  = "Proceedings of the 2025 {CHI} Conference on Human Factors in
                Computing Systems",
  author     = "Ge, Yate and Li, Meiying and Huang, Xipeng and Hu, Yuanda and
                Wang, Qi and Sun, Xiaohua and Guo, Weiwei",
  publisher  = "ACM",
  pages      = "1--21",
  month      =  apr,
  year       =  2025,
  address    = "New York, NY, USA",
  copyright  = "https://www.acm.org/publications/policies/copyright\_policy\#Background",
  conference = "CHI 2025: CHI Conference on Human Factors in Computing Systems",
  location   = "Yokohama Japan"
}

@INPROCEEDINGS{Zhou2023-ou,
  title      = "{InstructPipe}: Generating visual blocks pipelines with human
                instructions and {LLMs}",
  booktitle  = "Proceedings of the 2025 {CHI} Conference on Human Factors in
                Computing Systems",
  author     = "Zhou, Zhongyi and Jin, Jing and Phadnis, Vrushank and Yuan,
                Xiuxiu and Jiang, Jun and Qian, Xun and Wright, Kristen and
                Sherwood, Mark and Mayes, Jason and Zhou, Jingtao and Huang,
                Yiyi and Xu, Zheng and Zhang, Yinda and Lee, Johnny and Olwal,
                Alex and Kim, David and Iyengar, Ram and Li, Na and Du, Ruofei",
  publisher  = "ACM",
  pages      = "1--22",
  month      =  apr,
  year       =  2025,
  address    = "New York, NY, USA",
  copyright  = "https://creativecommons.org/licenses/by/4.0/",
  conference = "CHI 2025: CHI Conference on Human Factors in Computing Systems",
  location   = "Yokohama Japan"
}

@ARTICLE{Zheng2026-hn,
  title         = "Intelligent Drill-down: Large language model-driven
                   drill-down technique for {human-AI} collaborative visual
                   exploration",
  author        = "Zheng, Zhijun and Qiu, Tian and Zhao, Yuheng and Chen,
                   Siming",
  month         =  apr,
  year          =  2026,
  copyright     = "http://arxiv.org/licenses/nonexclusive-distrib/1.0/",
  archivePrefix = "arXiv",
  primaryClass  = "cs.HC",
  eprint        = "2604.17002"
}

@INPROCEEDINGS{Gmeiner2025-lg,
  title      = "Intent tagging: Exploring micro-prompting interactions for
                supporting granular {human-GenAI} co-creation workflows",
  booktitle  = "Proceedings of the 2025 {CHI} Conference on Human Factors in
                Computing Systems",
  author     = "Gmeiner, Frederic and Marquardt, Nicolai and Bentley, Michael
                and Romat, Hugo and Pahud, Michel and Brown, David and Roseway,
                Asta and Martelaro, Nikolas and Holstein, Kenneth and Hinckley,
                Ken and Riche, Nathalie",
  publisher  = "ACM",
  pages      = "1--31",
  month      =  apr,
  year       =  2025,
  address    = "New York, NY, USA",
  copyright  = "https://www.acm.org/publications/policies/copyright\_policy\#Background",
  conference = "CHI 2025: CHI Conference on Human Factors in Computing Systems",
  location   = "Yokohama Japan"
}

@ARTICLE{Chen2025-pc,
  title     = "{InterChat}: Enhancing generative visual analytics using
               multimodal interactions",
  author    = "Chen, Juntong and Wu, Jiang and Guo, Jiajing and Mohanty, Vikram
               and Li, Xueming and Ono, Jorge Piazentin and He, Wenbin and Ren,
               Liu and Liu, Dongyu",
  journal   = "Comput. Graph. Forum",
  publisher = "Wiley",
  volume    =  44,
  number    =  3,
  month     =  jun,
  year      =  2025,
  copyright = "http://onlinelibrary.wiley.com/termsAndConditions\#vor",
  language  = "en"
}

@ARTICLE{Yan2024-th,
  title     = "{KNowNEt:Guided} health information seeking from {LLMs} via
               knowledge graph integration",
  author    = "Yan, Youfu and Hou, Yu and Xiao, Yongkang and Zhang, Rui and
               Wang, Qianwen",
  journal   = "IEEE Trans. Vis. Comput. Graph.",
  publisher = "Institute of Electrical and Electronics Engineers (IEEE)",
  volume    =  31,
  number    =  1,
  pages     = "547--557",
  month     =  jan,
  year      =  2025,
  copyright = "https://ieeexplore.ieee.org/Xplorehelp/downloads/license-information/IEEE.html",
  language  = "en"
}

@INPROCEEDINGS{Wang2025-ns,
  title      = "{LearnMate}: Enhancing online education with {LLM-powered}
                personalized learning plans and support",
  booktitle  = "Proceedings of the Extended Abstracts of the {CHI} Conference
                on Human Factors in Computing Systems",
  author     = "Wang, Xinyu Jessica and Lee, Christine P and Mutlu, Bilge",
  publisher  = "ACM",
  pages      = "1--10",
  month      =  apr,
  year       =  2025,
  address    = "New York, NY, USA",
  copyright  = "https://www.acm.org/publications/policies/copyright\_policy\#Background",
  conference = "CHI EA '25: Extended Abstracts of the CHI Conference on Human
                Factors in Computing Systems",
  location   = "Yokohama Japan"
}

@ARTICLE{Ye2025-iw,
  title         = "{MoGraphGPT}: Creating interactive scenes using modular
                   {LLM} and graphical control",
  author        = "Ye, Hui and Xiao, Chufeng and Leng, Jiaye and Xu, Pengfei
                   and Fu, Hongbo",
  month         =  feb,
  year          =  2025,
  copyright     = "http://creativecommons.org/licenses/by/4.0/",
  archivePrefix = "arXiv",
  primaryClass  = "cs.HC",
  eprint        = "2502.04983"
}

@ARTICLE{Wu2022-ln,
  title     = "{MultiVision}: Designing analytical dashboards with deep
               learning based recommendation",
  author    = "Wu, Aoyu and Wang, Yun and Zhou, Mengyu and He, Xinyi and Zhang,
               Haidong and Qu, Huamin and Zhang, Dongmei",
  journal   = "IEEE Trans. Vis. Comput. Graph.",
  publisher = "Institute of Electrical and Electronics Engineers (IEEE)",
  volume    =  28,
  number    =  1,
  pages     = "162--172",
  month     =  jan,
  year      =  2022,
  copyright = "https://ieeexplore.ieee.org/Xplorehelp/downloads/license-information/IEEE.html",
  language  = "en"
}

@INPROCEEDINGS{Zhao2025-rf,
  title      = "{NoteIt}: A system converting instructional videos to
                interactable notes through multimodal video understanding",
  booktitle  = "Proceedings of the 38th Annual {ACM} Symposium on User
                Interface Software and Technology",
  author     = "Zhao, Running and Jiang, Zhihan and Zhang, Xinchen and Chang,
                Chirui and Chen, Handi and Deng, Weipeng and Jin, Luyao and Qi,
                Xiaojuan and Qian, Xun and Ngai, Edith C H",
  publisher  = "ACM",
  pages      = "1--18",
  month      =  sep,
  year       =  2025,
  address    = "New York, NY, USA",
  conference = "UIST '25: The 38th Annual ACM Symposium on User Interface
                Software and Technology",
  location   = "Busan Republic of Korea"
}

@INPROCEEDINGS{Zhang2025-at,
  title      = "{PaperBridge}: Crafting research narratives through {human-AI}
                co-exploration",
  booktitle  = "Proceedings of the 38th Annual {ACM} Symposium on User
                Interface Software and Technology",
  author     = "Zhang, Runhua and Ouyang, Yang and Shen, Leixian and Tang,
                Yuying and Ma, Xiaojuan and Qu, Huamin and Xu, Xian",
  publisher  = "ACM",
  pages      = "1--21",
  month      =  sep,
  year       =  2025,
  address    = "New York, NY, USA",
  conference = "UIST '25: The 38th Annual ACM Symposium on User Interface
                Software and Technology",
  location   = "Busan Republic of Korea"
}

@INPROCEEDINGS{Tian2025-js,
  title      = "{ReSpark}: Leveraging previous data reports as references to
                generate new reports with {LLMs}",
  booktitle  = "Proceedings of the 38th Annual {ACM} Symposium on User
                Interface Software and Technology",
  author     = "Tian, Yuan and Zhang, Chuhan and Wang, Xiaotong and Pan, Sitong
                and Cui, Weiwei and Zhang, Haidong and Deng, Dazhen and Wu,
                Yingcai",
  publisher  = "ACM",
  pages      = "1--18",
  month      =  sep,
  year       =  2025,
  address    = "New York, NY, USA",
  conference = "UIST '25: The 38th Annual ACM Symposium on User Interface
                Software and Technology",
  location   = "Busan Republic of Korea"
}

@ARTICLE{Yang2025-mz,
  title         = "Scaffolding flexible ideation workflows with {AI} in
                   creative problem-solving",
  author        = "Yang, Yaqing and Mohanty, Vikram and Martelaro, Nikolas and
                   Kittur, Aniket and Chen, Yan-Ying and Hong, Matthew K",
  month         =  sep,
  year          =  2025,
  copyright     = "http://creativecommons.org/licenses/by/4.0/",
  archivePrefix = "arXiv",
  primaryClass  = "cs.HC",
  eprint        = "2509.12408"
}

@INPROCEEDINGS{Angert2023-sz,
  title      = "Spellburst: A node-based interface for exploratory creative
                coding with natural language prompts",
  booktitle  = "Proceedings of the 36th Annual {ACM} Symposium on User
                Interface Software and Technology",
  author     = "Angert, Tyler and Suzara, Miroslav and Han, Jenny and Pondoc,
                Christopher and Subramonyam, Hariharan",
  publisher  = "ACM",
  month      =  oct,
  year       =  2023,
  address    = "New York, NY, USA",
  conference = "UIST '23: The 36th Annual ACM Symposium on User Interface
                Software and Technology",
  location   = "San Francisco CA USA"
}

@ARTICLE{Shen2026-cb,
  title         = "{StoryLensEdu}: Personalized learning report generation
                   through narrative-driven multi-agent systems",
  author        = "Shen, Leixian and Luo, Yan and Sheng, Rui and He, Yujia and
                   Li, Haotian and Yang, Leni and Qu, Huamin",
  month         =  feb,
  year          =  2026,
  copyright     = "http://arxiv.org/licenses/nonexclusive-distrib/1.0/",
  archivePrefix = "arXiv",
  primaryClass  = "cs.HC",
  eprint        = "2602.17067"
}

@INPROCEEDINGS{Suh2023-pb,
  title      = "Luminate: Structured generation and exploration of design space
                with large language models for {human-AI} co-creation",
  booktitle  = "Proceedings of the {CHI} Conference on Human Factors in
                Computing Systems",
  author     = "Suh, Sangho and Chen, Meng and Min, Bryan and Li, Toby Jia-Jun
                and Xia, Haijun",
  publisher  = "ACM",
  pages      = "1--26",
  month      =  may,
  year       =  2024,
  address    = "New York, NY, USA",
  conference = "CHI '24: CHI Conference on Human Factors in Computing Systems",
  location   = "Honolulu HI USA"
}

@ARTICLE{Asthana2023-wm,
  title     = "Summaries, highlights, and action items: Design, implementation
               and evaluation of an {LLM-powered} meeting recap system",
  author    = "Asthana, Sumit and Hilleli, Sagi and He, Pengcheng and Halfaker,
               Aaron",
  journal   = "Proc. ACM Hum. Comput. Interact.",
  publisher = "Association for Computing Machinery (ACM)",
  volume    =  9,
  number    =  2,
  pages     = "1--29",
  month     =  may,
  year      =  2025,
  copyright = "https://www.acm.org/publications/policies/copyright\_policy\#Background",
  language  = "en"
}

@ARTICLE{Guo2021-py,
  title     = "{Talk2Data} : A natural language interface for exploratory
               visual analysis via question decomposition",
  author    = "Guo, Yi and Shi, Danqing and Guo, Mingjuan and Wu, Yanqiu and
               Cao, Nan and Chen, Qing",
  journal   = "ACM Trans. Interact. Intell. Syst.",
  publisher = "Association for Computing Machinery (ACM)",
  month     =  feb,
  year      =  2024,
  language  = "en"
}

@INPROCEEDINGS{Park2024-th,
  title      = "The {CoExplorer} technology probe: A generative {AI-powered}
                adaptive interface to support intentionality in planning and
                running video meetings",
  booktitle  = "Designing Interactive Systems Conference",
  author     = "Park, Gun Woo (warren) and Panda, Payod and Tankelevitch, Lev
                and Rintel, Sean",
  publisher  = "ACM",
  pages      = "1638--1657",
  month      =  jul,
  year       =  2024,
  address    = "New York, NY, USA",
  copyright  = "https://www.acm.org/publications/policies/copyright\_policy\#Background",
  conference = "DIS '24: Designing Interactive Systems Conference",
  location   = "Copenhagen Denmark"
}

@ARTICLE{Lee2025-eu,
  title         = "{VIDEE}: Visual and interactive Decomposition, execution,
                   and evaluation of text analytics with intelligent agents",
  author        = "Lee, Sam Yu-Te and Ji, Chenyang and Wen, Shicheng and Huang,
                   Lifu and Liu, Dongyu and Ma, Kwan-Liu",
  month         =  jun,
  year          =  2025,
  copyright     = "http://creativecommons.org/licenses/by/4.0/",
  archivePrefix = "arXiv",
  primaryClass  = "cs.CL",
  eprint        = "2506.21582"
}

@INPROCEEDINGS{Zhang2023-cf,
  title      = "{VISAR}: A {human-AI} argumentative writing assistant with
                visual programming and rapid draft prototyping",
  booktitle  = "Proceedings of the 36th Annual {ACM} Symposium on User
                Interface Software and Technology",
  author     = "Zhang, Zheng and Gao, Jie and Dhaliwal, Ranjodh Singh and Li,
                Toby Jia-Jun",
  publisher  = "ACM",
  pages      = "1--30",
  month      =  oct,
  year       =  2023,
  address    = "New York, NY, USA",
  copyright  = "http://www.acm.org/publications/policies/copyright\_policy\#Background",
  conference = "UIST '23: The 36th Annual ACM Symposium on User Interface
                Software and Technology",
  location   = "San Francisco CA USA"
}

@INPROCEEDINGS{Cao2025-mx,
  title      = "Compositional structures as substrates for {human-AI}
                co-creation environment: A design approach and A case study",
  booktitle  = "Proceedings of the 2025 {CHI} Conference on Human Factors in
                Computing Systems",
  author     = "Cao, Yining and Huang, Yiyi and Truong, Anh and Shin, Hijung
                Valentina and Xia, Haijun",
  publisher  = "ACM",
  pages      = "1--25",
  month      =  apr,
  year       =  2025,
  address    = "New York, NY, USA",
  copyright  = "https://creativecommons.org/licenses/by-nc/4.0/",
  conference = "CHI 2025: CHI Conference on Human Factors in Computing Systems",
  location   = "Yokohama Japan"
}

@INPROCEEDINGS{Qiu2025-fy,
  title           = "{SmartMLVs}: {LLM-enabled} multiple linked views
                     generation for interactive visualization",
  booktitle       = "2025 {IEEE} 18th Pacific Visualization Conference
                     ({PacificVis})",
  author          = "Qiu, Tian and Wang, Fen and Huang, Shaohua and Guo, Meng
                     and Zhao, Yuheng and Li, Jincheng and Chen, Siming",
  publisher       = "IEEE",
  pages           = "58--68",
  month           =  apr,
  year            =  2025,
  conference      = "2025 IEEE 18th Pacific Visualization Conference
                     (PacificVis)",
  location        = "Taipei City, Taiwan"
}

@ARTICLE{Hong2023-mh,
  title         = "Conversational {AI} Threads for visualizing multidimensional
                   datasets",
  author        = "Hong, Matt-Heun and Crisan, Anamaria",
  month         =  nov,
  year          =  2023,
  copyright     = "http://creativecommons.org/licenses/by/4.0/",
  archivePrefix = "arXiv",
  primaryClass  = "cs.HC",
  eprint        = "2311.05590"
}

@ARTICLE{Wang2026-ah,
  title     = "Beyond interestingness: Semantic and context-aware natural
               language query recommendations for visual data analysis",
  author    = "Wang, Xingbo and Li, Siyuan and Cheng, Furui and Wang, Yong and
               Long, Jiang and Lu, Hong and Qu, Huamin and Xu, Ke",
  journal   = "Vis. Inform.",
  publisher = "Elsevier BV",
  number    =  100347,
  pages     = "100347",
  month     =  jul,
  year      =  2026,
  copyright = "http://creativecommons.org/licenses/by-nc-nd/4.0/",
  language  = "en"
}

@ARTICLE{Gunklach2025-tp,
  title     = "{StoryPoint}: {GenAI-supported} domain-specific data story
               authoring for enterprises",
  author    = "Gunklach, Jonas and Mueller, Elias and Knaeble, Merlin and
               Maedche, Alexander",
  journal   = "Int. J. Hum. Comput. Stud.",
  publisher = "Elsevier BV",
  volume    =  205,
  number    =  103655,
  pages     = "103655",
  month     =  nov,
  year      =  2025,
  copyright = "http://creativecommons.org/licenses/by/4.0/",
  language  = "en"
}

@ARTICLE{Latif2022-rq,
  title     = "Kori: Interactive synthesis of text and charts in data documents",
  author    = "Latif, Shahid and Zhou, Zheng and Kim, Yoon and Beck, Fabian and
               Kim, Nam Wook",
  journal   = "IEEE Trans. Vis. Comput. Graph.",
  publisher = "Institute of Electrical and Electronics Engineers (IEEE)",
  volume    =  28,
  number    =  1,
  pages     = "184--194",
  month     =  jan,
  year      =  2022,
  copyright = "https://ieeexplore.ieee.org/Xplorehelp/downloads/license-information/IEEE.html",
  language  = "en"
}

@ARTICLE{Gao2026-sm,
  title     = "{SceneLoom}: Communicating data with scene context",
  author    = "Gao, Lin and Shen, Leixian and Zhao, Yuheng and Lan, Jiexiang
               and Qu, Huamin and Chen, Siming",
  journal   = "IEEE Trans. Vis. Comput. Graph.",
  publisher = "Institute of Electrical and Electronics Engineers (IEEE)",
  volume    =  32,
  number    =  1,
  pages     = "1328--1338",
  month     =  jan,
  year      =  2026,
  copyright = "https://ieeexplore.ieee.org/Xplorehelp/downloads/license-information/IEEE.html",
  language  = "en"
}

@INPROCEEDINGS{Siddiqui2026-aw,
  title      = "Teaching spell checkers to teach: Pedagogical program synthesis
                for interactive learning",
  booktitle  = "Proceedings of the 31st International Conference on Intelligent
                User Interfaces",
  author     = "Siddiqui, Momin N and Cavez, Vincent and Rangasrinivasan,
                Sahana and Olszewski, Abbie and Setlur, Srirangaraj and
                Agrawala, Maneesh and Subramonyam, Hari",
  publisher  = "ACM",
  pages      = "1322--1339",
  month      =  mar,
  year       =  2026,
  address    = "New York, NY, USA",
  copyright  = "http://www.acm.org/publications/policies/copyright\_policy\#Background",
  conference = "IUI '26: 31st International Conference on Intelligent User
                Interfaces",
  location   = "Paphos Cyprus"
}

@ARTICLE{Li2025-tm,
  title         = "Composing data stories with meta relations",
  author        = "Li, Haotian and Ying, Lu and Shen, Leixian and Wang, Yun and
                   Wu, Yingcai and Qu, Huamin",
  month         =  jan,
  year          =  2025,
  copyright     = "http://arxiv.org/licenses/nonexclusive-distrib/1.0/",
  archivePrefix = "arXiv",
  primaryClass  = "cs.HC",
  eprint        = "2501.03603"
}

@INPROCEEDINGS{huang2025narrative,
  title      = "Narrative scaffolding: A narrative-first framework for
                data-driven sensemaking",
  booktitle  = "Proceedings of the 31st International Conference on Intelligent
                User Interfaces",
  author     = "Huang, Oliver and Fatir, Muhammad and Luo, Tianyu and Suh,
                Sangho and Subramonyam, Hariharan and Nobre, Carolina",
  publisher  = "ACM",
  pages      = "1112--1140",
  month      =  mar,
  year       =  2026,
  address    = "New York, NY, USA",
  conference = "IUI '26: 31st International Conference on Intelligent User
                Interfaces",
  location   = "Paphos Cyprus"
}

@ARTICLE{Li2026-zi,
  title         = "Spatula: Exploring on-demand in-situ interfaces and
                   interaction for attribute control",
  author        = "Li, Boyu and Qiu, Linjie and Yuan, Lin-Ping and Wang, Duotun
                   and Jiang, Yue and Wang, Zeyu and Fu, Hongbo",
  month         =  jul,
  year          =  2026,
  copyright     = "http://creativecommons.org/licenses/by/4.0/",
  archivePrefix = "arXiv",
  primaryClass  = "cs.HC",
  eprint        = "2607.10405"
}

@INPROCEEDINGS{Li2026-qp,
  title      = "When should teachers control {AI} generation for mathematics
                visuals?",
  booktitle  = "Proceedings of the Thirteenth {ACM} Conference on Learning @
                Scale",
  author     = "Li, Zhengxu and Wang, Junling and Wang, April Yi",
  publisher  = "ACM",
  pages      = "218--229",
  month      =  jun,
  year       =  2026,
  address    = "New York, NY, USA",
  conference = "L@S '26: Thirteenth ACM Conference on Learning @ Scale",
  location   = "Seoul Republic of Korea"
}

@ARTICLE{Kim2026-jy,
  title         = "Maru: Information Architecture as a shared language for
                   generating aligned and persistent user interfaces",
  author        = "Kim, Eunhye and Choi, Daeun and Min, Bryan and Yi, Hyunjung
                   and Jiang, Yue and Kim, Juho",
  month         =  aug,
  year          =  2026,
  copyright     = "http://creativecommons.org/licenses/by/4.0/",
  archivePrefix = "arXiv",
  primaryClass  = "cs.HC",
  eprint        = "2608.25565"
}

@inproceedings{szekely1993beyond,
  title={Beyond interface builders: Model-based interface tools},
  author={Szekely, Pedro and Luo, Ping and Neches, Robert},
  booktitle={Proceedings of the INTERACT'93 and CHI'93 Conference on Human Factors in Computing Systems},
  pages={383--390},
  year={1993}
}

@article{meixner2011past,
author = "Meixner, Gerrit and Paternò, Fabio and Vanderdonckt, Jean",
title = "Past, Present, and Future of Model-Based User Interface Development",
year = 2011,
editor = "Ziegler, Jürgen",
journal = "i-com",
journal = "i-com",
volume = "10",
number = "3",
publisher = "Oldenbourg Wissenschaftsverlag GmbH",
address = "München",
pissn = "1618-162X",
pages = "2--11",
}

@article{gajos2010automatically,
  title={Automatically generating personalized user interfaces with Supple},
  author={Gajos, Krzysztof Z and Weld, Daniel S and Wobbrock, Jacob O},
  journal={Artificial intelligence},
  volume={174},
  number={12-13},
  pages={910--950},
  year={2010},
  publisher={Elsevier}
}

@book{cypher1993watch,
  title={Watch what I do: programming by demonstration},
  author={Cypher, Allen and Halbert, Daniel Conrad},
  year={1993},
  publisher={MIT press}
}

@article{kay1977personal,
  title={Personal dynamic media},
  author={Kay, Alan and Goldberg, Adele},
  journal={Computer},
  volume={10},
  number={3},
  pages={31--41},
  year={1977},
  publisher={IEEE}
}

\clearpage
\appendix
\section{Appendix}
\label{sec:appendix}

\subsection{Author Contributions} \label{sec:authors}

This project was a large collaboration with 51 researchers across 31 institutions. This team effort was built on countless contributions from everyone involved. To acknowledge individual authors’ contributions and enable future inquiries to be directed appropriately, we listed authors in three different ways in our paper and artifact.

\subsection{Overall Author List}

In the beginning of the project, each author signed up for one of the four roles in the project. Project leads oversaw the entire project, supporting team leads and members. Team leads kept team members on track, provided feedback on literature review and writing, and maintained alignment with the project’s direction. Team members contributed to decision making, conducted extensive literature review, and wrote the paper. Advisors, although sometimes not directly involved in literature review and writing, provided additional guidance and feedback. Some authors took on two roles, occasionally blurring the role distinctions. The following list contains each author’s name, affiliation, and contributions, grouped by their main self-assigned role.

\textbf{Project Leads}

\begin{itemize}
    \item \textbf{Katja Pott} (Bern University of Applied Sciences) Led and managed the overall project, prepared bi-weekly project meetings and regular group-wide meetings, developed definition, filtered papers, designed dimensions and codes, participated in writing, designed figures
    \item \textbf{Eunhye Kim} (Korea Advanced Institute of Science \& Technology (KAIST)) Developed definition, wrote background section, prepared agent-based scripts and ran agent-based filtering, filtered papers, designed dimensions and codes
    \item \textbf{Chenyang Wang} (Bern University of Applied Sciences) Supported in overall project management, participated in writing 
    \item \textbf{Thiemo Wambsganss} (Bern University of Applied Sciences) Senior advisor to the overall project management, participated in writing
    \item \textbf{Juho Kim} (Korea Advanced Institute of Science \& Technology (KAIST)) Senior advisor to overall project management, participated in writing
\end{itemize}

\textbf{Team Leads (alphabetical)}

\begin{itemize}
    \item \textbf{Michaela Benk} (University of Zurich) Led the User team, prepared weekly team meetings, filtered papers, designed dimensions and codes, coded papers, and participated in writing (initial)
    \item \textbf{Tommaso Calò} (IT University of Copenhagen) Led the Technology team, prepared weekly team meetings, filtered papers, designed dimensions and codes, coded papers, participated in writing (initial), and contributed to the GenUI definition and filtering protocol
    \item \textbf{Vincent Cavez} (Stanford University) Led the Interaction team, prepared weekly team meetings, filtered papers, designed dimensions and codes, coded papers, and participated in writing (initial)
    \item \textbf{Felix Kretzer} (Karlsruhe Institute of Technology) Led the Task team, prepared weekly team meetings, filtered papers, designed dimensions and codes, coded papers, and participated in writing (initial)
\end{itemize}

\textbf{Team Members (alphabetical)}

\begin{itemize}
    \item \textbf{Mohammad Raihanul Bashar} (Concordia University) designed dimensions and codes, coded papers, participated in writing (initial version: especially in the Interaction section; \& revision of the entire paper), and supported additionally in coding papers for the User dimension
    \item \textbf{DaEun Choi} (Korea Advanced Institute of Science \& Technology (KAIST)) designed dimensions and codes, and coded papers
    \item \textbf{Besjon Cifliku} (Center for Advanced Internet Studies (CAIS)) designed dimensions and codes, and coded papers
    \item \textbf{Christine Dierk} (Adobe Research) designed dimensions and codes, and coded papers, and participated in writing (initial) (especially in the Technology section)
    \item \textbf{Camille Dupré} (Carl Berger-Levrault) designed dimensions and codes, and coded papers
    \item \textbf{Arthur Fages} (University of Toulouse, IRIT) designed dimensions and codes, and coded papers
    \item \textbf{Kashif Imteyaz} (Northeastern University) designed dimensions and codes, coded papers, and supported additionally in coding papers for the User dimension
    \item \textbf{Daeheon Jeong} (Korea Advanced Institute of Science \& Technology (KAIST)) designed dimensions and codes, coded papers, and designed the teaser \& design space figure as well as supported in the methods figure
    \item \textbf{Alexandre Kabil} (Université Paris-Saclay, CNRS, LISN) designed dimensions and codes, and coded papers
    \item \textbf{Ritesh Kanchi} (Harvard University) designed dimensions and codes, and coded papers
    \item \textbf{David Chuan-En Lin} (Stanford University) designed dimensions and codes, and coded papers
    \item \textbf{Seyed Parsa Neshaei} (EPFL) designed dimensions and codes, coded papers, and supported additionally in coding papers for the User dimension
    \item \textbf{Pavel Okopnyi} (University of Bergen) designed dimensions and codes, and coded papers
    \item \textbf{Audrey Ostrom} (University of California, Santa Cruz) designed dimensions and codes, and coded papers
    \item \textbf{Xiaohan Peng} (Université Paris-Saclay, CNRS, Inria) designed dimensions and codes, coded papers, and supported additionally in coding papers for the User dimension
    \item \textbf{Kewen Peng} (University of Utah) designed dimensions and codes, and coded papers
    \item \textbf{Maria Rothvoss Buchheimer} (Karlsruhe Institute of Technology) designed dimensions and codes, and coded papers
    \item \textbf{Lea Schollerer} (University of Applied Sciences Munich (HM)) designed dimensions and codes, and coded papers
    \item \textbf{Abhinand Shibu} (ETEPS Labs) designed dimensions and codes, and coded papers
    \item \textbf{Momin N. Siddiqui} (Georgia Institute of Technology) designed dimensions and codes, coded papers, and supported additionally in coding papers for the User dimension
    \item \textbf{Sruti S Srinidhi} (Carnegie Mellon University) designed dimensions and codes, and coded papers
    \item \textbf{Bella Tadson} (Karlsruhe Institute of Technology) designed dimensions and codes, coded papers, and participated in writing (initial) (especially in the discussion section)
    \item \textbf{Priyan Vaithilingam} (Apple) designed dimensions and codes, and coded papers
    \item \textbf{Adrian Wegener} (Karlsruhe Institute of Technology) designed dimensions and codes, and coded papers
    \item \textbf{Léane Wettstein} (Bern University of Applied Sciences) designed dimensions and codes, coded papers, and supported in writing (initial \& revision)
    \item \textbf{Beichen Xue} (University of Utah) designed dimensions and codes, and coded papers
    \item \textbf{Jiayu Yuki Yin} (University of California, Santa Cruz) designed dimensions and codes, and coded papers
    \item \textbf{Xinqi Zhang} (Santa Clara University) designed dimensions and codes, and coded papers
    \item \textbf{Luciana Terceiro} (Uppsala University) designed dimensions and codes, and coded papers
    \item \textbf{Yeeun Lee} (Korea National University of Heritage) designed dimensions and codes, and coded papers
\end{itemize}

\textbf{Advisors (alphabetical)}

\begin{itemize}
    \item \textbf{Frode Guribye} (University of Bergen) designed dimensions and codes and participated in writing (initial)
    \item \textbf{Savindu Herath} (Bern University of Applied Sciences/ETH Zürich) Participated in writing (initial)
    \item \textbf{Yue Jiang} (University of Utah) Participated in writing (initial)
    \item \textbf{Tiffany Knearem} (TK Research) Provided input to the definition and systematic literature review, designed dimensions and codes and participated in writing (initial), participated in writing (initial), especially in the Abstract and provided feedback to the publication throughout the process
    \item \textbf{Janin Koch} (Inria Lille) designed dimensions and codes and participated in writing (initial)
    \item \textbf{Kyungho Lee} (Ulsan National University of Science \& Technology (UNIST)) Provided input to the definition and participated in writing (initial), especially in the definition section and provided feedback to the publication throughout the process
    \item \textbf{Siân Lindley} (Microsoft Research) Provided input to the definition and systematic literature review, participated in writing (initial), especially in the introduction and definition section, and provided feedback to the publication throughout the process
    \item \textbf{Alexander Maedche} (Karlsruhe Institute of Technology) designed dimensions and codes and participated in writing (initial)
    \item \textbf{Hanna Moser} (Munich University of Applied Sciences) designed dimensions and codes, participated in writing (initial), especially in the Task section, and provided feedback to the publication throughout the process
    \item \textbf{Jeffrey Nichols} (Apple) Provided input to the background section
    \item \textbf{Roman Rietsche} (Bern University of Applied Sciences) designed dimensions and codes and participated in writing (initial)
    \item \textbf{Matthias Söllner} (University of Kassel) designed dimensions and codes and participated in writing (initial)
\end{itemize}

\subsubsection{Team-Specific Author Lists}

As described in Section \ref{methods}, the authors were split into four teams to develop team-specific categories and codes based on the four dimensions. Each team operated as its own project group in that most teams had separate bi-weekly meetings. Below, we specify a team- specific author list for each team. 

\begin{itemize}
    \item \textbf{Task:} Felix Kretzer (team lead), Arthur Fages (team member), Daeheon Jeong (team member), Kewen Peng (team member), Maria Rothvoss Buchheimer (team member), Lea Schollerer (team member), Bella Tadson (team member), Adrian Wegener (team member), Beichen Xue (team member), Alexander Maedche (advisor), Hanna Moser (advisor)
    \item \textbf{User:} Michaela Benk (team lead), Alexandre Kabil (team member), Pavel Okopnyi (team member), Léane Wettstein (team member), Xinqi Zhang (team member), Luciana Terceiro (team member), Yeeun Lee (team member), Frode Guribye (advisor)
    \item \textbf{Technology:} Tommaso Calò (team lead), Besjon Cifliku (team member), Christine Dierk (team member), Seyed Parsa Neshaei (team member), Audrey Ostrom (team member), Abhinand Shibu (team member), Sruti S Srinidhi (team member), Priyan Vaithilingam (team member), Matthias Söllner (advisor)
    \item \textbf{Interaction:} Vincent Cavez (team lead), Mohammad Raihanul Bashar (team member), DaEun Choi (team member), Camille Dupré (team member), Kashif Imteyaz (team member), Ritesh Kanchi (team member), David Chuan-En Lin (team member), Xiaohan Peng (team member), Momin N. Siddiqui (team member), Jiayu Yuki Yin (team member), Janin Koch (advisor), Matthias Söllner (advisor)
\end{itemize}

\subsection{Corpus of Publications}

\begin{table}[H]
    \centering
    \begin{tabularx}{\linewidth}{|l|>{\raggedright\arraybackslash}X|}
        \hline
        \textbf{Phase} & \textbf{Included Papers} \\
        \hline
        Keyword Search & \cite{Hojo2025-nw,cao_generative_2025,vaithilingam_dynavis_2024,park_bridging_2026,Ren2026-sz,Beason2026-hh,Deng2026-mv,amin2025composable,Monteiro2026-gc,Ma2025-dg,Kretzer2025-mk,Sheng2026-vd}\\
        \hline
        Snowballing 1 & \cite{Liu2026-sw,Bhattacharjee2026-pw,Chen2022-ph,Lange2026-ou,Tu2026-ee,Lange2025-hj,Ram2026-zb,Srinivasan2023-lr,Gu2025-lz,Calo2026-zq,Wei2023-mz,Dibia2019-hk,Wang2023-lh,zhao_lightva_2025,Cheng2024-sh,Kolthoff2024-yn,Xie2026-ap,Yeh2026-kw,Liu2026-ho,Kasibatla2025-ck,Huang2021-gk,Feng2023-ka,lu_misty_2025,Lam2026-ib,Tang2025-uw,Aveni2025-po,Wu2026-kd,Liu2026-zd,Chen2025-ua,Xu2026-zl,Gunasekaran2026-gy,Riche2025-tc,Wang2025-gu,Min2025-yj,Ma2025-jh,Drosos2025-sp,Leung2025-cm,Kaputa2026-oy,Liu2024-je}\\
        \hline
        Snowballing 2 & \cite{Zhang2025-we,Tian2023-lh,Li2025-st,Deng2023-op,Chen2025-ix,Shuai2026-cr,Ma2023-aw,Vu2025-xz,Gao2025-hy,Ge2025-xe,Zhou2023-ou,Zheng2026-hn,Gmeiner2025-lg,Chen2025-pc,Yan2024-th,Wang2025-ns,Ye2025-iw,Wu2022-ln,Zhao2025-rf,Zhang2025-at,Tian2025-js,Yang2025-mz,Angert2023-sz,Shen2026-cb,Suh2023-pb,Asthana2023-wm,Guo2021-py,Park2024-th,Lee2025-eu,Zhang2023-cf,Cao2025-mx,Qiu2025-fy}\\
        \hline
        Snowballing 3 & \cite{Hong2023-mh,Wang2026-ah,Gunklach2025-tp,Latif2022-rq,Gao2026-sm,Li2025-tm,Li2026-zi,Li2026-qp,huang2025narrative} \\
        \hline
        Manual additions & \cite{Siddiqui2026-aw,Kim2026-jy} \\
        \hline
    \end{tabularx}
    \caption{Final Corpus of Publications included from our Structured Literature Review (Section \ref{SLR})}
    \label{tab:includedPapers}
\end{table}

\clearpage
\onecolumn
\subsection{Agent instructions (system prompt).} \label{agent_script}
\leavevmode\begin{lstlisting}
You are one of three independent reviewers screening a publication for a systematic literature review on Generative User Interfaces (GenUI). Each reviewer receives the same instructions and the same full text and works alone; your decisions are later compared. Decide from the full text only. Do not use prior knowledge of the paper, its authors, or its reputation. Assess the system's strongest candidate interface, i.e., the deepest layer of the interface that the model itself generates, and name it. Read the system and implementation sections; the abstract is not sufficient.

INTERFACE. A graphical structure that mediates interaction between a person and a system: its form (its graphical components and their composition), as distinct from the content that fills it. Only the model's own contribution counts. Structure that the user assembles, or that the designer fixed in advance, does not.

STRUCTURE. Element types (what kinds of parts exist, e.g., a chart, a slider, a panel; a bar vs. a node-link encoding) and the relations among them: composition (which elements coexist and how they are arranged), encoding (how data maps to form), navigation (flows and transitions between views), control form (which kinds of controls exist), and logical dependencies between elements. Not structure: content and values (text, labels, data, media); more copies of the same element type; element types the user picks from a fixed palette; internal data structures (e.g., a tree) that only decide which content appears and in what order.

TIERS. Assign the highest layer the model generates.
L0 - nothing new; the model operates or adapts an existing interface (e.g., agents driving existing applications).
L1 - content written into a fixed set of components.
L2 - parameters or instances; the model decides which components appear and how many within a fixed scaffold, even if each component uses a fixed template.
L3 - the structure itself: new element types and the relations among them. L3 requires a generated relation (e.g., composition or linked views); a single generated element type, encoding, or control stays L2.

BLANKING TEST. Take two different outputs, blank all content, and collapse repeated elements to one. If nothing of the model's survives, L1. If the same skeleton survives with different slots filled, L2. If differently shaped skeletons survive, L3.

GATES. Check independently of the tier.
Produced - the model outputs an interface artifact, rather than analyzing, labeling, retrieving, or recommending.
Learned - a learned model performs the generation, not rules, programming by demonstration, constraint solving, search or optimization, or grammar-based parsing.
Output is an interface - the generated artifact is an interface. A generated chart, diagram, visualization, or report shown to the user in the system counts; a data video, product image, 3D scene, or output only scored on a benchmark does not.
Structure not supplied - the structure was generated, not transcribed from the input (e.g., screenshot-to-code).
Human user - a person interacts with the result. Do not judge evaluation quality or whether a formal user study was run.

LABEL. IN if all five gates hold and the tier is L2 or L3. BORDERLINE only when the decision depends on a judgment the text cannot settle (typically L1 vs. L2, or whether the output counts as an interface). Otherwise OUT.

HARD CASES. L1 vs. L2 is the hardest boundary: generated units that flow as content into a fixed display are L1; interface components the model chooses and arranges are L2. When the user rather than the model reshapes the structure (e.g., malleable interfaces), score only what the model generates.

OUTPUT. Return only the structured record: candidate_interface, gates{produced, learned, output_is_ui, structure_not_supplied, human_user}, tier, label, confidence (low/medium/high), evidence (one verbatim quote <= 40 words, with its section), rationale (1-3 sentences: apply the blanking test and name any failing gate).
\end{lstlisting}

\clearpage

\subsection{Tables of Dimensions} \label{sec:tables_dimensions}


\begin{table}[!htbp]
\footnotesize
\setlength{\tabcolsep}{4pt}
\renewcommand{\arraystretch}{1.3}
\begin{tabularx}{\textwidth}{@{}c@{\hspace{8pt}}lX@{}}
\toprule
 & \textbf{Code} & \textbf{Definition} \\
\midrule

\multirow{7}{*}{\textcolor{User}{\dimname{Demographic Profile}}}
 & \multicolumn{2}{@{}l}{\textit{What demographic details of the users are considered?}} \\
\cmidrule(l){2-3}
& Age                 &  User's age\\
& Gender               & User's gender\\
& Education            & User's educational background\\
& Profession          &  User's profession\\
& Language \& Culture  & User's primary language or cultural background\\
& Special Needs  & User's disability, accessibility needs, or other special requirements\\

\midrule

\multirow{5}{*}{\textcolor{User}{\dimname{User Prerequisites}}}
 & \multicolumn{2}{@{}l}{\textit{What prior user knowledge, skills, or usage context are considered?}} \\
\cmidrule(l){2-3}
& Domain Knowledge    & Level of subject-matter expertise (e.g., novice vs.\ expert)\\
& Visualization and UI Design Knowledge  & Level visualization or UI design knowledge\\
& GenAI Familiarity    & Familiarity with generative-AI tools or concepts \\
& Programming Skills  & Prior coding or software-development skills\\
\midrule

\multirow{7}{*}{\textcolor{User}{\dimname{User Preferences}}}
 & \multicolumn{2}{@{}l}{\textit{What does the user prefer in their interaction with GenUI?}} \\
\cmidrule(l){2-3}
& Control & User's preferred ability to control or override the system's behavior or generated output\\ 
& Autonomy & User's preferred degree of delegation to the system \\ 
& Flexibility & User's preferred level of freedom to express their intent at multiple granularities or through different forms of instruction\\
& Specification & User's preferred prompting approach and precision when specifying their intent\\
& Modality & User's preferred input and output modality (e.g., text, voice, visual) \\
& Traceability & User's preferred ability to inspect or track the system's reasoning or actions\\
\midrule

\multirow{9}{*}{\textcolor{User}{\dimname{User Perceptions}}}
 & \multicolumn{2}{@{}l}{\textit{What characterizes the user's perceptions of GenUI?}} \\
\cmidrule(l){2-3}
& Agency & Extent to which users can direct or influence the system’s behavior\\
& Output Quality & Extent to which users perceive the system’s outputs as accurate, relevant, or useful\\
& Adaptability & Extent to which users perceive the system adapting to their changing needs, preferences, or context \\
& Transparency &  Extent to which users perceive the system’s behavior, reasoning, or outputs as understandable and transparent \\
& Technology Acceptance & Extent to which users perceive the system as easy to learn and useful or valuable for accomplishing their tasks\\
& Gulf of Execution & Extent to which users experience difficulty translating their intentions into actions that the system can execute \\
& Gulf of Evaluation & Extent to which users experience difficulty interpreting the system’s behavior or outputs and determining whether they align with their intentions\\
& Trust & Extent to which users trust the system's outputs and behavior\\
\midrule

\multirow{6}{*}{\textcolor{User}{\dimname{\shortstack{User Outcomes}}}}
 & \multicolumn{2}{@{}l}{\textit{What changes for the user as a consequence of using GenUI?}} \\
\cmidrule(l){2-3}
& Efficiency & User's performance or ability to complete their tasks more quickly\\
& Workload reduction  & User's mental and task-related demands when completing their tasks\\
& Creativity & User's ability to explore or generate creative ideas\\
& Hedonic Experience & User enjoyment or satisfaction with their interaction or outputs\\

\bottomrule
\end{tabularx}
\caption{User dimensions, codes, and definitions.}
\label{tab:user-dimensions}
\end{table}

\clearpage


\begin{table*}[t]
\centering
\footnotesize
\setlength{\tabcolsep}{3pt}
\renewcommand{\arraystretch}{1.05}
\begin{tabularx}{\textwidth}{@{}c@{\hspace{6pt}}lX@{}}
\toprule
 & \textbf{Code} & \textbf{Definition} \\
\midrule

\multirow{6}{*}{\textcolor{Task}{\dimname{Domain}}}
 & \multicolumn{2}{@{}l}{\textit{In which field of practice is the task situated?}} \\
\cmidrule(l){2-3}
& \taskcode{Data and Analytics}          & Tasks operating on datasets: charting, exploration, dashboards \\
& \taskcode{Education and Learning}      & Instructional and learning settings: courseware, tutoring, self-regulated learning \\
& \taskcode{Creative Production}         & Expressive artifacts: writing, visual media, design ideation \\
& \taskcode{Personal and Everyday Life}  & Private organisation and consumption: travel, food, household, purchasing \\
& \taskcode{Software and Interface Development} & Building software and interfaces, the field of practice is software or interface development itself \\
\midrule

\multirow{4}{*}{\textcolor{Task}{\dimname{\shortstack{Task\\Structuredness}}}}
 & \multicolumn{2}{@{}l}{\textit{How well-structured is the task with respect to goal, path, and success criteria?}} \\
\cmidrule(l){2-3}
& \taskcode{Well-Defined} & Goal, solution path, and success criteria are specified in advance \\
& \taskcode{Open-Ended}   & Specification is partial but stable over the course of the task \\
& \taskcode{Evolving}     & Goal or requirements change during execution \\  \\
\midrule

\multirow{3}{*}{\textcolor{Task}{\dimname{\shortstack{Task\\Complexity}}}}
 & \multicolumn{2}{@{}l}{\textit{Over how many interdependent steps does the task extend?}} \\
\cmidrule(l){2-3}
& \taskcode{Single-Step} & Accomplished in one self-contained step \\
& \taskcode{Multi-Step}  & Spanning several interdependent steps \\  \\
\midrule

\multirow{5}{*}{\textcolor{Task}{\dimname{\shortstack{Level of\\Collaboration}}}}
 & \multicolumn{2}{@{}l}{\textit{To what extent does the task require collaboration between people?}} \\
\cmidrule(l){2-3}
& \taskcode{Individual} & Performed by one person, without collaboration \\
& \taskcode{Team }      & Requiring collaboration among a few identifiable people \\
& \taskcode{Community}  & Carried out by, or serving, a broader collective \\  \\
\midrule

\multirow{6}{*}{\textcolor{Task}{\dimname{Activity}}}
 & \multicolumn{2}{@{}l}{\textit{Which activities does the task comprise?}} \\
\cmidrule(l){2-3}
& \taskcode{Content Generation}  & Production of a new artifact: creating, ideating, structuring \\
& \taskcode{Editing}             & Transformation of an existing artifact \\
& \taskcode{Information Seeking} & Retrieval, exploration, or condensation of information \\
& \taskcode{Decision Making}     & Selection among alternatives, or recommendation of one \\
& \taskcode{Planning}            & Arrangement of steps, resources, or schedules into a course of action \\
\midrule

\multirow{4}{*}{\textcolor{Task}{\dimname{\shortstack{Task\\Relation}}}}
 & \multicolumn{2}{@{}l}{\textit{Is the generated interface the object of the task, or the medium through which another task is carried out?}} \\
\cmidrule(l){2-3}
& \taskcode{Interface as Artifact} & The generated interface is the object of work: prototyping, authoring, tool building \\
& \taskcode{Interface as Medium}   & The generated interface mediates a task whose object lies elsewhere \\  \\
\midrule

\multirow{7}{*}{\textcolor{Task}{\dimname{\shortstack{Situational\\Driver}}}}
 & \multicolumn{2}{@{}l}{\textit{Which condition in the current situation drives the use of a generated interface?}} \\
\cmidrule(l){2-3}
& \taskcode{Workflow Fragmentation} & The prior workflow is dispersed across disconnected tools and manual steps \\
& \taskcode{Access Barrier}         & Prior entry required expertise the target user does not hold: domain knowledge, interface skills \\
& \taskcode{Evolving Needs}         & Requirements shift over time, so a fixed interface ceases to fit \\
& \taskcode{Possibility-Seeking}    & No fixed target is specified; the interaction is oriented toward exploring what the system affords \\
& \taskcode{Coordination Breakdown} & Coordination through existing channels fails under fragile or time-critical conditions \\
& \taskcode{Creativity Limitation}  & Current tools or practices constrain the user's creative range \\
\midrule

\multirow{8}{*}{\textcolor{Task}{\dimname{\shortstack{Desired\\Outcome}}}}
 & \multicolumn{2}{@{}l}{\textit{Which property should the outcome have?}} \\
\cmidrule(l){2-3}
& \taskcode{Effort Reduction}    & The outcome is obtained with reduced time or manual effort \\
& \taskcode{Output Reliability}  & The outcome is correct, consistent, and dependable \\
& \taskcode{Malleability}        & The outcome remains structurally adjustable after generation \\
& \taskcode{Personalization}     & The outcome is fitted to the individual user's context or preferences \\
& \taskcode{User Control }       & The user retains authority over, and insight into, how the outcome is produced \\
& \taskcode{Iteration Support}   & The outcome admits refinement and recombination across successive rounds \\
& \taskcode{Creativity Support}  & The outcome extends the user's expressive or exploratory range \\

\bottomrule
\end{tabularx}
\caption{Task dimensions, codes, and definitions. \textcolor{Task}{Desired Outcome} denotes properties targeted by the system rather than measured evaluation metrics. \textcolor{Task}{Task Structuredness}, \textcolor{Task}{Task Complexity}, and \textcolor{Task}{Level of Collaboration} are ordinal at the task level. All dimensions allow multiple codes per paper because a paper may describe several tasks. Within a task, \textcolor{Task}{Domain}, \textcolor{Task}{Activity}, \textcolor{Task}{Task Relation}, \textcolor{Task}{Situational Driver}, and \textcolor{Task}{Desired Outcome} allow multiple codes. Both \textcolor{Task}{Task Relation} codes may co-occur when the generated interface is simultaneously an object of work and a medium for accomplishing another task. \textcolor{Task}{Domain} codes represent fields of practice at the same level of abstraction and may co-occur. Papers that present a generative interface without situating its use in a field of practice receive no \textcolor{Task}{Domain} code.}
\label{tab:task-dimensions}
\end{table*}

\clearpage


{\footnotesize
\setlength{\tabcolsep}{3pt}
\renewcommand{\arraystretch}{1.0}
\begin{xltabular}{\textwidth}{@{}c@{\hspace{6pt}}lX@{}}
\toprule
 & \textbf{Code} & \textbf{Definition} \\
\midrule
\endfirsthead
\toprule
 & \textbf{Code} & \textbf{Definition} \emph{(continued)} \\
\midrule
\endhead
\midrule
\endfoot
\bottomrule
\caption{Interaction dimensions, codes, and definitions. The \textcolor{Interaction}{UI}, \textcolor{Interaction}{User}, and \textcolor{Interaction}{System} prefixes locate each dimension on the interaction loop; \textcolor{Interaction}{System} denotes the backend side of the loop (what the system delivers through the interface, observable on screen), not the Technology aspect~\cite{lee_design_2024}. \textcolor{Interaction}{System-Evolution} is ordinal and mutually exclusive; all other dimensions allow multiple codes per paper.}
\label{tab:interaction-dimensions}
\endlastfoot
\multirow{6}{*}{\intdimname{\shortstack{UI -\\Invocation}}}
& \multicolumn{2}{@{}l}{\textit{What initiates a generation event?}} \\*
& \multicolumn{2}{@{}l}{\scriptsize\textit{multi-label}} \\*
\cmidrule(l){2-3}\noalign{\penalty10000}
& \intcode{Explicit user request} & The user actively asks for generation: a natural-language prompt, a Generate button, a task submission. \\*
& \intcode{Action by-product} & Generation follows a user action that was not meant to generate: an upload, a capture, a selection. \\*
& \intcode{State trigger} & Generation fires when a monitored state satisfies a condition: a mismatch detected between two artifacts, a missing element, a metric crossing a threshold. \\*
& \intcode{System anticipation} & The system generates on its own initiative, without a request and without a firing condition, anticipating a need the user has not yet expressed. \\*
\midrule\noalign{\penalty0}

\multirow{8}{*}{\intdimname{\shortstack{UI -\\Differentiation}}}
& \multicolumn{2}{@{}l}{\textit{How can the user tell generated from non-generated parts?}} \\*
& \multicolumn{2}{@{}l}{\scriptsize\textit{multi-label}} \\*
\cmidrule(l){2-3}\noalign{\penalty10000}
& \intcode{Spatial separation} & The generated output occupies a dedicated zone: panel, column, sidebar, distinct region. \\*
& \intcode{Visual marking} & Generated elements are marked in place: border, colour, badge, origin label. \\*
& \intcode{Media difference} & The generated output is a different media type from the user's contribution; the medium carries the distinction. \\*
& \intcode{On-demand revelation} & The distinction is not permanent but can be summoned: a toggle, a provenance or lineage link. \\*
& \intcode{Unmarked} & A non-generated part exists but the generated output is presented identically to it. \\*
& \intcode{None (all generated)} & Everything on screen is generated; there is nothing to tell apart. \\*
\midrule\noalign{\penalty0}

\multirow{8}{*}{\intdimname{\shortstack{UI -\\Inspection}}}
& \multicolumn{2}{@{}l}{\textit{How can the user examine what was generated?}} \\*
& \multicolumn{2}{@{}l}{\scriptsize\textit{multi-label}} \\*
\cmidrule(l){2-3}\noalign{\penalty10000}
& \intcode{Process trace} & Intermediate states of the generation process are inspectable on demand: pipeline steps, reasoning tree, checkpoints. \\*
& \intcode{Source exposure} & The underlying source of the delivered artifact is readable: generated code, specification, structure tree. \\*
& \intcode{Source linking} & Each generated element can be traced back to the input or source material that produced it. \\*
& \intcode{Output history} & The user examines the output by comparing it with earlier outputs. \\*
& \intcode{None} & The user has no way to look behind the rendered surface. \\*
& \intcode{Information absent} & The paper does not allow coding. \\*
\midrule\noalign{\penalty0}

\multirow{7}{*}{\intdimname{\shortstack{UI -\\Explanation}}}
& \multicolumn{2}{@{}l}{\textit{How does the system explain its output?}} \\*
& \multicolumn{2}{@{}l}{\scriptsize\textit{multi-label}} \\*
\cmidrule(l){2-3}\noalign{\penalty10000}
& \intcode{Rationale} & The system justifies its design choices: natural-language rationale, chain-of-thought, answers to why-questions. \\*
& \intcode{Interpretation readback} & The system shows what it understood of the user's input: parsed intent, inferred goals, assumed defaults. \\*
& \intcode{Confidence} & The system exposes how certain it is: confidence scores, probabilities, self-evaluation scores. \\*
& \intcode{None} & The system offers no explanation. \\*
& \intcode{Information absent} & The paper does not allow coding. \\*
\midrule\noalign{\penalty0}

\multirow{7}{*}{\intdimname{\shortstack{User -\\Steering}}}
& \multicolumn{2}{@{}l}{\textit{How does the user steer what gets generated?}} \\*
& \multicolumn{2}{@{}l}{\scriptsize\textit{multi-label}} \\*
\cmidrule(l){2-3}\noalign{\penalty10000}
& \intcode{Intent specification} & The user expresses a goal or intent in natural language. \\*
& \intcode{Constraint specification} & The user sets a parameter or preference that bounds the generation, without touching the artifact. \\*
& \intcode{Source-state editing} & The user steers by editing the artifact itself or the data it is generated from. \\*
& \intcode{Demonstration} & The user steers by example: sketching the intended layout, demonstrating on an instance. \\*
& \intcode{No steering} & The system offers no steering channel; generation proceeds regardless of user actions. \\*
\midrule\noalign{\penalty-10000}

\multirow{8}{*}{\intdimname{\shortstack{User -\\Uptake}}}
& \multicolumn{2}{@{}l}{\textit{How does the user take up the generated UI?}} \\*
& \multicolumn{2}{@{}l}{\scriptsize\textit{multi-label}} \\*
\cmidrule(l){2-3}\noalign{\penalty10000}
& \intcode{Direct adoption} & The generated UI becomes the working interface immediately, with no validation step in between. \\*
& \intcode{Reviewed adoption} & The user validates a preview or an intermediate step before the output becomes the working interface. \\*
& \intcode{Discard and retry} & The user can discard the output and trigger a regeneration. \\*
& \intcode{Scaffold} & The output is not the endpoint: it feeds code, a document, or a decision made elsewhere. \\*
& \intcode{Reference only} & The output never enters the working interface: it is consulted as inspiration or starting point. \\*
& \intcode{Accumulation} & Outputs of successive invocations coexist in the workspace instead of replacing one another. \\*
\midrule\noalign{\penalty0}

\multirow{7}{*}{\intdimname{\shortstack{User -\\Mutability}}}
& \multicolumn{2}{@{}l}{\textit{To what extent can the user reshape the generated UI?}} \\*
& \multicolumn{2}{@{}l}{\scriptsize\textit{multi-label}} \\*
\cmidrule(l){2-3}\noalign{\penalty10000}
& \intcode{Locked (end-user)} & The user has no, or almost no, affordance to reshape the output. \\*
& \intcode{Parametrically adjustable} & The user adjusts the output through generated controls without touching its structure. \\*
& \intcode{Structurally malleable} & The user can rearrange, add or remove elements, change the structure. \\*
& \intcode{Fully open} & The user reshapes the output without limits, including direct edits to the generated code. \\*
& \intcode{Revertible} & The user can return the output to a previous state. \\*
\midrule\noalign{\penalty0}

\multirow{7}{*}{\intdimname{\shortstack{System -\\Scope}}}
& \multicolumn{2}{@{}l}{\textit{How much does a single generation produce?}} \\*
& \multicolumn{2}{@{}l}{\scriptsize\textit{multi-label}} \\*
\cmidrule(l){2-3}\noalign{\penalty10000}
& \intcode{Widget/Component} & An isolated unit inserted into an existing structure: a widget, a node, a single chart. \\*
& \intcode{Region/Panel} & A dedicated zone inside a larger interface: side panel, central editor, multi-part area. \\*
& \intcode{Screen/Page} & A complete screen or page; also a generated canvas or a self-contained one-screen app. \\*
& \intcode{Multi-screen} & Several screens or steps produced in one generation event: wizard, journey, pipeline. \\*
& \intcode{Layout Structure} & A structural skeleton (a layout tree) produced for other machinery to fill. \\*
\midrule\noalign{\penalty0}

\multirow{5}{*}{\intdimname{\shortstack{System -\\Multiplicity}}}
& \multicolumn{2}{@{}l}{\textit{How many alternatives does a single generation offer?}} \\*
& \multicolumn{2}{@{}l}{\scriptsize\textit{multi-label}} \\*
\cmidrule(l){2-3}\noalign{\penalty10000}
& \intcode{Single output} & The system delivers one output per generation, often refined iteratively through new requests. \\*
& \intcode{Fixed alternatives} & The system offers a bounded set of candidates to choose from. \\*
& \intcode{Open gallery} & The system offers an extensible set of candidates; the user can request more. \\*
\midrule\noalign{\penalty0}

\multirow{5}{*}{\intdimname{\shortstack{System -\\Evolution}}}
& \multicolumn{2}{@{}l}{\textit{Between explicit user actions, does the generated UI change on its own?}} \\*
& \multicolumn{2}{@{}l}{\scriptsize\textit{exclusive}} \\*
\cmidrule(l){2-3}\noalign{\penalty10000}
& \intcode{Static} & The generated UI does not change on its own. \\*
& \intcode{Context-adaptive} & The generated UI reacts to state or context within the session, without being asked. \\*
& \intcode{Personalized over time} & The generated UI carries its adaptation across sessions: saved schema, memory, learned preferences. \\*
\end{xltabular}}

\newpage


{\footnotesize
\setlength{\tabcolsep}{3pt}
\renewcommand{\arraystretch}{1.0}
\begin{xltabular}{\textwidth}{@{}c@{\hspace{6pt}}lX@{}}
\toprule
 & \textbf{Code} & \textbf{Definition} \\
\midrule
\endfirsthead
\toprule
 & \textbf{Code} & \textbf{Definition} \emph{(continued)} \\
\midrule
\endhead
\midrule
\endfoot
\bottomrule
\caption{Technology dimensions, codes, and definitions, consolidated from the free-text coding of the seed round and all snowballing rounds. \textcolor{Technology}{Representation} and \textcolor{Technology}{Learned and Deterministic Split} each receive a single code; all other dimensions allow multiple codes per paper. \pointseven{}}
\label{tab:technology-dimensions}
\endlastfoot
\multirow{5}{*}{\techdimname{Representation}}
& \multicolumn{2}{@{}l}{\textit{In what representational form does the generation process produce the interface?}} \\*
\cmidrule(l){2-3}\noalign{\penalty10000}
& \techcode{Declarative Specification} & A structured description of interface elements, control parameters, composition, relations, or interaction flow, translated into an interface by UI-specific software. \\*
& \techcode{Executable Code} & Runnable UI source constituting the principal generated artifact. \\*
& \techcode{Visual Artifact} & A chart, image, wireframe, diagram, or report produced directly by learned generation as the interface artifact. \\*
& \techcode{Multi-Form Bundle} & Distinct interface artifacts produced by learned generation in two or more representational forms. \\*
\midrule\noalign{\penalty0}

\multirow{6}{*}{\techdimname{\shortstack{Component\\Vocabulary}}}
 & \multicolumn{2}{@{}l}{\textit{What element vocabulary does the generation draw from?}} \\*
\cmidrule(l){2-3}\noalign{\penalty10000}
& \techcode{Compositional Schema} & A grammar, hierarchy, slot structure, or mapping rule specifying how interface elements compose. \\*
& \techcode{Component Library} & A finite catalog of reusable widgets, controls, views, or chart types. \\*
& \techcode{Domain Primitives} & Application-specific objects, actions, parameters, or relations defining the elements available to generation. \\*
& \techcode{Platform Vocabulary} & Elements and structures supplied by the implementation language or framework when no application-specific vocabulary is reported. \\*
& \techcode{Open Set} & An explicitly reported capacity to generate element types beyond any predefined inventory. \\*
\midrule\noalign{\penalty0}

\multirow{5}{*}{\techdimname{Persistence}}
 & \multicolumn{2}{@{}l}{\textit{What is the lifecycle of the generated interface after generation?}} \\*
\cmidrule(l){2-3}\noalign{\penalty10000}
& \techcode{Fixity} & An interface retained for use without mechanisms for regeneration, revision, or versioning. \\*
& \techcode{Regeneration} & Replacement of the previous result with a newly generated interface. \\*
& \techcode{Revision} & Editing or extension of the same durable artifact across the session. \\*
& \techcode{Versioning} & Access to prior states through explicit checkpoints, alternatives, branches, provenance, or rollback. \\*
\midrule\noalign{\penalty0}

\multirow{4}{*}{\techdimname{\shortstack{Learned and\\Deterministic\\Split}}}
& \multicolumn{2}{@{}l}{\textit{Which interface choices are made by the model, and which are established or changed by system software?}} \\*
\cmidrule(l){2-3}\noalign{\penalty10000}
& \techcode{Learned to Final Form} & Model-generated runnable UI code or a visual artifact, executed or rendered by deterministic software while preserving the model's interface choices. \\*
& \techcode{Learned to Specification} & A model-generated UI specification whose interface choices are translated into concrete components, composition, or behavior by deterministic mappings. \\*
& \techcode{Template-Constrained Assembly} & Learned selection, configuration, or filling within a compositional structure established by predefined software. \\*
\midrule\noalign{\penalty0}

\multirow{6}{*}{\techdimname{\shortstack{Control\\Flow}}}
& \multicolumn{2}{@{}l}{\textit{How is the generation process organized as a control flow?}} \\*
\cmidrule(l){2-3}\noalign{\penalty10000}
& \techcode{Fixed Pipeline} & Ordered stages and branches established before generation begins. \\*
& \techcode{Human Checkpoint} & Continuation or repeated generation conditional on human selection, editing, approval, or rejection. \\*
& \techcode{Agent Orchestration} & Generation coordinated by specialized agents or dynamic delegation. \\*
& \techcode{Machine Refinement} & Execution results, validation outcomes, scores, or machine critique used as input to further model generation. \\*
& \techcode{Single Pass} & One substantive learned operation producing the interface. \\*
\midrule\noalign{\penalty0}

\multirow{6}{*}{\techdimname{\shortstack{Conditioning\\Input}}}
 & \multicolumn{2}{@{}l}{\textit{What signals condition the generation?}} \\*
\cmidrule(l){2-3}\noalign{\penalty10000}
& \techcode{Text Prompt} & Natural-language instructions used during generation. \\*
& \techcode{Interaction State} & Conversation history, prior prompts, selections, and other information accumulated through use. \\*
& \techcode{Structured Data} & Datasets, tables, schemas, JSON objects, knowledge graphs, and other machine-readable records used during generation. \\*
& \techcode{Source Artifact} & An existing document, codebase, presentation, or interface transformed during generation, including a previously generated interface. \\*
& \techcode{Perceptual Media} & Images, screenshots, sketches, audio, or video interpreted directly by the model. \\*
\midrule\noalign{\penalty0}

\multirow{10}{*}{\techdimname{Evaluation}}
 & \multicolumn{2}{@{}l}{\textit{Who or what assesses the generated interface, and what properties are assessed?}} \\*
\cmidrule(l){2-3}\noalign{\penalty10000}
& \techcode{Human} & Assessment of the generated interface by participants, experts, authors, or annotators. \\*
& \techcode{Automated} & Assessment of the generated interface through metrics, tests, validators, or model-based judges. \\*
& \techcode{Usability and Experience} & Ease of use, workload, satisfaction, preference, and learnability. \\*
& \techcode{Technical Correctness} & Functional, syntactic, semantic, reliability, and fidelity requirements. \\*
& \techcode{Agency and Workflow} & User control over the interface and its generation, editability, predictability, exploration, iteration, reuse, and fit with existing practice. \\*
& \techcode{Task Performance} & Observable task success, completion time, efficiency, errors, and attempts. \\*
& \techcode{Design Quality} & Layout, aesthetics, communicative clarity, relevance, and diversity. \\*
& \techcode{Downstream Outcome} & Learning, creativity, insight, trust, motivation, and domain utility beyond immediate operation. \\*
& \techcode{None} & No assessment of the generated interface, including studies restricted to the surrounding system or another artifact. \\*
\end{xltabular}}

\clearpage
\twocolumn
\subsection{Venues of the Snowballing Process}\label{venues}

Snowballing 1 extended beyond the ACM SIGCHI venues of the keyword-search seed to visualization venues (e.g., EuroVis, IEEE TVCG/VIS, IEEE CG\&A), software engineering (RE), and NLP (ACL). 

With Snowballing 2 we want to further broaden our scope of search, identifying relevant publications in adjacent fields. This round drew substantially from the visualization community (IEEE TVCG/VIS, CGF/EuroVis) alongside new application domains including human-robot interaction, meeting and video-conferencing support, and education. 

Snowballing 3 was still highly in the visualization domain not adding new domains to our corpus of publications.

\subsection{PRISMA Diagram} \label{sec:PRISMA}

\pointone{}

\begin{figure*}[t]
    \centering
    \includegraphics[width=1\textwidth]{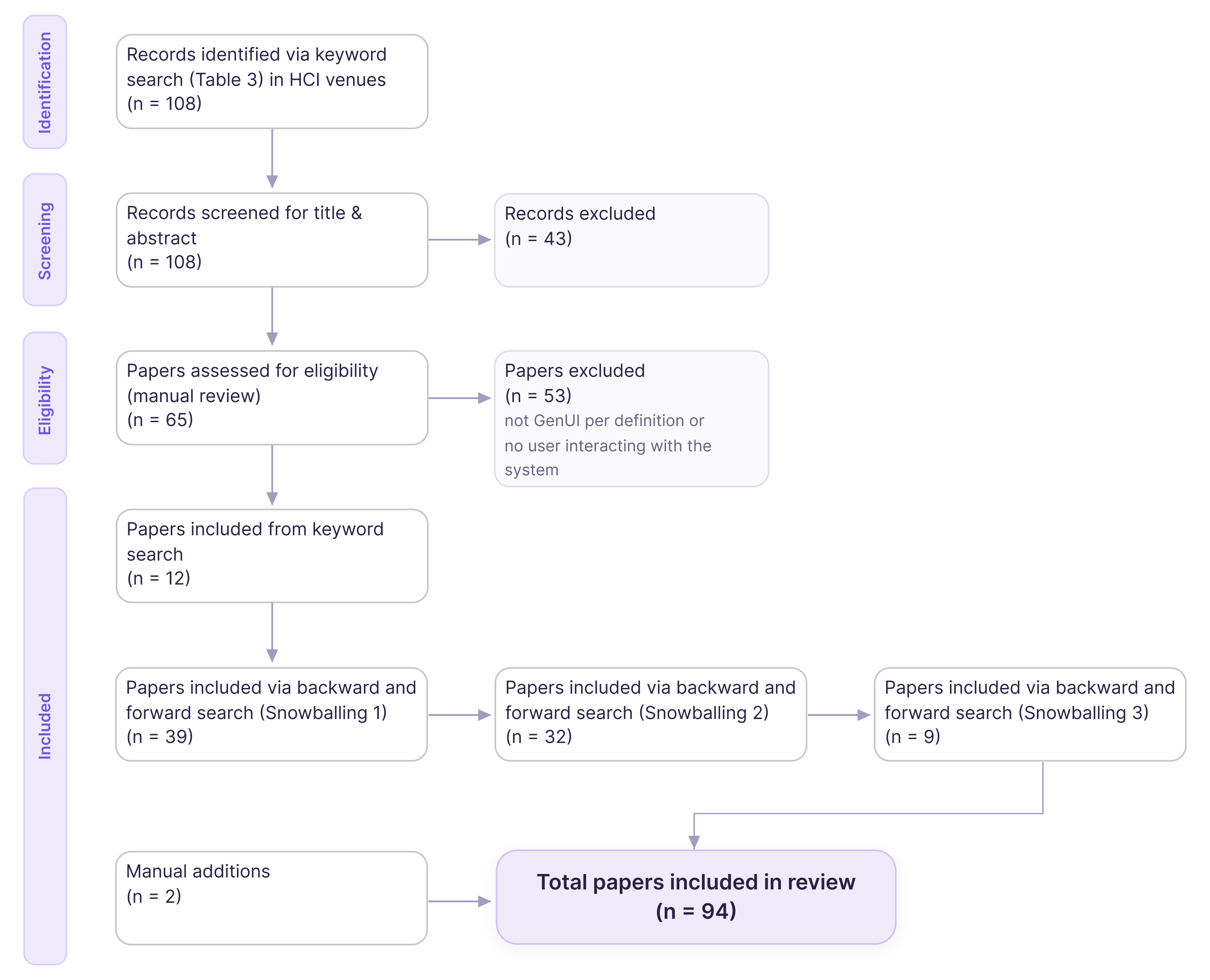}
    \caption{PRISMA flow diagram of the structured literature review}
    \label{fig:prisma}
\end{figure*}

\textbf{Identification}. We ran the keyword search, restricted to HCI conferences and journals (CHI, IUI, UIST, DIS, EICS, PACM HCI, TOCHI). This identified 108 publications.

\textbf{Keyword-search screening}. We screened all 108 records retrieved through the keyword search.   \pointthree{
The two first authors screened this phase without agents. They screened titles and abstracts, which excluded 43 records. 
}

\textbf{Eligibility}. 
The remaining 65 papers were assessed for eligibility against the two exclusion criteria in Section 3.2.1. A publication was excluded if (1) it does not qualify as GenUI, i.e., it reports no interface or component that satisfies all four definition criteria (User Interface, Produced, Learned computational process, Open-ended space; Section 4.1) (e.g. \cite{chen_genui_2025}), or (2) it reports no users interacting with the system (e.g. \cite{chen2025generative}). \pointthree{For this, the two first authors read the full text of the remaining 65 papers, in which 18 met the definition, and 12 of these also reported users interacting with the system and were included. No agents were used in this step and eligibility was performed manually.}

\textbf{Snowballing}. 
\pointthree{Each snowballing phase followed four steps: (1) retrieval, (2) pre-screening, (3) title and abstract screening, and (4) full-text screening.
For (1) retrieval, the publications included in the previous phase served as seeds. For each seed, we retrieved both the publications it cites and the publications citing it through the Semantic Scholar API.
For (2) pre-screening, we pooled the results, merged duplicate records, and removed records already screened in an earlier phase or already in the corpus. We then automatically removed records published before 2018 and records that were not papers (e.g., web pages, empty or fragmentary bibliography entries). We did not filter by venue, since our definition was derived from HCI seed publications and already restricts the screen to work of interest.
For (3) title and abstract screening, LLM agents first checked whether a record concerned user interfaces at all and, if so, applied our definition (Section~4.1); records that could qualify proceeded to full-text screening.
For (4) full-text screening, we retrieved the full text from arXiv and open-access repositories or, otherwise, from the publisher through institutional access, and the authors read the few whose full text could not be retrieved automatically.. Three agents (Claude Opus~5) read each full text independently and labeled publication IN, BORDERLINE, or OUT. BORDERLINE mostly marked publications at the boundary between generating content within a fixed interface and generating interface structure (Section~4.1).
A publication went to human verification if at least one agent labeled it IN or at least two labeled it BORDERLINE; all other publications were excluded. We chose this asymmetric rule because, when we ran the agents on the 108 keyword-search publications that the authors had already screened, the agents labeled many publications IN that the authors had excluded. Human verification therefore targeted the agents' false positives.
The two first authors read the full text of every publication sent to verification, independently recorded a verdict and rationale in a shared spreadsheet, and discussed every case in which either author was unsure or the two disagreed.
The publications the authors kept were frozen as the phase's result and became the seeds of the next phase. We stopped once a phase added less than 20\% to the corpus~\cite{wohlin2014guidelines}.
Table~\ref{tab:screening-funnel} reports the number of publications at each step and the agreement among the three agents.
}

\begin{table*}[t]
\centering
\caption{\pointthree{Publications remaining after each screening step, by search phase. The pre-screen removed records published before 2018, records that were not papers, and duplicates. ``Agreement'' shows how often the three agents gave a full text the same label, followed by Krippendorff's $\alpha$. The authors screened the keyword search without agents.}}
\label{tab:screening-funnel}
\begin{tabular}{l r r r r r r r}
\toprule
 & & & \multicolumn{1}{c}{(3) Title/abstract} & \multicolumn{2}{c}{(4) Full text} & \multicolumn{1}{c}{Author review} & \\
\cmidrule(lr){4-4}\cmidrule(lr){5-6}\cmidrule(lr){7-7}
Phase & (1) Retrieved & (2) After pre-screen & Excluded & Read & Agreement & Reviewed & Included \\
\midrule
Keyword search  & 108     & 108     & 43      & 65  & ---       & 65  & 12 \\
Snowballing 1   & 326     & 206     & 21      & 185 & 93\%, .96 & 83  & 39 \\
Snowballing 2   & 2{,}738 & 1{,}645 & 1{,}114 & 531 & 92\%, .94 & 161 & 32 \\
Snowballing 3   & 1{,}715 & 1{,}069 & 623     & 446 & 92\%, .93 & 100 & 9 \\
Manual addition & ---     & ---     & ---     & 2   & ---       & 2   & 2 \\
\midrule
Total           & 4{,}887 &         &         & 1{,}229 &       & 411 & 94 \\
\bottomrule
\end{tabular}
\end{table*}

\pointthree{Table~\ref{tab:agent-agreement} breaks this agreement down by the overall label, the tier, and each definition criterion. Agreement was lowest for whether the interface structure was supplied by the input ($\alpha = .77$), the same boundary between generating content within a fixed interface and generating interface structure that our BORDERLINE label captures.}

\begin{table*}[t]
\centering
\caption{\pointthree{Agreement among the three agents on the full texts they read (Krippendorff's $\alpha$), for the overall label, the tier, and each definition criterion.}}
\label{tab:agent-agreement}
\begin{tabular}{l r r r r}
\toprule
 & Snowballing 1 & Snowballing 2 & Snowballing 3 & All \\
\midrule
Full texts read by agents & 180 & 519 & 436 & 1{,}135 \\
\midrule
Label (IN / BORDERLINE / OUT) & .96 & .94 & .93 & .94 \\
Tier & .97 & .90 & .88 & .91 \\
Produced & .93 & .93 & .88 & .91 \\
Learned & .96 & .94 & .91 & .93 \\
Output is a UI & .90 & .88 & .84 & .87 \\
Structure not supplied & .88 & .76 & .73 & .77 \\
Human user & .93 & .94 & .93 & .93 \\
\bottomrule
\end{tabular}
\end{table*}

\textbf{Manual additions}. New GenUI publications appeared at IUI and UIST during our process. We therefore went through all IUI '26 publications and the UIST '26 preprints and added two publications that met the inclusion criteria.

\textbf{Result}. The final corpus comprises 94 publications (12 from the keyword search, 80 from snowballing, 2 manual additions).

\end{document}